\documentclass[aps,prmaterials,twocolumn,superscriptaddress,showkeys]{revtex4-2}
\usepackage{graphicx}
\usepackage{amsmath}
\usepackage{amssymb}
\usepackage{pifont}
\newcommand{\cmark}{\ding{51}}
\newcommand{\xmark}{\ding{55}}
\usepackage{bm}
\usepackage{xcolor}
\usepackage{booktabs}
\usepackage{multirow}
\usepackage{placeins}
\usepackage{float}
\usepackage{xr-hyper}
\usepackage{hyperref}
\providecommand{\arraybackslash}{\let\\\tabularnewline}
\hypersetup{colorlinks=true, linkcolor=blue!55!black, citecolor=blue!55!black,
  urlcolor=blue!55!black, filecolor=blue!55!black}

\newcommand{\mace}{\textsc{mace}}
\newcommand{\hfo}{HfO$_2$}
\newcommand{\pcatwo}{\ensuremath{Pca2_1}}
\newcommand{\pnmc}{\ensuremath{P4_2/nmc}}
\newcommand{\monoclinic}{$P2_1/c$}
\newcommand{\meVatom}{meV\,atom$^{-1}$}


\makeatletter
\def\section{\@startsection{section}{1}{\z@}{0.45cm \@plus.5ex \@minus .2ex}{0.25cm}{\normalfont\small\bfseries\centering}}
\def\subsection{\@startsection{subsection}{2}{\z@}{0.35cm \@plus.5ex \@minus .2ex}{0.2cm}{\normalfont\small\bfseries\centering}}
\def\subsubsection{\@startsection{subsubsection}{3}{\z@}{0.3cm \@plus.5ex \@minus .2ex}{0.15cm}{\normalfont\small\itshape\centering}}
\makeatother

\usepackage{letltxmacro}
\DeclareRobustCommand{\figtitle}[1]{{\renewcommand{\mace}{MACE}\textbf{#1}}}

\makeatletter
\newcommand{\SI@prefixkeys}[1]{%
  \def\SI@keys{}%
  \@for\SI@k:=#1\do{%
    \ifx\SI@keys\@empty\edef\SI@keys{S:\SI@k}%
    \else\edef\SI@keys{\SI@keys,S:\SI@k}\fi}}
\newcommand{\SIcitations}{%
  \LetLtxMacro\SI@origcite\cite
  \DeclareRobustCommand{\cite}[1]{%
    \SI@prefixkeys{##1}%
    \begingroup\@fileswfalse
    \expandafter\SI@origcite\expandafter{\SI@keys}%
    \endgroup}}
\makeatother

\begin{document}

\title{Machine-Learned Polymorph Energetics and Phase Selection in Hafnia}
\author{Sukriti~Manna}
\email{smanna@anl.gov}
\affiliation{Center for Nanoscale Materials, Argonne National Laboratory, Lemont, Illinois 60439, USA}
\affiliation{Department of Mechanical and Industrial Engineering, University of Illinois Chicago, Chicago, Illinois 60607, USA}

\author{Shola~Folarin}
\affiliation{Center for Nanoscale Materials, Argonne National Laboratory, Lemont, Illinois 60439, USA}
\affiliation{Department of Mechanical and Industrial Engineering, University of Illinois Chicago, Chicago, Illinois 60607, USA}

\author{Sraddha~Agrawal}
\affiliation{Center for Nanoscale Materials, Argonne National Laboratory, Lemont, Illinois 60439, USA}

\author{Abibat~Adekoya-Olowofela}
\affiliation{Center for Nanoscale Materials, Argonne National Laboratory, Lemont, Illinois 60439, USA}
\affiliation{Department of Mechanical and Industrial Engineering, University of Illinois Chicago, Chicago, Illinois 60607, USA}

\author{Panchapakesan~Ganesh}
\email{ganeshp@ornl.gov}
\affiliation{Center for Nanophase Materials Sciences, Oak Ridge National Laboratory, Oak Ridge, Tennessee 37831, USA}

\author{Pierre~Darancet}
\email{darancet@anl.gov}
\affiliation{Center for Nanoscale Materials, Argonne National Laboratory, Lemont, Illinois 60439, USA}

\author{Subramanian~K.~R.~S.~Sankaranarayanan}
\email{skrssank@uic.edu}
\affiliation{Center for Nanoscale Materials, Argonne National Laboratory, Lemont, Illinois 60439, USA}
\affiliation{Department of Mechanical and Industrial Engineering, University of Illinois Chicago, Chicago, Illinois 60607, USA}

\date{\today}
\begin{abstract}
Hafnium oxide (\hfo{}) is a leading silicon-compatible ferroelectric,
but which polymorph forms in a device depends on energy differences of
a few meV per atom that shift with strain, field, and temperature.
Machine-learned interatomic potentials promise to resolve this
competition at density-functional accuracy, yet whether that accuracy
yields correct phase prediction has rarely been tested. We test it with
an equivariant message-passing potential (\mace{}) trained on
density-functional theory (DFT) data from the Perdew--Burke--Ernzerhof
(PBE) functional.
For structures outside its training set, the model reproduces DFT
polymorph energies with a mean absolute error (MAE) of 0.8~meV/atom,
phase-crossing pressures under compression and tension to within
0.1~GPa, elastic constants with an MAE of 2.3~GPa, phonon dispersions,
and the energy maxima along six transformation paths, including the
nearly barrierless tetragonal-to-polar path, to within 0.3~meV/atom.
It also matches measured Raman frequencies and elastic moduli. A
foundation model and two Gaussian approximation potentials miss the
same benchmarks by one to two orders of magnitude.
On heating, however, molecular dynamics and thermodynamic integration
show monoclinic \hfo{} transforming at 2200~K not to the observed
tetragonal phase but to the orthorhombic, six-fold coordinated $Pbcn$
phase. We attribute this to the PBE landscape, which the model
reproduces: $Pbcn$ lies below the tetragonal phase, and the PBE volume
overestimate acts as a tension of a few GPa that favors open phases.
Fidelity to a DFT reference is thus necessary but not sufficient for
temperature-driven phase selection; in hafnia, the limitation appears
to lie in the reference rather than in the fit.
\end{abstract}


\maketitle
\addtocontents{toc}{\protect\setcounter{tocdepth}{-10}}
\section{Introduction}
\label{sec:intro}

Hafnium oxide (\hfo{}) has been used for two decades as the
high-permittivity gate dielectric of silicon transistors, and it
became one of the most actively studied functional oxides after
ferroelectricity was discovered in doped \hfo{} and
Hf$_{1-x}$Zr$_x$O$_2$ thin films~\cite{Boscke2011,Mueller2012}.
Unlike perovskite ferroelectrics such as PbZr$_x$Ti$_{1-x}$O$_3$ and
BaTiO$_3$, whose polarization is suppressed by depolarization fields
and processing incompatibilities at reduced
dimensions~\cite{Junquera2003}, ferroelectric \hfo{} is compatible
with CMOS processing and remains switchable in films a few
nanometers thick.
It is therefore the basis of emerging ferroelectric random-access
memories, ferroelectric field-effect transistors, tunnel junctions,
and neuromorphic devices~\cite{Schroeder2022,Park2015,Jerry2017,Zhong2026,Gamage2024}.

These functions rest on a delicate polymorphism.
Bulk \hfo{} is monoclinic ($P2_1/c$, seven-fold coordinated Hf) at
ambient conditions, transforms to tetragonal \pnmc{} near 2000~K and
to a cubic fluorite phase at still higher temperature~\cite{Wang1992},
and transforms under pressure to orthorhombic structures, at about 4 and
12~GPa~\cite{Arashi1992,Jayaraman1993}, commonly identified with the
$Pbca$ and cotunnite $Pnma$ phases~\cite{Wu2021}.
The polar orthorhombic \pcatwo{} phase that carries the
ferroelectricity~\cite{Sang2015} is metastable, a few tens of meV per
atom above the monoclinic ground state, and is stabilized in films by
surface and interface energy~\cite{Materlik2015,Batra2016,BilloReta2026},
strain~\cite{Liu2019}, dopants~\cite{Schroeder2014,Batra2017}, and
mechanical confinement~\cite{Boscke2011,Park2015}.
The tetragonal phase, a common higher-symmetry parent of the
monoclinic and orthorhombic structures~\cite{Huan2014}, is
implicated in the wake-up and fatigue of cycled
devices~\cite{Pesic2016,Grimley2016}.
Which phase forms, and whether it persists on heating, annealing, or
cycling, thus decides the performance of a device.
Because the competing phases differ by only a few to a few tens of
meV per atom, predicting that outcome requires an energy landscape
accurate to well below these differences.

Density functional theory (DFT) has mapped much of this landscape:
the relative phase energies~\cite{Huan2014,Materlik2015}, the lattice
instabilities that connect the cubic, tetragonal, and orthorhombic
structures~\cite{ReyesLillo2014,Delodovici2021}, the elastic and
dielectric response~\cite{Zhao2002}, and the polarization-switching
pathways~\cite{Clima2014,Lee2020}; these developments have been
reviewed recently~\cite{Zhu2024}.
The processes that decide phase selection, however---thermally
activated transformations, nucleation and growth, and the coexistence
of phases at finite temperature---involve thousands of atoms and
nanoseconds, whereas DFT is confined to a few hundred atoms and tens
of picoseconds.
Empirical interatomic potentials~\cite{Broglia2014,Shan2010} reach
these scales but do not resolve the small energy differences among
the polymorphs and were not parametrized for the ferroelectric phase.

Machine-learning interatomic potentials (MLIPs) close this gap.
By regressing DFT energies and forces on descriptors of local atomic
environments---from the early neural-network and Gaussian-process
models~\cite{Behler2007,Bartok2010} to deep potentials~\cite{Zhang2018}
and equivariant message-passing networks such as NequIP, Allegro, and
\mace{}~\cite{Batzner2022,Musaelian2023,Batatia2022,Batatia2023}---they
reach near-DFT accuracy at a cost that grows linearly with the number
of atoms~\cite{Deringer2019,Unke2021,Manna2022}, can be trained
efficiently by active and transfer learning~\cite{Varughese2024}, and
have been used to map metastable phase diagrams, discover polymorphs,
and follow strain- and temperature-driven phase
transitions~\cite{Srinivasan2022,Balasubramanian2025,Koneru2022}; and foundation models such as
M3GNet, MACE-MP-0, and MatterSim~\cite{Chen2022,Batatia2023,Yang2024}
extend this capability across the periodic table.
An MLIP, however, reproduces its reference, including the
reference's own errors.
It can fit its DFT data closely and still predict the wrong physics
if the exchange--correlation functional behind those data are
biased~\cite{Tang2026}, and finite-temperature phase transitions
predicted by MLIPs of ferroelectric oxides have been shown to depend
on the functional used to train them~\cite{Eggestad2026}.
That the functional matters is therefore established.
What remains open for a material as finely balanced as \hfo{} is
narrower: which phase a PBE-trained MLIP selects on heating once all
competing polymorphs, the full anharmonic free energy, and unconstrained
cells are included, and whether a selection at odds with experiment can
be attributed to the reference rather than to the fit.
The attribution needs a model whose errors are shown to be smaller than
the energy differences at stake for every ingredient of phase
selection, not only on average over its training data.

Several MLIPs have been developed for \hfo{}.
Gaussian approximation potentials (GAPs) trained by active learning
described liquid and amorphous \hfo{}~\cite{Sivaraman2020} and, once
extended to the monoclinic, tetragonal, and cubic phases sampled at
their measured temperatures, reproduced the structures of those phases
at temperature and the melting point~\cite{Sivaraman2021}.
Wu \textit{et al.}\ trained a deep potential on concurrently sampled
configurations of the main polymorphs that reproduces their lattice
parameters, elastic constants, equations of state, and transition
barriers, and found in large-cell molecular dynamics (MD) a ferroelectric-to-paraelectric
transition of \pcatwo{} near 2000~K, at much lower temperature in
96-atom cells~\cite{Wu2021}.
Bichelmaier \textit{et al.}\ combined a neural-network force field with
effective harmonic potentials to obtain the free energies and thermal
expansion of the monoclinic, tetragonal, and cubic phases, and found
that an artificial pressure correcting the PBE volume overestimate is
needed to recover a monoclinic-to-tetragonal transition near the
experimental temperature~\cite{Bichelmaier2023}.
Anharmonicity has also been treated explicitly in other ways.
Self-consistent effective harmonic potentials fitted to DFT gave
temperature-dependent properties of cubic \hfo{} in agreement with
experiment~\cite{Bichelmaier2022}; crystal structure prediction at
finite temperature, with fully anharmonic free energies from MD
corrected to \textit{ab initio} accuracy by thermodynamic perturbation
theory, included \hfo{} among its applications~\cite{Kruglov2023};
and self-consistent phonon calculations with a machine-learned force
field found the ferroelectric orthorhombic phase metastable by less
than $0.1\,k_BT$ over 600--1500~K and 0--7.5~GPa, against earlier
harmonic predictions, with a ferroelectric parent phase that depends on
temperature and pressure~\cite{Shen2026}.
Sema \textit{et al.}\ developed environment-adaptive force fields for
Hf and \hfo{} validated across crystalline, thermal, and high-pressure
conditions~\cite{Sema2026}; an r$^2$SCAN-trained network reproduced
the monoclinic-to-tetragonal transition near 2000~K in
MD~\cite{Bichelmaier2024}; and further MLIPs have addressed radiation
damage and oxygen vacancies in amorphous \hfo{}~\cite{ChenH2024,Tang2025},
field-induced transitions in the ferroelectric
phase~\cite{ChenMizoguchi2025}, and the role of interfaces between
polymorphs~\cite{Zhu2026}.
Two recent studies bear directly on phase selection.
Hetti Kankanamalage \textit{et al.}\ found, with an MLIP in MD under
different stress conditions, that ferroelectric \pcatwo{} transforms
to tetragonal \pnmc{} under deviatoric stress but to the six-fold
$Pbcn$ phase at zero stress~\cite{HettiKankanamalage2026}.
Tang \textit{et al.}\ showed that PBE itself places a low-density
$I4_1/amd$ phase at or below the monoclinic ground state and
generally overstabilizes open structures with six-fold coordinated Hf,
such as $I4_1/amd$ and $Pbcn$, an error inherited by specialized and
foundation MLIPs alike that alters switching paths once the lattice is
free to relax~\cite{Tang2026}.
To our knowledge, none of these studies combines a potential
validated against its own reference on every ingredient of phase
selection with anharmonic free energies and unconstrained MD from both
the monoclinic and the tetragonal phase: the free-energy treatment of
the monoclinic-to-tetragonal transition considered the monoclinic,
tetragonal, and cubic phases only~\cite{Bichelmaier2023}, the PBE error was traced
at 0~K and along switching paths~\cite{Tang2026}, and $Pbcn$ has been
observed in MD without being traced to its origin~\cite{HettiKankanamalage2026}.

\begin{table}[t]
  \caption{%
    Composition of the dataset and its training/validation split.
    All structures have composition
    $\mathrm{Hf_{32}O_{64}}$ (96 atoms per supercell).
  }
  \label{tab:dataset}
  \begin{ruledtabular}
  \begin{tabular}{lrr}
    Class & $N_{\rm train}$ & $N_{\rm valid}$ \\
    \hline
    Disordered/amorphous    & 17{,}056 & 557 \\
    Distorted $P2_1/c$      &  4{,}387 & 134 \\
    Distorted \pcatwo{}     &  5{,}896 & 214 \\
    Distorted \pnmc{}       &    281   &  12 \\
    Distorted $Fm\bar{3}m$  &     40   &   0 \\
    \hline
    \textbf{Total}          & \textbf{27{,}660}
                            & \textbf{917} \\
  \end{tabular}
  \end{ruledtabular}
\end{table}

Here we close this gap for \hfo{}, following the landscape
from its minima to finite temperature.
Rather than fine-tune a foundation model, which can reach comparable
accuracy with a fraction of the data~\cite{Radova2025} but starts from
weights pretrained on mixed DFT settings and prone to systematic
softening~\cite{Deng2025}, we fit an equivariant \mace{} potential
fully to a consistent PBE dataset; either route inherits the PBE
reference, so the question posed here applies to both.
We test it, on structures outside its training set, against
the four ingredients of phase selection: the relative energies of the
competing polymorphs; their response to strain, set in films by
substrates and electrodes; the lattice dynamics that enter the
vibrational free energy; and the barriers along the connecting paths,
including the nearly barrierless tetragonal-to-polar path.
A foundation model and the two GAPs above serve as baselines, and
measured properties of monoclinic \hfo{} as an independent check.
Finally, we combine these ingredients in repeated, fully flexible-cell
molecular dynamics and thermodynamic integration.
The model passes every 0~K test, yet on heating selects the six-fold
$Pbcn$ structure rather
than the tetragonal phase observed experimentally, an outcome that
follows from the PBE landscape it reproduces.

Section~\ref{sec:dataset} describes the dataset, DFT calculations,
training, and simulation and analysis methods.
Sections~\ref{sec:validation}--\ref{sec:competing} present the polymorph
energetics, the response to strain, the lattice dynamics, and the
transformation barriers and field-driven switching paths;
Sec.~\ref{sec:phase} examines the temperature-driven transformation,
Sec.~\ref{sec:discussion} places the results in context, and
Sec.~\ref{sec:conclusions} concludes.
The Supplemental Material~\cite{SM} gives additional data, an extended
discussion (Sec.~\ref{S-si:discussion}), and definitions of every symbol
used in the paper (Sec.~\ref{S-si:notation} and Tables~\ref{S-tab:nt_struct}--\ref{S-tab:nt_paths}, \ref{S-tab:nt_md}, and \ref{S-tab:nt_formulas}).

\section{Computational Methods}
\label{sec:dataset}

\subsection{Dataset}
\label{subsec:activelearning}

This section describes the reference data and model, and the
simulation and analysis protocol used in Sec.~\ref{sec:phase}.
The dataset combines two sources.
The first is the set of \hfo{} configurations of
Wu \textit{et al.}~\cite{Wu2021}, developed for a deep-learning force
field of ferroelectric \hfo{}; we took only the atomic structures and
recomputed every energy, force, and stress with the DFT settings of
Sec.~\ref{subsec:dft}, as static calculations at the frozen
geometries, so that the whole dataset is consistent.
The second is our own \textit{ab initio} MD of \hfo{} at elevated
temperatures, spanning the monoclinic-to-tetragonal and amorphous
regimes, evaluated with the same settings.
The crystalline part consists of distorted configurations of four
polymorphs---monoclinic $P2_1/c$, ferroelectric orthorhombic
\pcatwo{}, tetragonal \pnmc{}, and cubic $Fm\bar{3}m$---partly from
Ref.~\cite{Wu2021} and partly generated by random perturbations of the
atomic positions and lattice parameters over a range of volumes.

\begin{figure*}[tbp]
  \centering
  \includegraphics[width=0.9\textwidth]{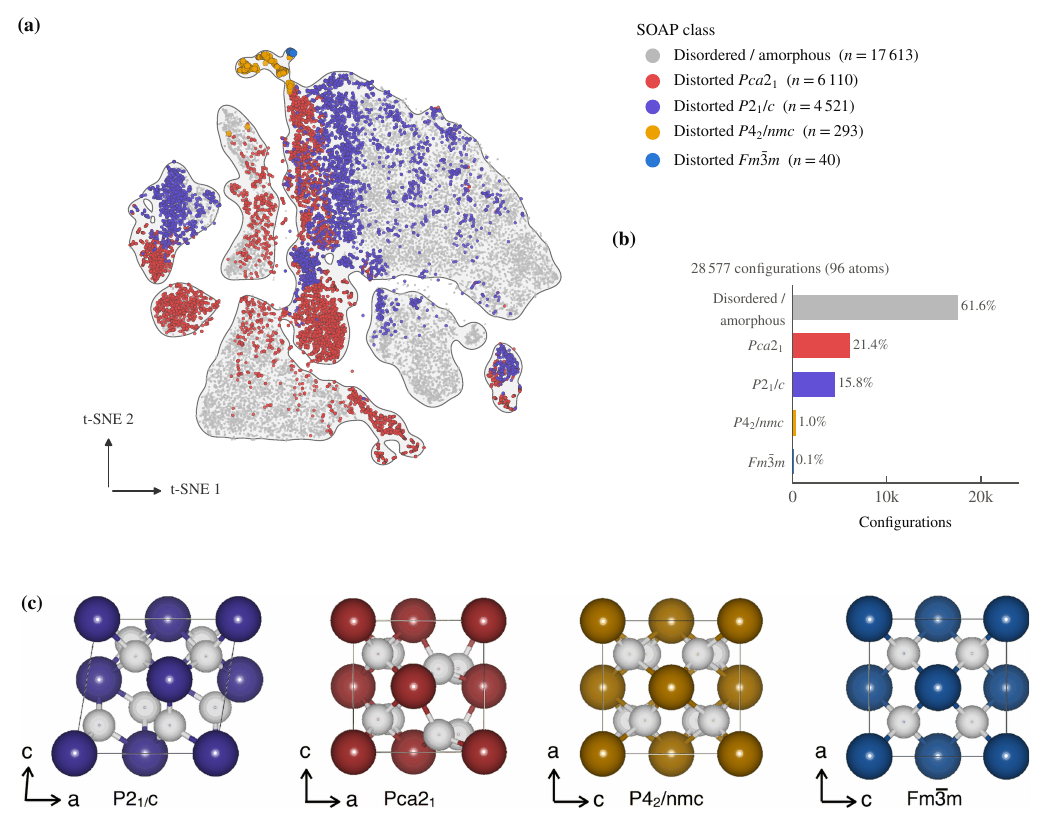}
  \caption{%
    \figtitle{The dataset spans the crystalline basins and the disordered space between them.}
    (a)~t-SNE embedding of SOAP descriptors of all 28\,577
    structures, colored by class: disordered/amorphous
    ($n = 17\,613$), distorted \pcatwo{} ($n = 6110$),
    distorted \monoclinic{} ($n = 4521$), distorted \pnmc{}
    ($n = 293$), and distorted $Fm\bar{3}m$ ($n = 40$), with the phase
    colors used throughout; the gray outline encloses the regions occupied
    by the dataset.
    (b)~Composition of the dataset.
    (c)~The four crystalline polymorphs; Hf in the color of each phase,
    O light gray.
  }
  \label{fig:tsne}
\end{figure*}

The dataset comprises 28\,577 structures of composition
$\mathrm{Hf_{32}O_{64}}$ (96 atoms), split into 27\,660 training and
917 validation structures (Table~\ref{tab:dataset}).
Disordered and amorphous configurations form ${\approx}62\%$, distorted
\pcatwo{} and \monoclinic{} structures ${\approx}21\%$ and
${\approx}16\%$, and the tetragonal and cubic phases together
${\approx}1\%$; these high-temperature phases are included mainly so
that the model describes the high-symmetry environments encountered
transiently in hot MD.
The validation structures are a random selection of about 3\% of the
dataset, drawn across all classes rather than by trajectory.
Because the dataset contains AIMD frames, configurations from the same
trajectory can appear in both sets, and the validation split is also
unbalanced, with only 12 tetragonal structures and no cubic ones.
The held-out errors are therefore an interpolation measure; the
independent tests of Sec.~\ref{sec:validation}, on structures absent
from the dataset, provide the more stringent assessment of
transferability.
A t-SNE embedding of SOAP descriptors (Fig.~\ref{fig:tsne}) shows
that the crystalline classes form separate clusters while the
disordered and amorphous structures overlap with every crystalline
basin.

\subsection{DFT Calculations}
\label{subsec:dft}

All reference energies, forces, and stresses were computed with the
Vienna \textit{Ab initio} Simulation Package (\textsc{vasp})
6.4.3~\cite{Kresse1993,Kresse1996,Kresse1996b} within the generalized
gradient approximation of Perdew, Burke, and Ernzerhof
(PBE)~\cite{Perdew1996}, using projector augmented-wave (PAW)
potentials~\cite{Blochl1994,Kresse1999} (\texttt{PAW\_PBE} Hf, 20 Jan
2003, and O, 08 Apr 2002).
The plane-wave cutoff was 600~eV and the electronic convergence
criterion $10^{-8}$~eV.
Gaussian smearing of 0.1~eV was used with energies extrapolated to
zero smearing; calculations were spin-polarized and included
non-spherical PAW one-center contributions (\texttt{LASPH}).
Symmetry was disabled (\texttt{ISYM = 0}) so that distorted and
amorphous configurations are treated consistently, and the Brillouin
zone was sampled with $\Gamma$-centered meshes of density
0.040~\AA$^{-1}$ ($3\times2\times2$ for the 96-atom cells).
Every dataset structure was evaluated as a single-point calculation.
The calculations on small crystalline cells used for validation
(polymorph relaxations, elastic tensors, and equations of state) used
the same functional, PAW potentials, and cutoff, with symmetry
enabled, $\Gamma$-centered meshes of comparable density (e.g.,
$7\times7\times5$ for the 6-atom \pnmc{} cell), and a Gaussian
smearing of 0.05~eV.
The transformation-path structures (Sec.~\ref{subsec:paths}) were
evaluated as single points with the dataset settings.

\subsection{Force Field}
\label{subsec:mace}

\mace{} is an equivariant message-passing network that builds
many-body features from irreducible representations of $O(3)$ through
the \texttt{e3nn} library~\cite{Batatia2022,Batatia2023,Geiger2022}.
The model has two interaction layers with 256 channels, maximum
angular momentum $L_{\max} = 2$, correlation order $\nu = 3$, and a
cutoff of 5.0~\AA{}, and was trained in double precision with
isolated-atom energies $E_0(\mathrm{Hf}) = -3.4717$~eV and
$E_0(\mathrm{O}) = -1.5337$~eV computed at the same level of theory.
The loss is a weighted sum of mean absolute errors in energy and
forces,
\begin{equation}
  \mathcal{L} = w_E \, \mathrm{MAE}(E) + w_F \, \mathrm{MAE}(\mathbf{F}),
  \label{eq:loss}
\end{equation}
with $w_E = 10$ and $w_F = 1000$; the DFT stresses were not included
in the loss, so the elastic and equation-of-state comparisons of
Sec.~\ref{sec:strain} test quantities the model was not fitted
to.
Training used the Adam optimizer~\cite{Kingma2015} with a cosine
learning-rate schedule, exponential moving averaging of the weights,
and stochastic weight averaging~\cite{Izmailov2018} from epoch 450,
during which $w_F$ was reduced to 10 to emphasize energies.
Training ran for up to 650 epochs on one NVIDIA A100 GPU with early
stopping after 15 evaluations without improvement; the final model is
the averaged checkpoint with the lowest validation error.

\subsection{Baseline Models}
\label{subsec:baselines}

Three models trained on other data serve as baselines.
The foundation model MACE-MP-0~\cite{Batatia2023}, with three further
MACE foundation models for the held-out test, represents general-purpose
potentials.
Two GAPs for \hfo{}, both trained on PBE data, represent specialized
potentials built for other domains: GAP$_{\rm a/l}$, trained on
amorphous and liquid configurations~\cite{Sivaraman2020}, and
GAP$_{\rm mp}$, a multi-phase model trained in addition on monoclinic,
tetragonal, and cubic configurations sampled at their measured
temperatures~\cite{Sivaraman2021}.
Each baseline was evaluated on exactly the structures and with the
protocols used for \mace{}: single points at the DFT geometries,
relaxations, fixed-volume equations of state, $\pm1\%$ finite-strain
elastic tensors, finite-displacement phonons on the DFT supercells, and
single points along the transformation paths
(Sec.~\ref{S-si:gap}~\cite{SM}).

\subsection{Molecular Dynamics}
\label{subsec:phase_protocol}

MD simulations were started from the two phases of the equilibrium
sequence of bulk \hfo{} near and below the $m\to t$ transition,
monoclinic \monoclinic{} at 300, 600, 900, 1000, 1100, 1200, 1500,
1800, 2000, 2100, 2200, 2300, and 2400~K and tetragonal \pnmc{} at
1000, 1100, 1200, 1500, 1800, 2000, 2200, 2300, and 2400~K, so that
both sets span the
experimental $m\to t$ transition near 2000~K~\cite{Wang1992}.
The metastable ferroelectric \pcatwo{} phase is not part of this
sequence and was not used as a starting structure.
Each starting structure was built from the 0~K relaxed cell of the
phase (PBE and \mace{} cells agree to 0.1\%;
Table~\ref{S-tab:lattice}~\cite{SM}), replicated to a 96-atom supercell and again
$3\times3\times3$ in LAMMPS (2592 atoms).
To shorten the volume transient, each lattice vector was pre-expanded
by $(1+\alpha_i T)$ with the axial thermal expansion coefficients of
Haggerty \textit{et al.}~\cite{Haggerty2014} ($\alpha_{a,b,c} = 8$, 1,
and $13\times10^{-6}$~K$^{-1}$ for \monoclinic{};
$\alpha_a = \alpha_b = 10$ and $\alpha_c = 14\times10^{-6}$~K$^{-1}$ for
\pnmc{}); the monoclinic angle was left unchanged, so that $\beta$ is
an outcome of the simulation.

Each system was propagated for 1~ns in the isothermal--isobaric
ensemble with Nos\'e--Hoover thermostat and barostat chains (damping
times 0.1 and 1.0~ps) and a 2~fs time step, starting from
Maxwell--Boltzmann velocities; the total momentum was zeroed every 100
steps.
The barostat acted on a fully flexible triclinic cell and controlled
all six components of the stress tensor independently (LAMMPS
\texttt{fix npt} with the \texttt{tri} keyword): the three normal
components were held at 1~atm and the three shear components at zero,
so the target stress is hydrostatic and any deviatoric stress
generated by a transformation is relaxed by the cell rather than
imposed on it.
Because all cell degrees of freedom are free, the system can transform
to whichever structure the force field favors.
Five trajectories with different velocity seeds were run for every
(initial phase, $T$) set, 110 in total.
Each was screened from its LAMMPS log for completion of all
$5\times10^5$ steps, the absence of errors and non-finite quantities,
the intended setup, and a mean temperature within 2\% of the target
(Sec.~\ref{S-si:mdqc} and Tables~\ref{S-tab:qccriteria} and \ref{S-tab:qc}~\cite{SM}); 109
passed, and one (\pnmc{}, 2300~K) failed at launch on a scheduler
error and was not repeated.
Configurations were saved every 2~ps and the first 100~ps discarded as
transient.
Runs at higher temperatures, including cubic-initialized ones, were
not analyzed.
The simulations used LAMMPS~\cite{Thompson2022} with the \mace{} model
through the ML-IAP interface on the NVIDIA A100 GPU nodes of the
Perlmutter system at NERSC.

\subsection{Structural Descriptors}
\label{subsec:adf}

The phases of interest differ chiefly in the oxygen polyhedron around
Hf: six-fold (octahedral) in $Pbcn$, seven-fold in \monoclinic{}, and
eight-fold in \pnmc{} and $Fm\bar{3}m$.
We therefore use the O--Hf--O bond-angle distribution (definitions,
reference fingerprints, and the choice of cutoff in
Sec.~\ref{S-si:adf}~\cite{SM})
\begin{equation}
  P(\theta) = \frac{1}{\mathcal{N}}
  \Big\langle \sum_{i \in {\rm Hf}}
  \sum_{\substack{j<k \in {\rm O} \\ r_{ij},\,r_{ik} < r_c}}
  \delta\!\left(\theta - \theta_{jik}\right) \Big\rangle_t ,
  \label{eq:adf}
\end{equation}
where $\theta_{jik}$ is the angle at Hf atom $i$ between O neighbors
$j$ and $k$ within $r_c = 2.65$~\AA{} and $\mathcal{N}$ normalizes $P$
to unit area.
The cutoff lies below the first minimum of $g_{\rm HfO}(r)$
(2.68--3.14~\AA{}) in every run above 300~K, and at 300~K the Hf
coordination is 7.00 for every cutoff from 2.5 to 2.9~\AA{}
(Figs.~\ref{S-fig:rcut} and~\ref{S-fig:gr}~\cite{SM}).
The eight-fold phases give a sharp peak near $70^\circ$ (O pairs on a
common cube edge) and a second feature at $109.5^\circ$ (cubic) that
splits into $\approx105^\circ$ and $\approx115^\circ$ in \pnmc{}; the
seven-fold phases give a broad multi-peak pattern with no dominant
$70^\circ$ peak; and $Pbcn$ gives peaks between $78^\circ$ and
$108^\circ$ and a trans-O peak near $164^\circ$
(Fig.~\ref{S-fig:refadf} and Table~\ref{S-tab:fingerprints}~\cite{SM}).
$P(\theta)$ is accumulated per seed in consecutive 100-ps blocks.

Three further descriptors complement $P(\theta)$: the mean Hf--O
coordination $\langle {\rm CN_{Hf}} \rangle$ within $r_c$; the cell
parameters, which separate the phases independently of any cutoff
($\beta \approx 99^\circ$ for \monoclinic{}, an orthogonal cell with
three unequal edges for $Pbcn$, $c/a > 1$ for \pnmc{}); and the
mean-square displacements of Hf and O, which distinguish a crystal
from a liquid or superionic state.
Each run is assigned an end state from these descriptors (rules in
Table~\ref{S-tab:labelrules}~\cite{SM}), and where an assignment
matters it is confirmed from the space group of the structure
averaged over the final 100~ps, determined with spglib at a tolerance
of 0.2--0.3~\AA{}.
Differences between angular distributions are quantified by the
Jensen--Shannon distance $D_{\rm JS} \in [0,1]$.

\subsection{Free-Energy Calculations}
\label{subsec:fe_methods}

To decide which of \monoclinic{} and $Pbcn$ is thermodynamically
stable, we computed their Gibbs free energies with the same potential.
At 1~bar the $PV$ term is below $10^{-5}$~eV\,atom$^{-1}$, so $G \simeq F$,
and per atom
\begin{equation}
  G(T) = E_0 + F_{\rm h}(T) + F_{\rm anh}(T),
  \label{eq:G}
\end{equation}
where $E_0$ is the static energy of the \mace{}-relaxed 0~K cell,
\begin{equation}
  F_{\rm h}(T) = \frac{k_{\rm B}T}{N}\sum_{\mathbf{q},s}
  \ln\frac{h\nu_{\mathbf{q}s}}{k_{\rm B}T}
  \label{eq:Fh}
\end{equation}
is the classical harmonic free energy from the phonon frequencies
$\nu_{\mathbf{q}s}$ of that cell (phonopy~\cite{Togo2015}, finite
displacements in a $4\times4\times4$ supercell of 768 atoms; no
imaginary modes for either phase), and $F_{\rm anh}$ collects all
anharmonic contributions.
$F_{\rm anh}$ follows from MD by thermodynamic integration (TI) along
temperature.
The anharmonic energy
\begin{equation}
  U_{\rm anh}(T) = \frac{\langle E_{\rm pot}\rangle_T}{N} - E_0
  - \frac{3}{2}k_{\rm B}T = \sum_{k=2}^{K} c_k T^k
  \label{eq:Uanh}
\end{equation}
vanishes as $T^2$ at low temperature, and the Gibbs--Helmholtz relation
$\partial(F/T)/\partial T = -U/T^2$, integrated from $T=0$, where the
classical harmonic limit is exact, gives
\begin{equation}
  F_{\rm anh}(T) = -T\int_0^T \frac{U_{\rm anh}(T')}{T'^2}\,dT'
  = -\sum_{k=2}^{K} \frac{c_k\,T^k}{k-1}.
  \label{eq:Fanh}
\end{equation}
Equations~(\ref{eq:G})--(\ref{eq:Fanh}) are exact for the classical
system as long as each phase stays in its own basin over the
integration range; the transition temperature $T_c$ is where
$G_{Pbcn}-G_{P2_1/c}$ changes sign.

$\langle E_{\rm pot}\rangle_T$ was obtained on a 100-K grid in the
768-atom cells, from 100 to 2100~K for \monoclinic{} and to 2500~K for
$Pbcn$ (at higher temperatures each transforms), with the fully
flexible barostat of Sec.~\ref{subsec:phase_protocol}.
Each point was equilibrated for 100~ps and then sampled for 1~ns
(energies every 0.2~ps); one $Pbcn$ run at 2100~K transformed to
\monoclinic{} after 720~ps and was used only up to 715~ps.
The polynomial in Eq.~(\ref{eq:Uanh}) was fitted with weights from
block standard errors for $K = 3$, 4, and 5; $T_c$ is quoted as the
median and 16th--84th percentiles of crossings obtained by sampling
the fit coefficients from their covariance for all three orders.
As a cell-size sensitivity check, the same analysis was applied
to the 2592-atom production runs of Sec.~\ref{subsec:phase_protocol}:
$\langle E_{\rm pot}\rangle$ was averaged over the seeds that end in
each phase (after the first 200~ps and only while the cell is in that
state), with the 768-atom $Pbcn$ points below 1000~K, where no
2592-atom $Pbcn$ runs exist.

For comparison we also evaluated two approximations.
The harmonic approximation keeps only $E_0 + F_{\rm h}$, as in
phonon-based metastable phase diagrams~\cite{Srinivasan2022}.
The molecular-dynamics density-of-states (MD-DOS) approximation
replaces the 0~K phonons by the vibrational density of states
$g_T(\nu)$ of the MD itself, obtained from the
mass-weighted velocity power spectrum of eight 20-ps windows (velocities
every 10~fs) per temperature, and evaluates the harmonic oscillator
free energy,
\begin{equation}
\begin{split}
  G^{\rm DOS}(T) = {}& E_0(\langle\mathbf{h}\rangle_T)\\
  &+ \int_0^\infty g_T(\nu)\Big[\frac{h\nu}{2}\\
  &\qquad + k_{\rm B}T\ln\!\big(1 - e^{-h\nu/k_{\rm B}T}\big)\Big]d\nu,
\end{split}
  \label{eq:Gdos}
\end{equation}
with $g_T$ normalized to three modes per atom and
$E_0(\langle\mathbf{h}\rangle_T)$ the static energy of the
time-averaged cell $\langle\mathbf{h}\rangle_T$ with relaxed atomic
positions; this is Eq.~(7) of Ref.~\cite{Srinivasan2022} with
temperature-renormalized frequencies.
Details and the underlying data are given in Sec.~\ref{S-si:fe}~\cite{SM}.

\subsection{Vibrational and Thermophysical Properties}
\label{subsec:thermo_methods}

The two ingredients of the free energy, the 0~K phonons in
Eq.~(\ref{eq:Fh}) and the anharmonic energy in Eq.~(\ref{eq:Uanh}),
also determine properties that have been measured for \monoclinic{},
which we use to test them.
The $\Gamma$-point frequencies of the same phonon calculation were
classified by irreducible representation with
phonopy~\cite{Togo2015}; the twelve-atom cell has
$9A_g + 9B_g$ Raman-active and $8A_u + 7B_u$ infrared-active optical
modes, and the Raman frequencies of each symmetry were matched in
order of frequency to the measured ones.
The same phonons give the quantum harmonic heat capacity, entropy,
and enthalpy,
\begin{equation}
  C_V^{\rm h}(T) = k_{\rm B}\sum_{\mathbf{q},s}
  \frac{x_{\mathbf{q}s}^2\,e^{x_{\mathbf{q}s}}}{(e^{x_{\mathbf{q}s}}-1)^2},
  \qquad x_{\mathbf{q}s} = \frac{h\nu_{\mathbf{q}s}}{k_{\rm B}T},
  \label{eq:Cvh}
\end{equation}
and analogous sums for $S$ and $H$, which are compared with
low-temperature calorimetry.
The lattice parameters at finite temperature were taken from the
cell vectors $\mathbf{A}$, $\mathbf{B}$, $\mathbf{C}$ of the 2592-atom
\monoclinic{}-initialized runs ($6\times6\times6$ conventional cells):
$a = |\mathbf{A}|/6$, $b=|\mathbf{B}|/6$, $c=|\mathbf{C}|/6$, and
$\beta = \angle(\mathbf{A},\mathbf{C})$, averaged over the last 500~ps
of each run and over the five seeds.
In the classical MD the enthalpy per atom is
$E_0 + 3k_{\rm B}T + U_{\rm anh}(T)$, so the heat capacity is
$3k_{\rm B} + dU_{\rm anh}/dT$; replacing the classical harmonic part
$3k_{\rm B}$ by Eq.~(\ref{eq:Cvh}) gives the quantum-corrected
\begin{equation}
  C_p(T) \simeq C_V^{\rm h}(T) + \frac{dU_{\rm anh}}{dT},
  \label{eq:Cp}
\end{equation}
with $U_{\rm anh}$ from the fit of Eq.~(\ref{eq:Uanh}).
As a check, $C_p$ was also obtained directly as $dH/dT$ of the
2592-atom runs.

\section{Polymorph Energetics}
\label{sec:validation}

Phase selection begins with the relative energies of the competing
minima.
We test them at increasing distance from the training data: first on
held-out configurations of the dataset, then on a library of 17
polymorphs absent from it, and finally on the low-density six-fold
phases that PBE places close to the ground state and that will reappear
at high temperature.

\subsection{Held-Out Accuracy}
\label{subsec:rmse}

\begin{figure*}[tbp]
  \centering
  \includegraphics[width=0.86\textwidth]{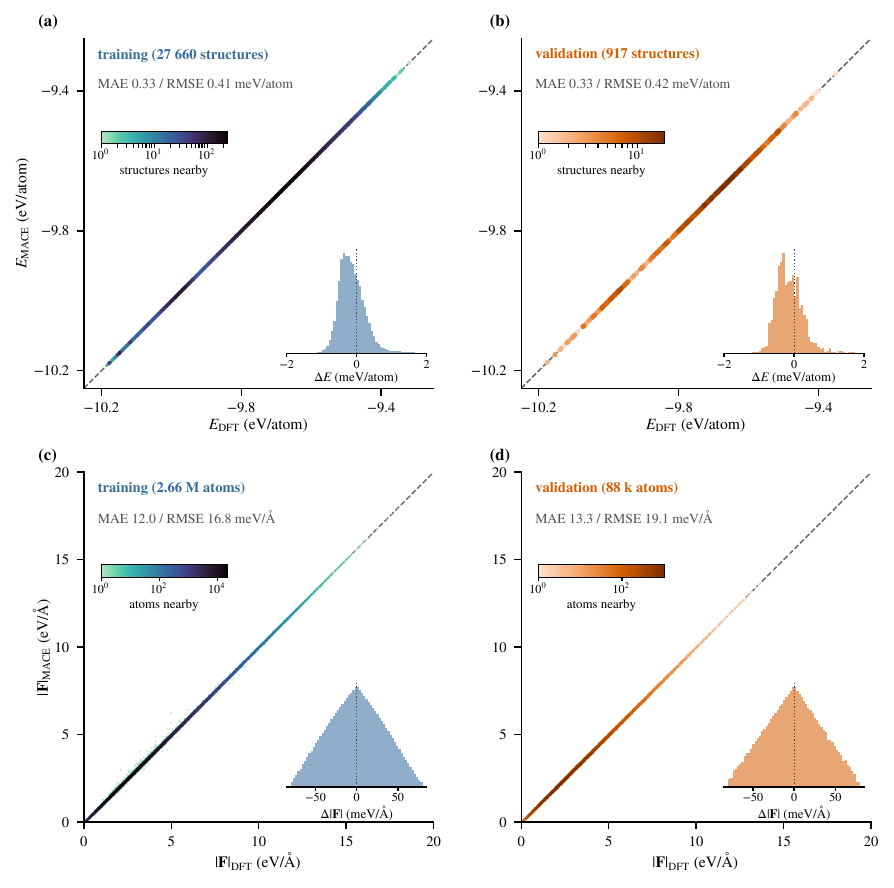}
  \caption{%
    \figtitle{\mace{} reproduces its PBE reference on training and validation data.}
    \mace{} versus DFT (PBE) on the training set ($27\,660$ structures,
    $2.66\times10^{6}$ atoms) and the validation set (917 structures,
    $8.8\times10^{4}$ atoms): energy per atom for (a)~training and
    (b)~validation structures and force magnitude per atom for
    (c)~training and (d)~validation atoms. Every structure or atom is
    drawn as a point, colored by the number of points nearby
    (logarithmic scale). Each panel gives the MAE and RMSE of the plotted
    quantity; dashed lines are parity. Insets: distribution of
    $E_{\rm MACE}-E_{\rm DFT}$ and of
    $|\mathbf{F}|_{\rm MACE}-|\mathbf{F}|_{\rm DFT}$ (logarithmic). The
    energy error against $E_{\rm DFT}$ is shown in
    Fig.~\ref{S-fig:eresid}~\cite{SM}; errors by class are listed in Table~\ref{tab:rmse}.
  }
  \label{fig:parity}
\end{figure*}

On the validation set, the model has mean absolute errors (MAEs) of
0.33~\meVatom{} in energy and 25.2~meV\,\AA$^{-1}$ in the norm of
the force error per atom (12.6~meV\,\AA$^{-1}$ per Cartesian
component), against 0.33~\meVatom{} and 23.1~meV\,\AA$^{-1}$
(11.6~meV\,\AA$^{-1}$) on the training set (Table~\ref{tab:rmse}), and the parity plots of
Fig.~\ref{fig:parity} show no systematic bias on either set.
Energy errors are uniform across classes (0.28--0.62~\meVatom{});
force errors are largest for the disordered and amorphous structures
(26--29~meV\,\AA$^{-1}$), whose environments are the most diverse, and
smallest for the tetragonal and cubic classes.
General-purpose foundation models offer an alternative to a
specialized potential.
Evaluated without fine-tuning on the 27\,660 training structures,
four MACE foundation models---MACE-MP-0a and MACE-MP-0b2, trained on
the Materials Project trajectories~\cite{Batatia2023}; MACE-MPA-0,
trained additionally on sAlex~\cite{Schmidt2024}; and MACE-OMAT-0,
trained on OMat24~\cite{BarrosoLuque2024}---give energy MAEs of
5--25~\meVatom{} and force-component MAEs of
105--179~meV\,\AA$^{-1}$, compared with 0.33~\meVatom{} and
12~meV\,\AA$^{-1}$ for the present model on the same structures
(Sec.~\ref{S-si:foundation}, Table~\ref{S-tab:foundation}, and Fig.~\ref{S-fig:foundation}~\cite{SM}).
The two MACE-MP-0 models (24--25~\meVatom{}) increasingly underestimate
the energies of high-energy configurations, whereas the models trained
on the larger sAlex and OMat24 datasets reduce the energy error to
5--7~\meVatom{}; even so, this error is comparable to the energy
differences between competing polymorphs
(Sec.~\ref{sec:eos}), and the force errors remain nine to fifteen times
larger than ours.
Part of the gap reflects differences between the DFT settings of the
foundation-model datasets and ours, but it shows that, for \hfo{},
fitting to a consistent, material-specific dataset reduces the energy
error by more than an order of magnitude and the force error
by about one.
These errors, however, measure interpolation within the training
distribution.
Phase selection depends instead on whether the model preserves the
relative energies of distinct minima, their response to strain, and
the energies along the pathways that connect them; the rest of this
section and Secs.~\ref{sec:strain}--\ref{sec:competing} test these quantities on
structures absent from the dataset.

\begin{table}[tbp]
  \caption{%
    Per-class mean absolute error (MAE) and
    root-mean-square error (RMSE) of the \mace{}
    \hfo{} force field on the training and validation
    sets.
    Energy errors in \meVatom{}; force errors are the norm
    $|\mathbf{F}_{\rm MACE}-\mathbf{F}_{\rm DFT}|$ per atom in
    meV\,\AA$^{-1}$ (overall per-component MAE 11.6 and
    12.6~meV\,\AA$^{-1}$ for the training and validation sets).
    The crystalline classes are distorted structures of the phase named.
  }
  \label{tab:rmse}
  \footnotesize
  \begin{ruledtabular}
  \begin{tabular}{lrcccc}
      &
      & \multicolumn{2}{c}{$E$ (\meVatom{})}
      & \multicolumn{2}{c}{$|\Delta\mathbf{F}|$ (meV\,\AA$^{-1}$)} \\
    Class & $N$ & MAE & RMSE & MAE & RMSE \\
    \hline
    \multicolumn{6}{l}{\textit{Training set}} \\
    Disord./amorphous & 17056
      & 0.28 & 0.39 & 26.15 & 30.80 \\
    $P2_1/c$      &  4387
      & 0.39 & 0.44 & 19.58 & 23.66 \\
    \pcatwo{}     &  5896
      & 0.40 & 0.44 & 17.88 & 22.32 \\
    \pnmc{}       &   281
      & 0.62 & 0.63 &  3.86 &  4.98 \\
    $Fm\bar{3}m$  &    40
      & 0.56 & 0.56 &  1.09 &  1.33 \\
    \textbf{Overall}        & 27660
      & \textbf{0.33} & \textbf{0.41}
      & \textbf{23.08} & \textbf{27.93} \\
    \hline
    \multicolumn{6}{l}{\textit{Validation set}} \\
    Disord./amorphous &   557
      & 0.29 & 0.40 & 29.34 & 35.29 \\
    $P2_1/c$      &   134
      & 0.39 & 0.44 & 20.86 & 25.98 \\
    \pcatwo{}     &   214
      & 0.40 & 0.44 & 18.53 & 24.19 \\
    \pnmc{}       &    12
      & 0.62 & 0.63 &  3.52 &  4.35 \\
    \textbf{Overall}        &   917
      & \textbf{0.33} & \textbf{0.42}
      & \textbf{25.24} & \textbf{31.49} \\
  \end{tabular}
  \end{ruledtabular}
\end{table}

\subsection{Polymorph Library}
\label{subsec:polymorphs}

\begin{figure*}[tbp]
  \centering
  \includegraphics[width=\textwidth]{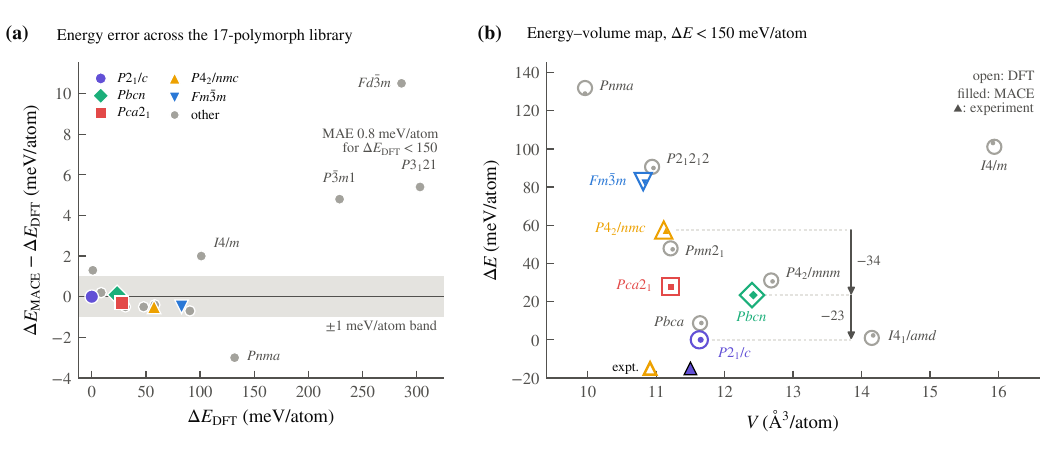}
  \caption{%
    \figtitle{\mace{} reproduces the PBE energetics of the polymorph library.}
    \mace{} versus DFT (PBE) across the polymorph library; energies
    relative to \monoclinic{}.
    (a)~Error of the \mace{} energy at the DFT geometry for all
    structures; the gray band marks $\pm1$~\meVatom{}, and only
    structures more than 100~\meVatom{} above the ground state fall
    outside 2~\meVatom{}.
    (b)~Energy--volume map of the structures within 150~\meVatom{} of
    the ground state, from DFT (open symbols) and after \mace{}
    relaxation (filled).
    Arrows mark the DFT energy steps from \pnmc{} to $Pbcn$ and from
    $Pbcn$ to \monoclinic{} (\meVatom{}), which govern the MD of
    Sec.~\ref{sec:phase}; $Pbcn$ has a 7\% larger volume than
    \monoclinic{}.
    Triangles mark the experimental volumes: \monoclinic{} measured at
    room temperature (filled)~\cite{Stacy1971} and \pnmc{} extrapolated
    to 0~K from high-temperature data
    (open)~\cite{Haggerty2014,Bichelmaier2023}.
    $Pcca$ (unrelaxed in DFT) and $Ccca$ (relaxes to \pnmc{}) are
    omitted.
  }
  \label{fig:polymorphs}
\end{figure*}

At high temperature, or in a strained film, the system can reach
minima other than the four polymorphs of the dataset.
To test whether the model ranks such minima correctly, we compared \mace{} with DFT for
a library of 17 \hfo{} polymorphs, with space groups from
$P2_1/c$ to $Fd\bar{3}m$, Hf coordination from four to nine, and
volumes from 9.96 to 30.6~\AA$^3$/atom; apart from the four polymorphs
of Table~\ref{tab:dataset}, none is in the dataset.
For each structure we evaluated the \mace{} energy at the relaxed DFT
geometry, relaxed positions and cell with \mace{}, and computed the
relaxed-ion elastic tensor with both methods
(Table~\ref{tab:polymorphs}, Fig.~\ref{fig:polymorphs}).
For the twelve non-reference polymorphs within 150~\meVatom{} of the
ground state,
the MAE of the energy relative to \monoclinic{} is 0.8~\meVatom{} (at
most 2.9~\meVatom{}, for $Pnma$) and the relaxed volumes agree to
0.17\% (at most 0.27\%).
For the DFT-relaxed polymorphs, \mace{} relaxation preserves the
final DFT space-group assignments, including cases where the initial
structures had a lower nominal symmetry (Table~\ref{tab:polymorphs},
footnote~a); the unrelaxed $Pcca$ structure transforms to \pnmc{} and
is excluded from the error statistics. Every
structure that is Born-stable in DFT is Born-stable in \mace{}, and the
energy ordering of all low-lying phases is unchanged.
Errors grow only for the highest-energy, lowest-density structures
($P\bar{3}m1$, $Fd\bar{3}m$, $P3_121$; 5--10~\meVatom{} at
230--300~\meVatom{} above the ground state).
The baselines show how demanding this test is (Table~\ref{tab:gap}):
for the same twelve polymorphs GAP$_{\rm a/l}$ deviates by
51~\meVatom{} and reverses 27 of the 78 pairwise orderings, and
GAP$_{\rm mp}$, despite its crystalline training data, deviates by
28~\meVatom{} and reverses 14.

\begin{table*}[t]
  \centering
  \caption{%
    \mace{} versus DFT (PBE) for the 17-structure polymorph library, ordered by
    DFT energy: energy relative to $P2_1/c$ ($\Delta E$, \meVatom{}; \mace{} at
    the DFT geometry), volume ($V$, \AA$^3$/atom; \mace{} after relaxation), the
    largest relative deviation among the conventional lattice parameters $a$, $b$,
    $c$ ($\delta_{\max}$, \%), the Voigt--Reuss--Hill bulk and shear moduli
    ($B_H$, $G_H$, GPa; relaxed-ion, $\pm1\%$ finite strain), and the smallest
    eigenvalue of the elastic tensor ($\lambda_{\min}$, GPa; DFT\,/\,\mace{}),
    positive for a Born-stable structure.
    For the DFT-relaxed structures, \mace{} relaxation preserves the
    DFT space group.
    $^a$The relaxed DFT structure has higher symmetry
    ($Ccca \to P4_2/nmc$, $P2_12_12 \to P\bar{4}2_1m$, $P3_121 \to P6_422$).
    $^b$Unrelaxed in DFT; relaxes to $P4_2/nmc$ under \mace{}; excluded from
    the error summary.
    $^c$Structures within 150~\meVatom{} of the ground state ($\Delta E$ excludes the $P2_1/c$ reference); over all 15 non-reference structures,
    2.0~\meVatom{} and 0.37\%.
    Full energies, lattice parameters, and elastic tensors: Secs.~\ref{S-si:polymorphs} and \ref{S-si:elastic} and Tables~\ref{S-tab:polymorphs_full}, \ref{S-tab:lattice_full}, and~\ref{S-tab:Cij}~\cite{SM}.
  }
  \label{tab:polymorphs}
  \footnotesize
  \begin{ruledtabular}
  \begin{tabular}{lrrrrrrrrrrc}
    & & \multicolumn{2}{c}{$\Delta E$} & \multicolumn{2}{c}{$V$} & $\delta_{\max}$
      & \multicolumn{2}{c}{$B_H$} & \multicolumn{2}{c}{$G_H$} & $\lambda_{\min}$ \\
    \cmidrule(lr){3-4}\cmidrule(lr){5-6}\cmidrule(lr){8-9}\cmidrule(lr){10-11}
    Phase & $N$ & DFT & \mace{} & DFT & \mace{} & (\%) & DFT & \mace{} & DFT & \mace{} & DFT / \mace{} \\
    \hline
    $P2_1/c$ & 12 & 0.0 & 0.0 & 11.63 & 11.65 & 0.05 & 211.0 & 212.6 & 101.2 & 101.7 & 81.1 / 81.6 \\
    $I4_1/amd$ & 12 & 1.0 & 2.3 & 14.15 & 14.17 & 0.06 & 193.1 & 192.1 & 50.6 & 49.6 & 31.0 / 28.9 \\
    $Pbca$ & 24 & 8.7 & 8.8 & 11.64 & 11.66 & 0.06 & 228.0 & 227.2 & 105.1 & 105.5 & 77.6 / 78.7 \\
    $Pbcn$ & 12 & 23.4 & 23.4 & 12.40 & 12.42 & 0.04 & 194.2 & 194.1 & 82.3 & 81.6 & 69.2 / 69.5 \\
    $Pca2_1$ & 12 & 27.8 & 27.5 & 11.21 & 11.22 & 0.05 & 224.3 & 223.0 & 113.5 & 113.1 & 88.2 / 88.1 \\
    $P4_2/mnm$ & 6 & 31.1 & 30.6 & 12.68 & 12.70 & 0.05 & 223.2 & 224.8 & 104.0 & 104.9 & 83.7 / 84.3 \\
    $Pmn2_1$ & 6 & 47.9 & 47.4 & 11.21 & 11.24 & 0.09 & 250.4 & 250.5 & 102.6 & 102.1 & 91.2 / 89.8 \\
    $P4_2/nmc$ & 6 & 57.5 & 57.1 & 11.11 & 11.14 & 0.10 & 190.9 & 191.6 & 63.6 & 59.8 & 18.1 / 14.8 \\
    $Ccca$$^a$ & 12 & 58.2 & 57.7 & 11.11 & 11.14 & 0.09 & 191.1 & 191.7 & 61.7 & 60.0 & 16.4 / 15.0 \\
    $Fm\bar{3}m$ & 12 & 82.9 & 82.4 & 10.81 & 10.83 & 0.06 & 267.7 & 269.1 & 117.1 & 116.9 & 70.4 / 70.3 \\
    $P2_12_12$$^a$ & 12 & 90.6 & 90.0 & 10.94 & 10.96 & 0.07 & 225.7 & 227.8 & 78.0 & 83.0 & 45.3 / 58.2 \\
    $I4/m$ & 24 & 101.1 & 103.1 & 15.94 & 15.92 & 0.09 & 117.6 & 116.2 & 36.1 & 31.2 & 10.9 / 4.8 \\
    $Pnma$ & 12 & 131.9 & 129.0 & 9.96 & 9.96 & 0.16 & 240.1 & 245.8 & 97.8 & 99.0 & 52.6 / 50.6 \\
    $Pcca$$^b$ & 12 & 193.4 & 193.7 & 11.11 & 11.14 & --- & --- & --- & --- & --- & --- \\
    $P\bar{3}m1$ & 3 & 228.8 & 233.6 & 15.97 & 15.53 & --- & --- & --- & --- & --- & --- \\
    $Fd\bar{3}m$ & 24 & 286.0 & 296.5 & 30.55 & 30.44 & --- & 85.9 & 88.4 & 13.8 & 14.1 & 17.2 / 17.8 \\
    $P3_121$$^a$ & 9 & 303.1 & 308.5 & 25.04 & 24.89 & --- & 70.7 & 76.2 & 12.6 & 14.1 & 10.2 / 12.6 \\
    \hline
    MAE (max) & & \multicolumn{2}{c}{0.8 (2.9)$^c$} & \multicolumn{2}{c}{0.17\% (0.27\%)$^c$} & 0.07 (0.16) & \multicolumn{2}{c}{1.8 (5.7)} & \multicolumn{2}{c}{1.5 (5.0)} & \\
  \end{tabular}
  \end{ruledtabular}
\end{table*}

\begin{table*}[t]
  \centering
  \caption{%
    Transfer of two GAPs for \hfo{} (GAP$_{\rm a/l}$~\cite{Sivaraman2020}
    and GAP$_{\rm mp}$~\cite{Sivaraman2021}; Sec.~\ref{subsec:baselines})
    to the 13 polymorphs within 150~\meVatom{} of the ground state,
    compared with DFT (PBE) and \mace{}: energy relative to \monoclinic{}
    at the DFT geometry ($\Delta E$), volume $V$ (\AA$^3$/atom) and space
    group after relaxation, and smallest eigenvalue of the elastic tensor
    ($\lambda_{\min}$, negative if the structure is not Born-stable).
    Summary rows give the errors in the polymorph energies, the 78
    pairwise orderings, the elastic constants, and the energies along the
    six transformation paths; all quantities are defined in
    Sec.~\ref{S-si:gap}~\cite{SM}.
    $^a$Relaxed DFT structure $P\bar{4}2_1m$ (Table~\ref{tab:polymorphs}).
  }
  \label{tab:gap}
  \footnotesize
  \begin{ruledtabular}
  \begin{tabular}{lrrrrlrrrrr}
    & \multicolumn{4}{c}{$\Delta E$ (\meVatom{})} & \multicolumn{3}{c}{Relaxed} & \multicolumn{3}{c}{$\lambda_{\min}$ (GPa)} \\
    \cmidrule(lr){2-5}\cmidrule(lr){6-8}\cmidrule(lr){9-11}
    Phase & DFT & \mace{} & GAP$_{\rm a/l}$ & GAP$_{\rm mp}$ & GAP$_{\rm a/l}$ & $V$ & $V_{\rm mp}$ & DFT & GAP$_{\rm a/l}$ & GAP$_{\rm mp}$ \\
    \hline
    $P2_1/c$      & 0.0   & 0.0   & 0.0      & 0.0   & $Fm\bar{3}m$   & 9.43  & 11.57 & 81.1 & 58.9     & 79.2 \\
    $I4_1/amd$    & 1.0   & 2.3   & 2.8      & 60.9  & $I4_1/amd$     & 15.99 & 14.45 & 31.0 & $-92.6$  & $-4.8$ \\
    $Pbca$        & 8.7   & 8.8   & $-2.9$   & 15.6  & $Fm\bar{3}m$   & 9.43  & 11.63 & 77.6 & 58.3     & 73.7 \\
    $Pbcn$        & 23.4  & 23.4  & 17.9     & 14.0  & $Pbcn$         & 12.45 & 12.25 & 69.2 & 29.7     & 79.2 \\
    $Pca2_1$      & 27.8  & 27.5  & 10.7     & 19.4  & $Fm\bar{3}m$   & 9.43  & 10.95 & 88.2 & $-125.5$ & 81.5 \\
    $P4_2/mnm$    & 31.1  & 30.6  & $-28.2$  & 67.4  & $P4_2/mnm$     & 13.84 & 13.65 & 83.7 & $-69.5$  & 50.6 \\
    $Pmn2_1$      & 47.9  & 47.4  & 39.2     & 54.2  & $Fm\bar{3}m$   & 9.43  & 11.29 & 91.2 & $-27.5$  & 89.0 \\
    $P4_2/nmc$    & 57.5  & 57.1  & 12.1     & 66.7  & $Fm\bar{3}m$   & 9.43  & 11.38 & 18.1 & 149.8    & 11.5 \\
    $Ccca$        & 58.2  & 57.7  & 13.2     & 67.4  & $Fm\bar{3}m$   & 9.44  & 11.39 & 16.4 & 147.7    & 10.5 \\
    $Fm\bar{3}m$  & 82.9  & 82.4  & $-170.7$ & 98.9  & $Fm\bar{3}m$   & 9.44  & 11.13 & 70.4 & 180.8    & 74.8 \\
    $P2_12_12$$^a$ & 90.6 & 90.0  & 126.1    & 65.6  & $P\bar{4}2_1m$ & 8.48  & 10.84 & 45.3 & $-263.6$ & $-1017$ \\
    $I4/m$        & 101.1 & 103.1 & 11.1     & 198.2 & $I4/m$         & 16.72 & 16.56 & 10.9 & $-17.7$  & $-54.1$ \\
    $Pnma$        & 131.9 & 129.0 & 93.3     & 81.6  & $Pnma$         & 7.97  & 10.04 & 52.6 & $-333.1$ & 18.5 \\
    \hline
    $\Delta E$ MAE (max) & & 0.8 (2.9) & 51 (254) & 28 (97) & & & & & & \\
    Spearman / reversed pairs & & 1.00 / 0 & 0.46 / 27 & 0.82 / 14 & & & & & & \\
    $C_{ij}$ MAE (GPa) & & 2.3 & 119 & 86 & & & & & & \\
    Path MAE (\meVatom{}) & & 0.2 & 19 & 7.1 & & & & & & \\
  \end{tabular}
  \end{ruledtabular}
\end{table*}

\subsection{Six-Fold Coordinated Phases in the PBE Landscape}
\label{subsec:sixfold}

Two features of the PBE landscape, both reproduced by \mace{}, are
central to the simulations of Sec.~\ref{sec:phase}.
First, the $\alpha$-PbO$_2$-type $Pbcn$ phase, with six-fold
coordinated Hf, lies only 23.4~\meVatom{} above \monoclinic{}
(\mace{}: 23.4) and 34.2~\meVatom{} \emph{below} tetragonal \pnmc{}
(\mace{}: 33.7), at a volume 7\% larger than that of \monoclinic{}
(Table~\ref{tab:polymorphs}).
It is also mechanically softer than \monoclinic{}, in both bulk
($B_H = 194$ versus 211~GPa) and shear ($G_H = 82$ versus 101~GPa;
Table~\ref{S-tab:elastic}~\cite{SM}).
Second, PBE places other open, low-coordination structures close to
the ground state, most strikingly an $I4_1/amd$ phase
1.0~\meVatom{} above \monoclinic{} at 14.15~\AA$^3$/atom
[Fig.~\ref{fig:polymorphs}(b)].

Both features agree with the analysis of Tang
\textit{et al.}~\cite{Tang2026}, whose structure search with a
PBE-trained Allegro potential found the same low-density $I4_1/amd$
phase (42.5~\AA$^3$ per formula unit, 14.2~\AA$^3$/atom) and placed it
17~meV per formula unit (5.7~\meVatom{}) \emph{below} \monoclinic{},
with $Pbcn$ 17~\meVatom{} above.
We find $I4_1/amd$ 0.8--1.0~\meVatom{} above \monoclinic{} and $Pbcn$
23.4~\meVatom{} above.
The two sets of calculations differ in cutoff, $k$-point sampling, and
smearing, and a difference of a few \meVatom{} between phases whose
volumes differ by 20\% is within what such settings can change; both
show that within PBE the ordering of \monoclinic{} and $I4_1/amd$ is
not robust and that the six-fold phases are anomalously low in
energy.
Tang \textit{et al.}\ further showed that PBEsol, LDA, and SCAN raise
$I4_1/amd$ and $Pbcn$ well above \monoclinic{}, and traced the error to
the preference of PBE for large volumes.
\mace{} reproduces our PBE energy of $I4_1/amd$ to 1.3~\meVatom{}, its
largest error among the phases within 60~\meVatom{} of the ground state, and keeps \monoclinic{} as
the ground state.
The static landscape thus contains a low-lying six-fold basin between
\monoclinic{} and \pnmc{}.
Because the six-fold phases are less dense than \monoclinic{}, their
place in this landscape depends on volume, which brings us to the
response to strain.

\section{Response to Strain}
\label{sec:strain}

The relative stability of the \hfo{} polymorphs changes with volume and
stress, which in films are set by substrates, electrodes, dopants, and
grain boundaries; in epitaxial Hf$_{0.5}$Zr$_{0.5}$O$_2$, domain matching
at the interface selects the polar phase~\cite{BilloReta2026}.
We test the model on three measures of this response: equations of
state under hydrostatic strain, the enthalpy ordering they imply under
pressure and tension, and the elastic constants that govern small
strains.

\subsection{Equations of State}
\label{sec:eos}

The equations of state give the energy of each minimum as a function
of volume, which sets the driving force for a transformation and its
coupling to the cell.
We computed equations of state for ten polymorphs: the four
experimentally established phases (\monoclinic{}, \pcatwo{}, \pnmc{},
$Fm\bar{3}m$); the six-fold $Pbcn$ phase; the high-pressure $Pbca$ and
cotunnite $Pnma$ phases; the polar $Pmn2_1$ phase; and the low-density
$I4_1/amd$ and $P4_2/mnm$ phases---every polymorph within
150~\meVatom{} of the ground state in the polymorph library of
Sec.~\ref{subsec:polymorphs} except two that relax to other phases.
For each, the PBE-relaxed cell was scaled to 11 volumes within
$\pm6\%$ of equilibrium, and at each volume the cell shape and atomic
positions were relaxed at fixed volume with VASP (\texttt{ISIF = 4})
and with \mace{}, keeping the space group of the starting structure.
None of these 110 structures is in the dataset.
Third-order Birch--Murnaghan fits~\cite{Birch1947} give the
equilibrium volume $V_0$, bulk modulus $B_0$, and energy $\Delta E$
relative to the monoclinic minimum (Table~\ref{tab:eos}; the fitting
form is given in Table~\ref{S-tab:nt_formulas}~\cite{SM}).
At the largest volume, \pcatwo{} relaxed into $Pbcn$ with both
methods, and that point is excluded from its fit.

\begin{figure*}[t]
  \centering
  \includegraphics[width=\textwidth]{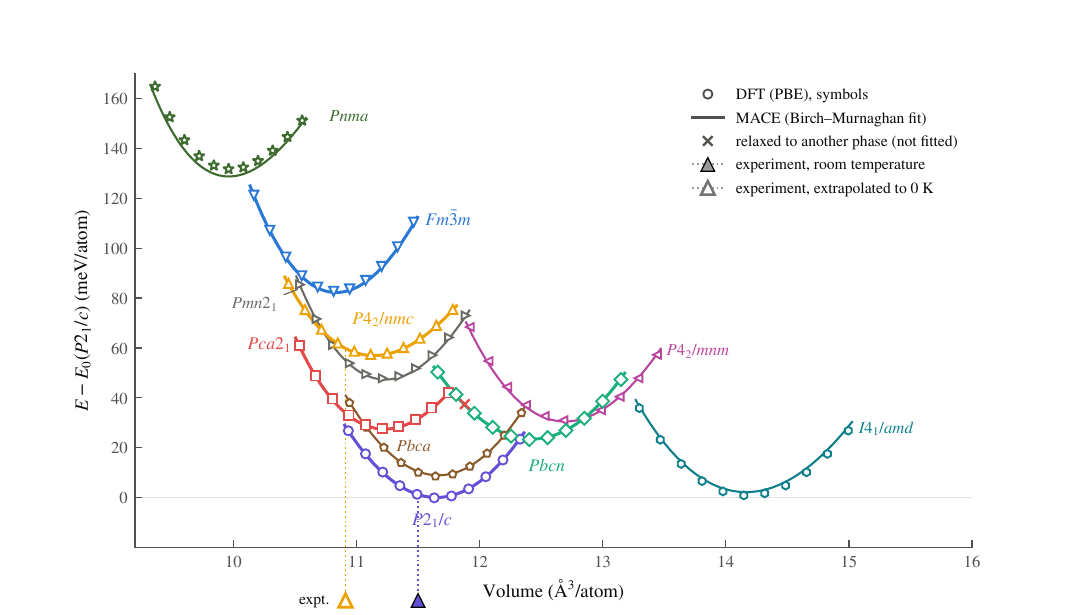}
  \caption{%
    \figtitle{\mace{} follows the PBE equations of state of ten polymorphs.}
    Equations of state of ten \hfo{} polymorphs with cell shape and
    atomic positions relaxed at each volume: energy relative to the
    $P2_1/c$ minimum from DFT (PBE, open symbols, one shape per phase) and
    Birch--Murnaghan fits to \mace{} at the same volumes (lines; thicker
    for the five phases discussed in the text).
    The cross marks the \pcatwo{} volume that relaxed into $Pbcn$,
    excluded from the fit.
    Over all 110 volumes, \mace{} agrees with DFT to 0.67~\meVatom{}
    on average (Table~\ref{tab:eos}).
    Triangles below the volume axis, with dotted lines up to the
    corresponding curve, mark the experimental volumes: \monoclinic{}
    measured at room temperature (filled)~\cite{Stacy1971} and \pnmc{}
    extrapolated to 0~K from high-temperature data
    (open)~\cite{Haggerty2014,Bichelmaier2023}.
  }
  \label{fig:eos}
\end{figure*}

Over all 110 volumes, \mace{} reproduces the DFT energies relative to
the monoclinic minimum with an MAE of 0.67~\meVatom{}, the largest
deviation (4.2~\meVatom{}) occurring at the most compressed volume of
$Pnma$ (Fig.~\ref{fig:eos} and Table~\ref{tab:eos}).
Across the ten phases, $V_0$ agrees to 0.04\% on average, $B_0$ to
1.6~GPa, and $\Delta E$ to 0.7~\meVatom{}, and the ordering of the
minima is identical,
\begin{multline}
  P2_1/c < I4_1/amd < Pbca < Pbcn < Pca2_1 \\
  < P4_2/mnm < Pmn2_1 < P4_2/nmc \\ < Fm\bar{3}m < Pnma ,
  \label{eq:stability}
\end{multline}
with \pcatwo{}, \pnmc{}, and $Fm\bar{3}m$ at 27.7, 57.4, and
82.7~\meVatom{} above \monoclinic{} in DFT and within 0.5~\meVatom{} of
these values in \mace{}.
The subsequence $P2_1/c < Pbca < \text{\pcatwo{}} < \text{\pnmc{}} <
Fm\bar{3}m$ agrees with the PBE results of Wu
\textit{et al.}~\cite{Wu2021}.
The DFT volumes of \monoclinic{}, \pnmc{}, and $Fm\bar{3}m$ (11.65,
11.14, and 10.83~\AA$^3$/atom) agree with previous PBE values (11.68,
11.23, and 10.89~\AA$^3$/atom~\cite{Bichelmaier2023}) and show the
known PBE overestimate.
The volume of \monoclinic{} measured at room temperature is
11.50--11.53~\AA$^3$/atom~\cite{Stacy1971,Ruh1970,Akahama2020}; the
300~K MD volume of the model, 11.73~\AA$^3$/atom
(Sec.~\ref{sec:phase}), exceeds it by 1.8--2.0\%, and the static
0~K value by 1.0--1.3\%.
The measured expansion coefficients of \monoclinic{} near room
temperature~\cite{Haggerty2014} imply a contraction of less than
0.3\% on cooling to 0~K, so the overestimate at 0~K is 1.3--1.6\%;
the value 11.39~\AA$^3$/atom obtained in Ref.~\cite{Bichelmaier2023} by
extrapolating the high-temperature fits of Ref.~\cite{Haggerty2014} to
0~K lies 1\% below the room-temperature measurements.
Tetragonal \pnmc{} is measured only at high temperature; the same
extrapolation gives 10.91~\AA$^3$/atom~\cite{Bichelmaier2023}, 2.1\%
below the DFT volume.
The relaxed bulk modulus of \monoclinic{}, 194~GPa, lies within the
experimental range of 187--197~GPa~\cite{Akahama2020}; rigidly
scaled cells give 252~GPa, 30\% higher
(Sec.~\ref{S-si:clamped}, Fig.~\ref{S-fig:eos_clamped}, and Table~\ref{S-tab:eos_clamped}~\cite{SM}).
For $P2_1/c$, $Pbca$, $Pbcn$, and $Pnma$ the fitted pressure
derivative $B_0'$ lies outside the usual range of 3.5--6 ($-1.4$ to
$-0.7$ for the first three, $\approx 9$ for $Pnma$) in DFT and \mace{}
alike; we attribute this to internal structural changes within
$\pm6\%$ of $V_0$, such as Hf--O bonds entering or leaving the first
shell, which a single Birch--Murnaghan form cannot separate from the
pressure derivative.
That \mace{} reproduces even these anomalous values shows that it
follows the shape of each DFT curve, not only its minimum.

\begin{table}[t]
  \centering
  \caption{%
    Equation-of-state parameters of ten \hfo{} polymorphs from DFT
    (PBE) and \mace{}, from Birch--Murnaghan fits to the relaxed
    energy--volume curves of Fig.~\ref{fig:eos}:
    equilibrium volume $V_0$ (\AA$^3$/atom), bulk modulus $B_0$
    (GPa), and energy relative to the $P2_1/c$ minimum $\Delta E$
    (\meVatom{}), ordered by $\Delta E$.
    $^a$Largest volume excluded (relaxes into $Pbcn$).
  }
  \label{tab:eos}
  \begin{ruledtabular}
  \begin{tabular}{lcccccc}
      & \multicolumn{2}{c}{$V_0$} & \multicolumn{2}{c}{$B_0$}
      & \multicolumn{2}{c}{$\Delta E$} \\
    \cmidrule(lr){2-3}\cmidrule(lr){4-5}\cmidrule(lr){6-7}
    Phase & DFT & \mace{} & DFT & \mace{} & DFT & \mace{} \\
    \hline
    $P2_1/c$ & 11.65 & 11.65 & 194 & 194 & 0.0 & 0.0 \\
    $I4_1/amd$ & 14.17 & 14.16 & 190 & 189 & 0.8 & 2.1 \\
    $Pbca$ & 11.67 & 11.67 & 211 & 211 & 8.7 & 8.9 \\
    $Pbcn$ & 12.43 & 12.42 & 186 & 185 & 23.4 & 23.4 \\
    \pcatwo{}$^a$ & 11.23 & 11.23 & 215 & 216 & 27.7 & 27.4 \\
    $P4_2/mnm$ & 12.71 & 12.70 & 219 & 220 & 31.0 & 30.5 \\
    $Pmn2_1$ & 11.23 & 11.23 & 243 & 245 & 47.9 & 47.3 \\
    \pnmc{} & 11.14 & 11.14 & 181 & 183 & 57.4 & 56.9 \\
    $Fm\bar{3}m$ & 10.83 & 10.83 & 268 & 269 & 82.7 & 82.2 \\
    $Pnma$ & 9.98 & 9.96 & 225 & 233 & 131.9 & 128.8 \\
  \end{tabular}
  \end{ruledtabular}
\end{table}

\subsection{Phase Stability under Pressure and Tension}
\label{subsec:pressure}

Enthalpies from DFT, combined with high-pressure diffraction, identify
pressure-induced transformations in oxides, such as that of
$\beta$-eucryptite to a polar orthorhombic $Pna2_1$
structure~\cite{Chen2016}; in \hfo{}, Raman spectroscopy shows
transitions of the monoclinic phase to orthorhombic structures at about
4 and 12~GPa~\cite{Arashi1992,Jayaraman1993}.
The equations of state give the enthalpy $H = E + PV$ of each phase as
a function of hydrostatic pressure within the sampled volume range,
about $-10$ to $+12$~GPa (Sec.~\ref{S-si:enthalpy} and Table~\ref{S-tab:enthalpy}~\cite{SM}).
Compression favors the dense phases: relative to \monoclinic{}, the
enthalpy of ferroelectric \pcatwo{} falls from 27.7~\meVatom{} at zero
pressure to 15.3~\meVatom{} at 5~GPa and 5.1~\meVatom{} at 10~GPa, that
of \pnmc{} from 57.4 to 27.1~\meVatom{}, and that of cotunnite $Pnma$
from 132 to 34~\meVatom{}, while \monoclinic{} remains the lowest phase
over the sampled range.
Tension favors the open phases: $I4_1/amd$ falls below \monoclinic{}
just below zero pressure ($-0.1$~GPa), and $Pbcn$ and $P4_2/mnm$ at
$-4.7$~GPa.
\mace{} reproduces each of these crossing pressures to within 0.1~GPa
and the enthalpy differences at $-5$, 0, 5, and 10~GPa to within
1.5~\meVatom{}, except for the high-energy $Pnma$ (up to
3.6~\meVatom{}).
Two consequences bear on phase selection.
Compressive stress, one of the mechanical routes to the ferroelectric
phase in films~\cite{Liu2019}, brings \pcatwo{} within a few \meVatom{}
of \monoclinic{}, and the model follows this change quantitatively.
Conversely, the PBE volume overestimate, 1.3--2\% (Sec.~\ref{sec:eos}),
corresponds, at $B_0 = 194$~GPa, to a tension of 2.5--4~GPa, comparable to
the 4~GPa correction applied in Ref.~\cite{Bichelmaier2023}; on the PBE landscape
this tension moves the low-density six-fold phases toward the ground
state, a point we return to in Sec.~\ref{sec:phase}.

\subsection{Lattice Parameters and Elastic Constants}
\label{sec:mechanical}

\emph{Lattice parameters.}
Across all thirteen relaxed polymorphs within 150~\meVatom{} of the
ground state, the lattice parameters agree with DFT to 0.07\% on
average and at most 0.16\% (Table~\ref{S-tab:lattice_full}~\cite{SM}).
For the four main phases and $Pbcn$ (Table~\ref{S-tab:lattice}~\cite{SM}) every
lattice parameter is within 0.006~\AA{} and the monoclinic angle within
$0.01^\circ$, and our DFT values agree with the PBE results of Wu
\textit{et al.}\ at the same cutoff to within 0.7\%~\cite{Wu2021}.

\begin{figure*}[tp]
  \centering
  \includegraphics[width=\textwidth]{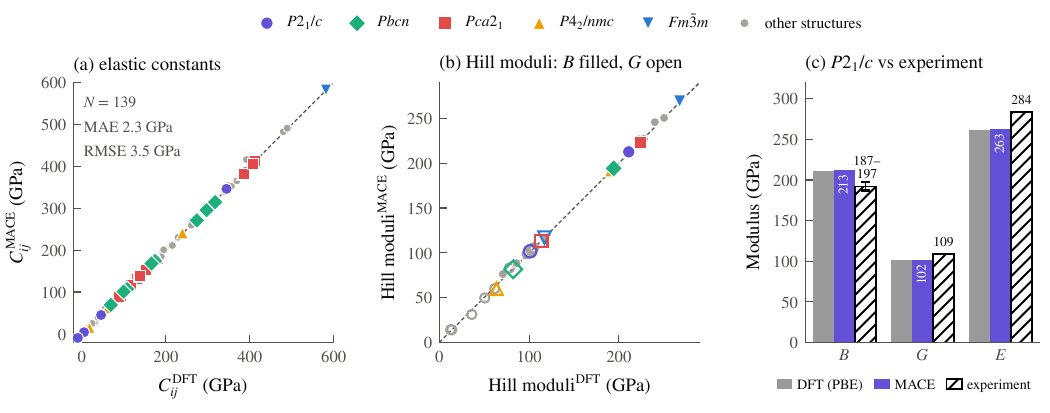}
  \caption{%
    \figtitle{\mace{} elastic constants agree with PBE to a few GPa.}
    Relaxed-ion elastic constants from \mace{} versus DFT (PBE)
    for 15 \hfo{} polymorphs, computed with the same $\pm1\%$
    finite-strain protocol.
    (a)~All 139 non-zero independent components $C_{ij}$;
    MAE 2.3~GPa, RMSE 3.5~GPa.
    (b)~Voigt--Reuss--Hill bulk (filled) and shear (open) moduli.
    Colored symbols are the phases of Table~\ref{S-tab:elastic}~\cite{SM};
    the dashed line is parity.
    (c)~Polycrystalline moduli of \monoclinic{} (Hill bulk $B$, shear
    $G$, and Young's $E = 9BG/(3B+G)$) from DFT and \mace{} compared
    with experiment: $B$ from high-pressure diffraction (range
    187--197~GPa~\cite{Akahama2020}), $G$ and $E$
    from sonic resonance on dense ceramics extrapolated to zero
    porosity~\cite{Dole1977}. Printed values are \mace{} (inside the
    bars) and experiment; the DFT values agree with \mace{} to within
    2~GPa (Table~\ref{S-tab:elastic}~\cite{SM}).
  }
  \label{fig:elastic}
\end{figure*}

\emph{Elastic constants.}
\label{subsec:elastic}
The relaxed-ion elastic tensors were computed with DFT and \mace{} by
the same finite-strain protocol ($\pm1\%$ Voigt strains, ions relaxed
at fixed cell, $C_{ij}$ from stress differences).
Over all 139 non-zero independent components of the 15 polymorphs for
which tensors were computed, \mace{} has an MAE of 2.3~GPa (RMSE
3.5~GPa; median relative error 1.2\%), and the Hill bulk and shear
moduli agree to 1.8 and 1.5~GPa (Fig.~\ref{fig:elastic}).
For the five phases of Table~\ref{S-tab:elastic} (Sec.~\ref{S-si:elastic}~\cite{SM}), every constant larger
than 50~GPa is within 2\% of DFT and the small ones---the monoclinic
couplings and the soft $C_{44}$ of \pnmc{} (18.1~GPa in DFT,
14.8~GPa in \mace{})---are within 3.3~GPa.
The largest deviation in the library, 24~GPa for $C_{33}$ of $Pnma$,
occurs far above the ground state.
For comparison, the deep potential of Wu \textit{et al.}\ deviated from
its PBE reference by 10--28\% for several monoclinic constants and by
up to 16\% for $Pbcn$~\cite{Wu2021}, whose DFT values agree with ours
to a few percent.
Against experiment [Fig.~\ref{fig:elastic}(c)], the polycrystalline
shear and Young's moduli of \monoclinic{}, 102 and 263~GPa, lie 7\%
below the values measured on dense ceramics (109 and
284~GPa~\cite{Dole1977}), as expected for PBE with its 1.3--2\% larger
volume; the corresponding Debye temperature, 467~K, is 3.5\% below the
484~K derived from those measurements~\cite{Dole1977}.
The Hill bulk modulus (213~GPa) exceeds the bulk modulus from the
relaxed equation of state (194~GPa, Sec.~\ref{sec:eos}), which lies
within the experimental 187--197~GPa~\cite{Akahama2020}; the
difference reflects the anomalous curvature of the monoclinic
energy--volume curve over $\pm6\%$ of $V_0$ discussed there, whereas
the elastic constants probe only $\pm1\%$ strains.
The two GAPs miss the elastic constants by 119 and 86~GPa, and seven
and five of their fifteen tensors are not positive definite
(Table~\ref{tab:gap}); GAP$_{\rm mp}$, in addition, gives \monoclinic{}
no energy minimum within $\pm6\%$ of the DFT volume.
The elastic constants are the long-wavelength limit of the lattice
dynamics: the soft $C_{44}$ of \pnmc{} in particular reappears as a
low-lying acoustic branch of its phonon dispersion, to which we now
turn.

\section{Lattice Dynamics}
\label{sec:lattice}

Energetics and strain characterize the minima of the landscape; its
curvature at each minimum, probed by the phonons, sets the vibrational
entropy that enters the free energy at finite temperature and decides
whether a phase is dynamically stable at all.

\begin{figure*}[tp]
  \centering
  \includegraphics[width=0.9\textwidth]{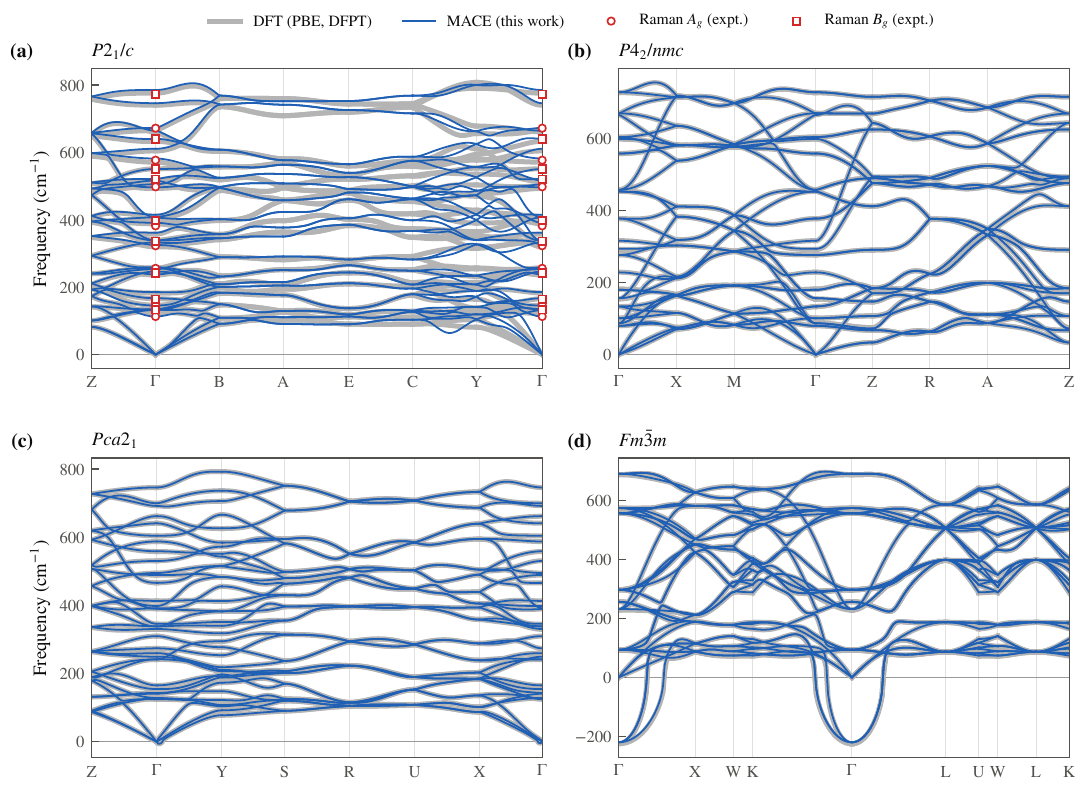}
  \caption{%
    \figtitle{\mace{} phonon dispersions agree with PBE.}
    Phonon dispersions of (a)~\monoclinic{}, (b)~\pnmc{}, (c)~\pcatwo{},
    and (d)~$Fm\bar{3}m$ from DFT (PBE, density-functional perturbation
    theory; thick gray) and \mace{} (blue), both on $2\times2\times2$
    supercells of 12-atom cells. Open red symbols in (a) are the
    measured Raman modes of \monoclinic{} ($A_g$ circles, $B_g$ squares;
    Refs.~\cite{Arashi1992,Jayaraman1993}; see also Fig.~\ref{S-fig:raman}~\cite{SM}),
    drawn at $\Gamma$; the values are listed in Table~\ref{tab:raman}.
    Paths for \monoclinic{} and \pcatwo{} follow Ref.~\cite{Wu2021}, and
    those for \pnmc{} and $Fm\bar{3}m$ follow
    Ref.~\cite{Setyawan2010}; in the 12-atom $Fm\bar{3}m$ cell the
    zone-boundary instability folds onto $\Gamma$.
    \mace{} follows DFT on every branch, including the imaginary modes of
    $Fm\bar{3}m$. The same comparison for the GAP of
    Ref.~\cite{Sivaraman2020} is Fig.~\ref{S-fig:gapph}~\cite{SM}.
  }
  \label{fig:phonon}
\end{figure*}

\label{subsec:phonon}
Harmonic phonon dispersions of the four main polymorphs were computed
with \textsc{phonopy}~\cite{Togo2015} in $2\times2\times2$ supercells
(96 atoms) of 12-atom cells (for \pnmc{}, the fluorite-related
$\sqrt{2}\times\sqrt{2}\times1$ setting of the 6-atom cell), from DFT
force constants by
density-functional perturbation theory (\textsc{vasp}
\texttt{IBRION}\,=\,8) and from \mace{} forces by 0.01-\AA{} finite
displacements in the same cells, so that the two dispersions are
compared at identical structures (Fig.~\ref{fig:phonon}).
\mace{} reproduces the DFT dispersions over the full frequency range;
the largest deviations occur in the O-dominated optical branches of
\monoclinic{} above 600~cm$^{-1}$.
For \pnmc{} it follows all branches, including the low-lying
transverse acoustic branch associated with the small $C_{44}$, and for
$Fm\bar{3}m$ both methods give imaginary modes down to
$\approx -200$~cm$^{-1}$, the known instability of the cubic phase at
0~K.
GAP$_{\rm a/l}$ reverses this pattern, giving \pnmc{} imaginary modes
down to $-144$~cm$^{-1}$ and $Fm\bar{3}m$ none
(Fig.~\ref{S-fig:gapph}~\cite{SM}); GAP$_{\rm mp}$ recovers the correct
stability of all four phases, with frequency errors of 8--22~cm$^{-1}$
against 29--44~cm$^{-1}$ for GAP$_{\rm a/l}$.
At $\Gamma$, the 18 Raman-active modes of \monoclinic{} lie
9~cm$^{-1}$ (2.4\%) below the measured
frequencies~\cite{Arashi1992,Jayaraman1993} on average, every one of
them low [Fig.~\ref{fig:phonon}(a),
Table~\ref{tab:raman}, and Fig.~\ref{S-fig:raman}~\cite{SM}], the softening expected from the
larger PBE volume; LDA overestimates the same modes by about
21~cm$^{-1}$~\cite{Zhao2002}.

\begin{table}[tbp]
  \caption{Raman-active $\Gamma$-point frequencies of \monoclinic{}
  (cm$^{-1}$): \mace{} (this work), LDA~\cite{Zhao2002}, and
  experiment.$^a$}
  \label{tab:raman}
  \begin{ruledtabular}
  \begin{tabular}{ccccccc}
    & \multicolumn{3}{c}{$A_g$} & \multicolumn{3}{c}{$B_g$} \\
    $n$ & \mace{} & LDA & Expt. & \mace{} & LDA & Expt. \\
    \hline
    1 & 112 & 128 & 113 & 126 & 131 & 133 \\
    2 & 128 & 142 & 133 & 162 & 175 & 164 \\
    3 & 144 & 152 & 149 & 240 & 250 & 242 \\
    4 & 252 & 261 & 256 & 328 & 380 & 336 \\
    5 & 316 & 326 & 323 & 391 & 424 & 398 \\
    6 & 376 & 423 & 382 & 509 & 533 & 520 \\
    7 & 489 & 514 & 498 & 537 & 570 & 551 \\
    8 & 558 & 608 & 577 & 615 & 667 & 640 \\
    9 & 650 & 738 & 672 & 764 & 821 & 773$^b$ \\
  \end{tabular}
  \end{ruledtabular}
  \raggedright\footnotesize
  $^a$ Arashi~\cite{Arashi1992}, assignments as in Ref.~\cite{Zhao2002}.
  $^b$ Jayaraman \textit{et al.}~\cite{Jayaraman1993}.
\end{table}

\section{Transformation Barriers and Field-Driven Switching}
\label{sec:competing}

\begin{figure*}[tp]
  \centering
  \includegraphics[width=\textwidth]{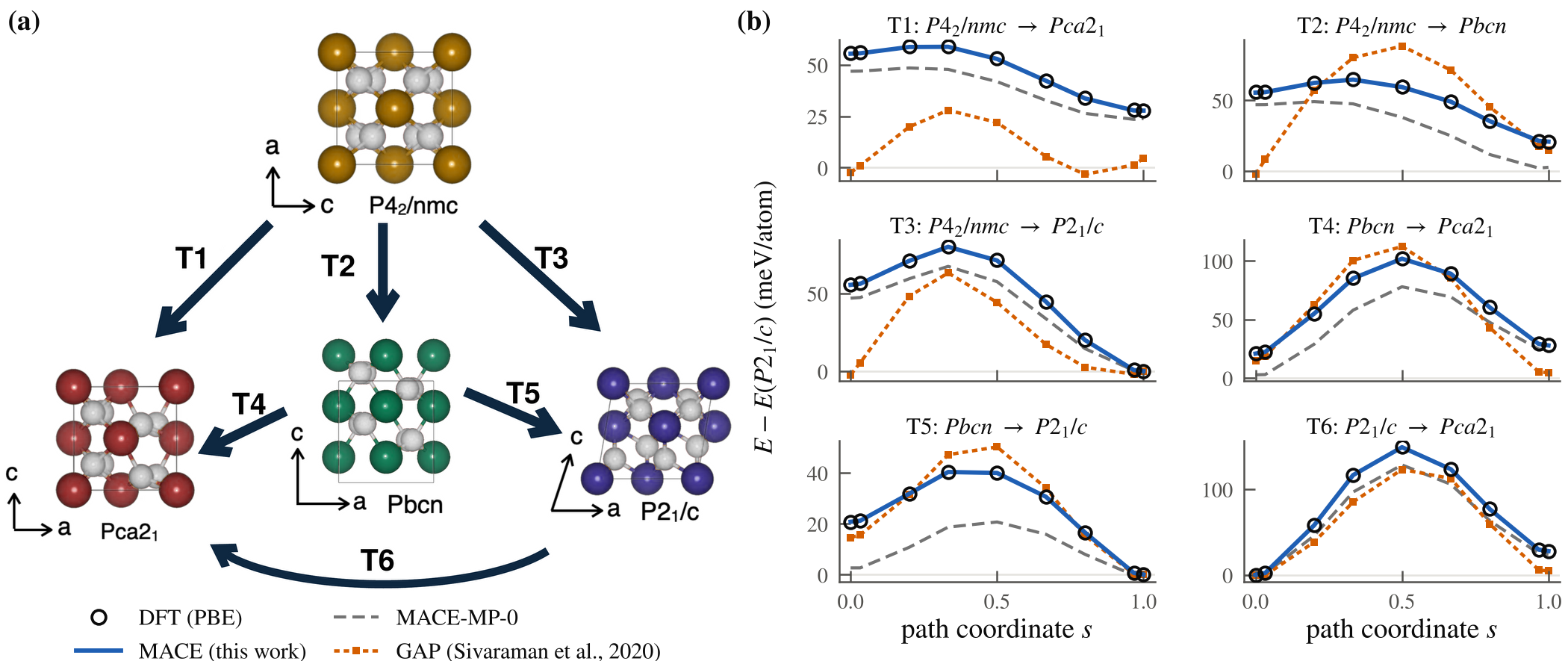}
  \caption{%
    \figtitle{\mace{} follows the PBE energy along all six transformation paths.}
    (a)~Transformation paths T1--T6 between \pnmc{}, \pcatwo{},
    $Pbcn$, and \monoclinic{}; arrows point from the initial to the
    final phase. Hf atoms take the phase colors of Fig.~\ref{fig:eos};
    O atoms are light gray.
    (b)~Energy along each path from DFT (PBE, open circles),
    \mace{} (this work, solid blue), and the foundation model MACE-MP-0
    (dashed gray), relative to the corresponding \monoclinic{} reference energy of each
    method; $s = 0$ and 1 are the end-point structures.
    After removal of a constant per-atom offset
    (Sec.~\ref{subsec:paths}), \mace{} follows DFT to within
    0.19~\meVatom{} at every point;
    MACE-MP-0 underestimates the path maxima and the stability of
    \monoclinic{} relative to $Pbcn$.
    The GAP of Ref.~\cite{Sivaraman2020}, trained on amorphous and
    liquid \hfo{} (dotted, squares), deviates by 19~\meVatom{} on average
    and places \pnmc{} 2~\meVatom{} below \monoclinic{}.
  }
  \label{fig:paths}
\end{figure*}

Energetics, strain, and the phonons characterize each phase at its
minimum; the barriers between phases decide which is reached.
Four of the polymorphs bear directly on phase selection in devices and
at high temperature: the \monoclinic{} ground state, ferroelectric
\pcatwo{}, tetragonal \pnmc{}, and six-fold $Pbcn$.
The energies along the paths that connect them set the scale of the
barriers for thermally activated and field-driven transformations.

\subsection{Transformation Pathways}
\label{subsec:paths}

\begin{table*}[tp]
  \caption{%
    Transformation paths T1--T6 of Fig.~\ref{fig:paths}(a): highest
    energy along each path relative to its start ($E^\ddagger$) and
    reaction energy ($\Delta E$), in \meVatom{}. DFT (PBE) values are
    given in full; \mace{} and MACE-MP-0 are given as deviations from
    DFT, with their mean absolute value in the last row. The reverse
    maximum is $E^\ddagger - \Delta E$; path maxima are upper bounds to
    minimum-energy barriers. The parent modes that change along each
    path are listed in Table~\ref{S-tab:pathmodes}~\cite{SM}.
  }
  \label{tab:paths}
  \begin{ruledtabular}
  \begin{tabular}{llrrrrrr}
    & & \multicolumn{3}{c}{$E^\ddagger$} & \multicolumn{3}{c}{$\Delta E$} \\
    \cmidrule(lr){3-5}\cmidrule(lr){6-8}
    Path & Transition & DFT & \mace{}$-$DFT & MP-0$-$DFT
      & DFT & \mace{}$-$DFT & MP-0$-$DFT \\
    \hline
    T1 & \pnmc{}$\to$\pcatwo{} &   3.4 & $-0.1$ &  $-1.8$ & $-27.8$ & $+0.2$ &  $+4.8$ \\
    T2 & \pnmc{}$\to Pbcn$     &   9.0 & $+0.2$ &  $-6.8$ & $-34.9$ & $+0.3$ &  $-9.3$ \\
    T3 & \pnmc{}$\to P2_1/c$   &  24.3 & $+0.1$ &  $-3.9$ & $-55.7$ & $+0.3$ &  $+8.9$ \\
    T4 & $Pbcn\to$\pcatwo{}    &  81.3 & $-0.3$ &  $-6.1$ &   7.1   & $-0.1$ & $+14.1$ \\
    T5 & $Pbcn\to P2_1/c$      &  19.6 & $-0.1$ &  $-1.6$ & $-20.8$ & $+0.1$ & $+18.2$ \\
    T6 & $P2_1/c\to$\pcatwo{}  & 149.2 & $-0.3$ & $-20.9$ &  27.9   & $-0.2$ &  $-4.0$ \\
    \hline
    \multicolumn{2}{l}{Mean $|$deviation$|$} & & \textbf{0.2} & 6.9 & & \textbf{0.2} & 9.9 \\
  \end{tabular}
  \end{ruledtabular}
\end{table*}

We compared \mace{} with DFT along six paths connecting \pnmc{},
\monoclinic{}, \pcatwo{}, and $Pbcn$ (T1--T6 in Fig.~\ref{fig:paths}(a)).
All paths were built in a common representation, the tetragonal
\pnmc{} parent, in which the symmetry-adapted distortions of
\monoclinic{}, \pcatwo{}, and $Pbcn$ define a seven-dimensional
order-parameter basis: common $\Gamma_1^+$ and $M_3$ coordinates, a
phase-specific $M_1$ coordinate for each of the three phases, a
$\Gamma_5^+$ coordinate for \monoclinic{}, and a $\Gamma_5^-$
coordinate for \pcatwo{}.
These symmetry-adapted mode amplitudes are the order parameters in
which a Landau free energy of the competing phases is expanded, and
energies sampled along paths in this basis are the data from which its
coefficients are fitted~\cite{Manna2026IRIS}; such Landau functionals in
turn parametrize phase-field simulations of phase and domain evolution
at device scale~\cite{Manna2026AutoMOOSE}, so a potential that
reproduces DFT along these coordinates can supply that data at a small
fraction of the cost.
Along each path the mode amplitudes of the end points were interpolated
linearly and the atomic positions rebuilt from the parent-mode basis,
while the six lattice parameters were interpolated between the end
cells $\mathbf{L}_A$ and $\mathbf{L}_B$ with inverse-square weights,
\begin{equation}
  \mathbf{L} = \frac{d_A^{-2}\mathbf{L}_A + d_B^{-2}\mathbf{L}_B}
                    {d_A^{-2} + d_B^{-2}},
  \label{eq:pathcell}
\end{equation}
where $d_A$ and $d_B$ are the structural distances of the intermediate
to the two end points.
An intermediate keeps only the symmetry operations common to the two
end-point embeddings (the lower-symmetry end phase for T1--T3 and T5,
$P2_1$ for T4 and T6).
Each path has seven intermediate images at $s = 0.033$, 0.2, 1/3, 1/2,
2/3, 0.8, and 0.967.
The end points are the constructed structures of this common
embedding, and all path energies are single-point calculations with
the dataset settings, so the paths form an internally consistent set
in which DFT and the force fields are compared at identical
structures.
Because the end points are constructed in the common \pnmc{}
embedding rather than fully relaxed, and are evaluated with the
dataset settings (0.1~eV smearing, no symmetry), their energies
relative to \monoclinic{} differ from the relaxed values of
Sec.~\ref{sec:validation} by up to 2.6~\meVatom{} (e.g., $Pbcn$ at
20.8 versus 23.4~\meVatom{}, \pnmc{} at 55.7 versus 57.5~\meVatom{});
energies are compared only within each set.
As a baseline we include the foundation model MACE-MP-0~\cite{Batatia2023};
energies are compared after removing a constant per-atom offset
between each model and DFT (0.7~\meVatom{} for \mace{},
8.0~\meVatom{} for MACE-MP-0).
Because the paths are interpolations rather than minimum-energy paths,
their energy maxima, denoted $E^\ddagger$, are upper bounds to the
minimum-energy barriers between the end points, not activation
energies.

Over all 46 structures the \mace{} residual, after removal of the
constant offset, is at most 0.19~\meVatom{} (mean 0.10).
Referenced instead to the \monoclinic{} end point of each method, as
for the path MAE of Table~\ref{tab:gap}, the mean absolute deviation is
0.2~\meVatom{}, because the residual of that end point then enters
every structure; every energy maximum and reaction energy is
reproduced to within 0.3~\meVatom{} (Fig.~\ref{fig:paths}
and Table~\ref{tab:paths}).
MACE-MP-0 deviates by up to 14~\meVatom{} per structure (mean 6.1), underestimates
the maxima by a factor of two for \monoclinic{}$\to Pbcn$ and four for
\pnmc{}$\to Pbcn$, and places $Pbcn$ only 2.6~\meVatom{} above
\monoclinic{}, against 20.8~\meVatom{} in DFT on this set.
For comparison, the deep potential of Wu \textit{et al.}\ reproduced
PBE energies along five minimum-energy paths between \monoclinic{},
\pcatwo{}, \pnmc{}, and $Pbca$ with an MAE of 2.2~\meVatom{}~\cite{Wu2021}.
GAP$_{\rm a/l}$ and GAP$_{\rm mp}$ deviate from DFT along the six paths
by 19 and 7~\meVatom{} on average (Table~\ref{tab:gap}); GAP$_{\rm a/l}$
raises the maximum from \pnmc{} to $Pbcn$ from 9.0 to 91~\meVatom{},
whereas GAP$_{\rm mp}$ lowers it to 0.3~\meVatom{}.

The DFT energies along these paths identify the accessible routes out
of the tetragonal structure.
From \pnmc{}, the path to \pcatwo{} (T1) has a maximum of only
3.4~\meVatom{} and the path to $Pbcn$ (T2), which involves a single
zone-boundary $M_1$ distortion, 9.0~\meVatom{}, while the path to
\monoclinic{} (T3) rises to 24.3~\meVatom{}.
From \monoclinic{}, the path to $Pbcn$ (T5 reversed) rises to
40.4~\meVatom{}, and that to \pcatwo{} (T6) to 149~\meVatom{}.
The low maximum from \pnmc{} to $Pbcn$ is consistent with the
observation of Tang \textit{et al.}\ that, once the lattice is free to
relax, PBE switching paths of \pcatwo{} pass through a $Pbcn$-like
intermediate rather than the tetragonal structure found with
PBEsol~\cite{Tang2026}.

\subsection{Paths Relevant to Field-Driven Transitions}
\label{subsec:field}

Two of the paths bear on the field-driven transitions exploited in
devices.
T1, from tetragonal \pnmc{} to polar \pcatwo{}, is the transition by
which an applied field induces ferroelectricity in tetragonal-rich
films~\cite{Mueller2012,Materlik2015}: along it the energy rises by
only 3.4~\meVatom{} before falling by 27.8~\meVatom{}, so the polar
phase is reached from the tetragonal one with almost no barrier, and
\mace{} reproduces both values to within 0.2~\meVatom{}.
T6, from \monoclinic{} to \pcatwo{}, instead rises to 149~\meVatom{}
(121~\meVatom{} in the reverse direction), so along this route a field
would have to supply a far larger energy to convert monoclinic regions
into the polar phase than to polarize tetragonal ones.
The path from $Pbcn$ to \pcatwo{} (T4) also rises to 81~\meVatom{}, so
a six-fold region, once formed, is not converted back to the polar
phase by a small perturbation.
Compressive stress lowers the enthalpy of \pcatwo{} relative to
\monoclinic{} (Sec.~\ref{subsec:pressure}), so strain and field act in
the same direction.
The model has no coupling to an electric field and no Born effective
charges, so these are zero-field energy profiles: a field enters only
through the work $-\mathbf{P}\cdot\mathbf{E}$ per unit volume, with $\mathbf{P}$ the macroscopic polarization and $\mathbf{E}$ the applied electric field, that tilts them, and the
polarization reversal of \pcatwo{} itself was not computed.

In summary, for the sampled structures the model reproduces the PBE
relative energies with MAEs below 1~\meVatom{}, volumes to 0.2\%, the
enthalpy crossings under pressure and tension to 0.1~GPa, elastic
constants to about 2~GPa, the full phonon spectra, and the energies
along the transformation paths to 0.3~\meVatom{}, including for
structures absent from its dataset.
These are the ingredients that a finite-temperature simulation
combines.
Which of the routes above is taken at finite temperature, where
entropy, anharmonicity, and the coupling of atomic and cell degrees of
freedom enter, and whether reproducing these ingredients is enough to
predict which phase forms on heating, is examined in
Sec.~\ref{sec:phase}.

\section{Finite-Temperature Behavior}
\label{sec:phase}
\label{subsec:phase_results}

\begin{figure*}[tbp]
  \centering
  \includegraphics[width=0.86\textwidth]{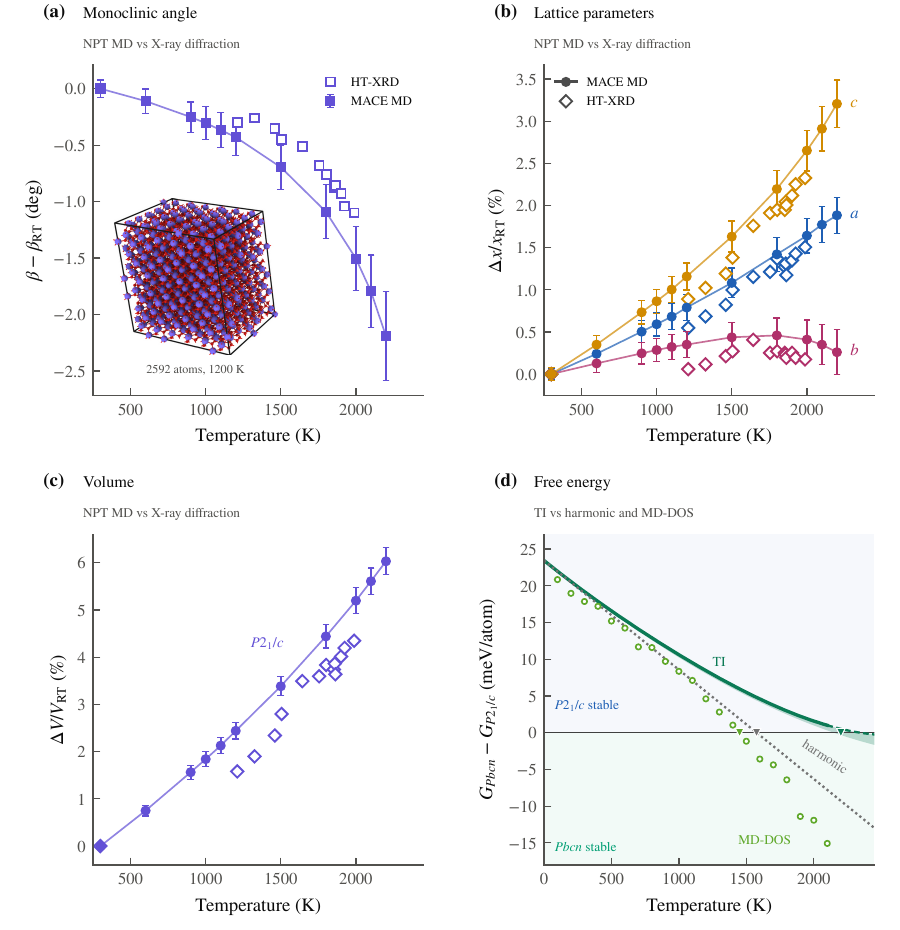}
  \caption{%
    \figtitle{Thermal response of \monoclinic{} and the free-energy crossing.}
    (a)~Change of the monoclinic angle and (b)~relative change of $a$,
    $b$, $c$ from room temperature: \mace{} MD (2592 atoms,
    \monoclinic{}-initialized runs, mean of five seeds; filled; error bars,
    one standard deviation over all frames of the last 500~ps of the
    five seeds) and high-temperature X-ray
    diffraction~\cite{Stacy1971} (open). Inset in (a): the 2592-atom
    ($6\times6\times6$) NPT cell at 1200~K, time-averaged over the
    final 50~ps of one seed (Hf purple, O red, Hf--O bonds within
    2.65~\AA{}).
    (c)~Volume of \monoclinic{} relative to room temperature: \mace{} MD
    (filled) and X-ray diffraction (open)~\cite{Stacy1971}.
    (d)~Free-energy difference $G_{Pbcn}-G_{P2_1/c}$ from thermodynamic
    integration [TI, Eqs.~(\ref{eq:G})--(\ref{eq:Fanh}); 768 atoms, 1~ns
    per point; band spans polynomial orders $K=3$--5, dashed beyond the
    last \monoclinic{} point], the harmonic approximation
    ($E_0+F_{\rm h}$), and the MD-DOS approximation
    [Eq.~(\ref{eq:Gdos})]; triangles mark the crossings (for TI, the
    median over the sampled fits of all three orders).
    The Raman frequencies are compared with experiment in
    Table~\ref{tab:raman} and Fig.~\ref{S-fig:raman}~\cite{SM}.
  }
  \label{fig:expt}
\end{figure*}

The static analysis of Secs.~\ref{sec:validation}--\ref{sec:competing}
predicts that a tetragonal cell has low-energy routes toward \pcatwo{}
and $Pbcn$ and a higher one toward \monoclinic{}
(Sec.~\ref{subsec:paths}), while a monoclinic cell is separated from
$Pbcn$ by a larger energy maximum and, under the tension implied by the
PBE volume, is closer in enthalpy to the open six-fold phases
(Sec.~\ref{subsec:pressure}).
The MD tests these expectations at finite temperature, with the cell
free to change.
Temperature can change not only the stable structure but also the
mechanism that operates within it, as the distinct thermal regimes of
Li-ion conduction across the order--disorder transition of
$\beta$-eucryptite show~\cite{Chen2018}.
We first describe the states reached, then test the ingredients of the
model's free energy against measured properties of \monoclinic{}
[Fig.~\ref{fig:expt}(a--c)], and finally compute the free energies of the
competing phases [Fig.~\ref{fig:expt}(d)].
Table~\ref{tab:md} and Fig.~\ref{S-fig:phase_acf}~\cite{SM}
summarize the 109 trajectories; the end state of every seed is shown
in Fig.~\ref{S-fig:outcomes}~\cite{SM}.
Only two end states occur, \monoclinic{} and $Pbcn$ (and one mixed
state).
The space groups of time-averaged structures confirm the assignments
where the thermal displacements average out ($P2_1/c$ at 300 and
1200~K, $Pbcn$ at 1500 and 2000~K); for the monoclinic-started run at
2200~K the averaged structure is assigned only $P1$/$P\bar{1}$ at
these tolerances, and there the assignment rests on coordination and
cell angle (Table~\ref{S-tab:sg}~\cite{SM}).

\emph{Reproducibility over seeds and time.}
Where all seeds reach the same state they agree closely: the standard
deviation of $\langle{\rm CN_{Hf}}\rangle$ among the time averages of
the five seeds is at most 0.004, an order of magnitude below its
fluctuation in time within one run (0.01 at 1200~K to 0.04 at
2200~K), and the full range of $P(\theta)$ over the five seeds
(final 100~ps) is at most 0.001~deg$^{-1}$, 1--4\% of its main peak
(Fig.~\ref{S-fig:phase_acf}a~\cite{SM}).
The spread is large only for \pnmc{}-initialized runs at 1000 to
1500~K, where the seeds split between end states
(Sec.~\ref{S-si:seeds} and Fig.~\ref{S-fig:seeds}~\cite{SM}).

\emph{Monoclinic-initialized runs.}
All 55 monoclinic-initialized runs from 300 to 2200~K remain
monoclinic over 1~ns, and all ten runs at 2300 and 2400~K transform to
$Pbcn$.
The volume increases smoothly from 11.73 to 12.44~\AA$^3$/atom, and the
time-averaged structure at 300~K is $P2_1/c$ with $\beta = 99.7^\circ$.
$P(\theta)$ keeps the seven-fold pattern of the ideal structure, a main
peak at $74^\circ$ with further peaks near 86, 116, and $144^\circ$,
which broaden with temperature (Fig.~\ref{S-fig:phase_acf}a~\cite{SM}); $\beta$
decreases slightly, from $99.7^\circ$ to $97.5^\circ$ at 2200~K, and
$\langle{\rm CN_{Hf}}\rangle$ falls gradually from 7.00 to 6.51 as
thermal motion carries part of the longest Hf--O bond beyond $r_c$.
Between 2200 and 2300~K the outcome changes abruptly and identically
in every seed: at 2300~K each run leaves \monoclinic{} after 40 to
190~ps, at 2400~K within 20~ps (Fig.~\ref{S-fig:highT}~\cite{SM}),
and all ten end in $Pbcn$ with $\langle{\rm CN_{Hf}}\rangle = 5.95$,
an orthogonal cell ($\beta = 90.0^\circ$), and a volume of
12.83~\AA$^3$/atom, 3\% above that of the monoclinic cells at
2200~K.

\emph{Tetragonal-initialized runs.}
No \pnmc{}-initialized run retains the tetragonal structure: the
$70^\circ$ peak and the split second feature of the tetragonal
distribution (Fig.~\ref{S-fig:refadf}~\cite{SM}) disappear within the
first 50~ps, after which each seed stays in the state it reaches
(Fig.~\ref{S-fig:seeds}~\cite{SM}); the only exception is noted below
for 2400~K.
The end state depends on temperature (Table~\ref{tab:md} and
Fig.~\ref{S-fig:outcomes}b~\cite{SM}).
At 1000 and 1100~K most seeds reach \monoclinic{} (four and three of
five) and the rest $Pbcn$, the outcome being fixed within the first
20~ps; the $Pbcn$ cells formed there are 5\% larger in volume than the
monoclinic cells at the same temperature (12.60 versus
11.95~\AA$^3$/atom at 1000~K) and persist for the rest of the run.
At 1200~K three of five seeds reach \monoclinic{} (time-averaged
structure $P2_1/c$, $\beta = 99.3^\circ$), one reaches $Pbcn$, and one
ends in a mixed state with intermediate coordination (6.77) and cell
angle ($\beta = 93.9^\circ$), most likely a twinned or partly
transformed monoclinic cell.
At 1500~K, $Pbcn$ becomes the dominant observed end state (four of five
seeds), and from 1800 to 2400~K every seed reaches it; the
time-averaged structures at 1500 and 2000~K have space group $Pbcn$.
At 2300~K the four seeds reach $Pbcn$ within 30~ps.
At 2400~K three seeds do so within 100~ps, while the other two first
remain for 330 and 840~ps in an intermediate with a nearly tetragonal
cell ($a\approx b$, volume 12.30~\AA$^3$/atom, potential energy about
29~\meVatom{} above $Pbcn$) before reaching the same $Pbcn$ state.
At these temperatures the end state, $\langle{\rm CN_{Hf}}\rangle$
(5.95), volume (12.83--12.84~\AA$^3$/atom), and $P(\theta)$ of the
tetragonal- and monoclinic-initialized runs agree within the seed spread.
The $Pbcn$ state is distinct in every descriptor:
$\langle{\rm CN_{Hf}}\rangle$ drops to 5.95--5.99, the cell becomes
orthogonal, the volume is 3--5\% above that of monoclinic cells at the
same temperature (5\% at 1000--1200~K, 3\% at 2200~K), and $P(\theta)$ changes to two broad peaks at
$82^\circ$ and $160^\circ$, the thermally broadened form of the 0~K
$Pbcn$ distribution (Fig.~\ref{S-fig:phase_acf}b~\cite{SM}).
The \monoclinic{} state reached from \pnmc{} has the same $P(\theta)$
as the runs started in \monoclinic{} ($D_{\rm JS} = 0.004$ at
1200~K, below the largest seed-to-seed value of 0.008;
Fig.~\ref{S-fig:phase_acf}b~\cite{SM}), whereas at 1500 to
2200~K the two starting phases give clearly different distributions
at the same temperature ($D_{\rm JS} \approx 0.37$ at 1500~K) until
both reach $Pbcn$ at 2300~K.

\begin{table}[tbp]
  \centering
  \caption{%
    Outcome of the MD runs: volume per atom over the final 300~ps
    (mean $\pm$ s.d. across the five seeds) and the state reached.
    $^\dagger$Space group of the time-averaged structure confirmed
    for one seed (Table~\ref{S-tab:sg}~\cite{SM}).
    $^\ddagger$Final 100~ps: one seed reaches $Pbcn$ only after 840~ps.
    The \monoclinic{} row 600--1800~K includes 1000 and 1100~K.
    Expt.: the phase observed experimentally at that
    temperature, \monoclinic{} below the $m\to t$ transition at
    1973~K~\cite{Wang1992} and \pnmc{} above it. The two state
    columns give the number of seeds (of five) ending in each state;
    $^\S$the fifth seed ends in a mixed state;
    counts in bold agree with experiment. \cmark: most seeds
    end in the experimental phase; \xmark: otherwise.
  }
  \label{tab:md}
  \footnotesize
  \setlength{\tabcolsep}{1.5pt}
  \begin{ruledtabular}
  \begin{tabular}{llccccc}
    & & & \multicolumn{2}{c}{Seeds ending in} & & \\
    \cmidrule(lr){4-5}
    Start & $T$ (K) & $V$ (\AA$^3$/atom) & $P2_1/c$ & $Pbcn$ & Expt. & \cmark/\xmark \\
    \hline
    \monoclinic{} & 300       & $11.73\pm0.01$ & \textbf{5}$^\dagger$ & -- & $P2_1/c$ & \cmark \\
                  & 600--1800 & 11.82--12.26   & \textbf{5} & -- & $P2_1/c$ & \cmark \\
                  & 2000      & $12.35\pm0.01$ & 5 & -- & $P4_2/nmc$ & \xmark \\
                  & 2100      & $12.39\pm0.00$ & 5 & -- & $P4_2/nmc$ & \xmark \\
                  & 2200      & $12.44\pm0.00$ & 5 & -- & $P4_2/nmc$ & \xmark \\
                  & 2300      & $12.83\pm0.01$ & -- & 5 & $P4_2/nmc$ & \xmark \\
                  & 2400      & $12.83\pm0.01$ & -- & 5 & $P4_2/nmc$ & \xmark \\
    \hline
    \pnmc{}       & 1000      & $12.08\pm0.29$ & \textbf{4} & 1 & $P2_1/c$ & \cmark \\
                  & 1100      & $12.24\pm0.35$ & \textbf{3} & 2 & $P2_1/c$ & \cmark \\
                  & 1200      & $12.15\pm0.27$ & \textbf{3}$^\dagger$ & 1$^\S$ & $P2_1/c$ & \cmark \\
                  & 1500      & $12.58\pm0.25$ & \textbf{1} & 4$^\dagger$ & $P2_1/c$ & \xmark \\
                  & 1800      & $12.75\pm0.00$ & -- & 5 & $P2_1/c$ & \xmark \\
                  & 2000      & $12.78\pm0.01$ & -- & 5$^\dagger$ & $P4_2/nmc$ & \xmark \\
                  & 2200      & $12.82\pm0.01$ & -- & 5 & $P4_2/nmc$ & \xmark \\
                  & 2300      & $12.83\pm0.01$ & -- & 4 & $P4_2/nmc$ & \xmark \\
                  & 2400      & $12.84\pm0.01^\ddagger$ & -- & 5 & $P4_2/nmc$ & \xmark \\
  \end{tabular}
  \end{ruledtabular}
\end{table}

\emph{Testing the ingredients against experiment.}
Whether the switch from \monoclinic{} to $Pbcn$ between 2200 and
2300~K is a thermodynamic transition can be decided from the free
energies, which rest on two ingredients computed with the same
potential: the 0~K phonons, which give the harmonic free energy, and
the anharmonic energy sampled by the MD
(Sec.~\ref{subsec:fe_methods}).
Both also determine properties measured for \monoclinic{}, and we
test them first [Fig.~\ref{fig:expt}(a--c); Sec.~\ref{subsec:thermo_methods}
and Sec.~\ref{S-si:thermal}~\cite{SM}].

The phonons are tested by the Raman spectrum and by calorimetry.
The 18 Raman-active modes at $\Gamma$ lie on average 9~cm$^{-1}$
(2.4\%) below the frequencies measured by Arashi~\cite{Arashi1992} and
Jayaraman \textit{et al.}~\cite{Jayaraman1993}, with the largest
deviation 25~cm$^{-1}$ [Table~\ref{tab:raman} and Fig.~\ref{S-fig:raman}~\cite{SM}]; the slight
underestimate is typical of PBE, whereas LDA overestimates the same
modes by 21~cm$^{-1}$~\cite{Zhao2002}.
Integrated over the whole spectrum with Eq.~(\ref{eq:Cvh}), the
phonons give the entropy and enthalpy at 298~K,
57.0~J~mol$^{-1}$~K$^{-1}$ and 9.40~kJ~mol$^{-1}$, within 2\% and 1\%
of the calorimetric $56.15\pm0.57$~J~mol$^{-1}$~K$^{-1}$ and
$9.34\pm0.09$~kJ~mol$^{-1}$ of Zhou \textit{et al.}~\cite{Zhou2011}.
The harmonic free energy, which is fixed by the same spectrum, is
therefore accurate near room temperature.
The predicted Raman modes of \pnmc{}, $Pbcn$, and the cubic phase,
for which spectra of pure bulk \hfo{} are not
available~\cite{Fan2022}, are listed in Sec.~\ref{S-si:thermal}~\cite{SM}.

The anharmonic part is tested by the response of the cell to
temperature.
The MD reproduces the strongly anisotropic expansion measured by
high-temperature X-ray diffraction~\cite{Stacy1971} (see also
Ref.~\cite{Haggerty2014}): $c$ expands most and $b$ least, $b$
contracts slightly above about 1800~K [Fig.~\ref{fig:expt}(b)], and the
monoclinic angle decreases [Fig.~\ref{fig:expt}(a)].
It overestimates the magnitude: the volume grows by 5.2\% from room
temperature to 1988~K against 4.4\% measured (mean
$\alpha_V = 3.0$ versus $2.6\times10^{-5}$~K$^{-1}$), and $\beta$
falls by $1.5^\circ$ against $1.1^\circ$.
The thermal fluctuations of the cell (error bars in Fig.~\ref{fig:expt}(a--c),
one standard deviation over all frames of the five seeds, 0.1--0.3\%
in volume) are much smaller than this difference.
Two causes contribute.
The classical nuclei overpopulate the low-frequency modes below the
Debye temperature; rescaling the expansion coefficient by the ratio of
quantum to classical harmonic heat capacity, a Gr\"uneisen-type
correction, lowers the volume change at 1988~K from 5.2 to 5.0\%,
so it accounts for about a
quarter of the excess.
The remainder reflects the softer PBE lattice, which also makes the
room-temperature volume 2\% too large and the shear modulus 7\% too
small; a softer lattice with the same anharmonicity expands more.
The heat capacity, Eq.~(\ref{eq:Cp}), is the temperature derivative of
the same enthalpy that enters Eq.~(\ref{eq:Uanh}) and agrees with
$dH/dT$ of the 2592-atom runs (Sec.~\ref{S-si:thermal}~\cite{SM}).
Anharmonicity raises it above the Dulong--Petit value $9R$ from about
800~K, to 90~J~mol$^{-1}$~K$^{-1}$ at 2000~K for \monoclinic{} and
86~J~mol$^{-1}$~K$^{-1}$ for $Pbcn$; this larger anharmonic heat
capacity of \monoclinic{} is the term that, integrated twice in
Eq.~(\ref{eq:Fanh}), lowers its free energy relative to $Pbcn$.

Where the model departs from experiment is at the transition itself.
On heating, monoclinic \hfo{} contracts by 2.4\% as it transforms to
the denser tetragonal phase near 2000~K~\cite{Stacy1971}; in the MD it
instead expands by 3\% into the six-fold $Pbcn$ structure at
2300~K.
Up to the transition, the properties of \monoclinic{} with a measured
counterpart are reproduced to within a few percent
(Table~\ref{tab:expt}): volumes and lattice parameters to 1--2\%
(the PBE overestimate), the bulk modulus to 1\%, the shear and Young's
moduli and the Debye temperature to 3.5--7\% and the Poisson ratio to
2\%~\cite{Dole1977}, the Raman
frequencies to 2.4\%, and the room-temperature entropy and enthalpy to
2\%.
The remaining differences have identifiable origins.
The volumes are larger and the moduli smaller than measured because
PBE underbinds \hfo{}; the elastic constants are also 0~K values,
whereas the measured moduli refer to room temperature and to porous
ceramics extrapolated to full density~\cite{Dole1977}, which together
account for a few percent.
The Raman frequencies are 0~K harmonic values; anharmonic shifts at
room temperature, where the spectra were measured, would lower them
further, so the 2.4\% underestimate is the PBE softening.
Only the thermal expansion (18\%) and the transition temperature
(11\% above the $m\to t$ temperature) lie further off, and the
high-temperature phase itself differs. As discussed in
Sec.~\ref{sec:discussion}, these remaining discrepancies are
consistent with the known biases of the PBE reference, although
residual finite-temperature errors of the learned potential cannot be
excluded.

\begin{table*}[tbp]
  \caption{%
    Properties of \hfo{} computed with \mace{} (and DFT where
    applicable) compared with experiment. Unless stated, values refer
    to \monoclinic{}; MD values are means over five 2592-atom seeds.
    $^a$Classical MD; quantum-corrected value in parentheses.
    $^b$Derived from the measured $E$ and $G$.
    $^c$To $Pbcn$ in the model, to \pnmc{} in experiment.
    $^d$Extrapolated to 0~K in Ref.~\cite{Bichelmaier2023} from the
    high-temperature data of Ref.~\cite{Haggerty2014}.}
  \label{tab:expt}
  \footnotesize
  \begin{ruledtabular}
  \begin{tabular}{lccll}
    Property & DFT & \mace{} & Expt. & Ref. \\
    \hline
    $V_0$ (\AA$^3$/atom, 0~K, static) & 11.65 & 11.65 & --- & \\
    $V$ (\AA$^3$/atom, 300~K) & --- & 11.73 & 11.50--11.53 & \cite{Stacy1971,Ruh1970,Akahama2020} \\
    $V_0$ of \pnmc{} (\AA$^3$/atom, 0~K) & 11.14 & 11.14 & 10.91$^d$ & \cite{Bichelmaier2023} \\
    $a$, $b$, $c$ (\AA, 300~K) & --- & 5.153, 5.199, 5.333 & 5.113, 5.172, 5.287 & \cite{Stacy1971} \\
    $\beta$ (deg, 300~K) & --- & 99.71 & 99.22 & \cite{Stacy1971} \\
    $B_0$, EOS (GPa) & 194 & 194 & 187--197 & \cite{Akahama2020} \\
    $B$, Hill (GPa) & 211 & 213 & 235$^b$ & \cite{Dole1977} \\
    $G$ (GPa) & 101 & 102 & 109 & \cite{Dole1977} \\
    $E$ (GPa) & 262 & 263 & 284 & \cite{Dole1977} \\
    Poisson ratio $\nu$ & 0.293 & 0.294 & 0.299 & \cite{Dole1977} \\
    $\Theta_D$ (K) & 466 & 467 & 484 & \cite{Dole1977} \\
    Raman, mean $|\Delta\omega|$ (cm$^{-1}$) & 21 (LDA~\cite{Zhao2002}) & 9 & --- & \cite{Arashi1992,Jayaraman1993} \\
    $S(298~{\rm K})$ (J~mol$^{-1}$~K$^{-1}$) & --- & 57.0 & $56.15\pm0.57$ & \cite{Zhou2011} \\
    $H(298)-H(0)$ (kJ~mol$^{-1}$) & --- & 9.40 & $9.34\pm0.09$ & \cite{Zhou2011} \\
    $\bar\alpha_a$, $\bar\alpha_b$, $\bar\alpha_c$ (10$^{-6}$~K$^{-1}$)$^a$ & --- & 9.6, 2.4, 15.5 & 8.9, 1.0, 13.8 & \cite{Stacy1971} \\
    $\bar\alpha_V$, RT--1988~K (10$^{-6}$~K$^{-1}$)$^a$ & --- & 30.5 (29.4) & 25.7 & \cite{Stacy1971} \\
    $\Delta\beta$, RT--1988~K (deg) & --- & $-1.48$ & $-1.10$ & \cite{Stacy1971} \\
    Transition temperature (K)$^c$ & --- & 2200 & 1973 & \cite{Wang1992} \\
    Volume change at transition (\%)$^c$ & --- & $+3.1$ & $-2.4$ & \cite{Stacy1971} \\
    Latent heat (kJ~mol$^{-1}$)$^c$ & --- & 2.4 & $8.4\pm0.7$ & \cite{Luo2009} \\
  \end{tabular}
  \end{ruledtabular}
\end{table*}

\emph{Free energies and the transition temperature.}
With both ingredients tested, the free energies answer whether the
switch between 2200 and 2300~K reflects a crossing of free energies or
merely the onset of fast kinetics.
Figure~\ref{fig:expt}(d) shows $G_{Pbcn}-G_{P2_1/c}$ from
Eqs.~(\ref{eq:G})--(\ref{eq:Fanh}).
The difference starts from the static penalty of $Pbcn$,
23.4~\meVatom{}, and decreases with temperature because $Pbcn$, with
lower moduli and a larger volume, has the softer phonons.
In the harmonic approximation this alone makes $Pbcn$ stable above
1576~K.
The anharmonic terms counteract this: $U_{\rm anh}$ reaches 41 and
31~\meVatom{} at 2000~K for \monoclinic{} and $Pbcn$
(Fig.~\ref{S-fig:fe_details}~\cite{SM}), so that $F_{\rm anh}$
lowers $G$ of \monoclinic{} by 8~\meVatom{} more than that of $Pbcn$
($-36.5$ versus $-28.6$~\meVatom{}).
With all contributions, $G_{Pbcn}-G_{P2_1/c}$ is 10.6, 5.5, and
1.6~\meVatom{} at 1000, 1500, and 2000~K ($K=4$) and crosses zero
between 2150 and 2340~K for $K=3$--5; sampling the fit coefficients
from their covariance for all three orders (Sec.~\ref{subsec:fe_methods})
gives a median crossing of $T_c = 2200$~K (68\% interval
2070--2340~K; Table~\ref{S-tab:tc}~\cite{SM}).
The 2592-atom production runs give the same anharmonic energies to
within 0.4~\meVatom{} up to 1800~K and about 1~\meVatom{} above
2000~K, a shift common to both phases, and
$T_c = 2070$~K (1910--2260~K; Fig.~\ref{S-fig:dG_sizes}~\cite{SM}).
The two central values differ by 130~K, comparable to the half-width
of either interval: because $G_{Pbcn}-G_{P2_1/c}$ approaches zero
slowly (it falls by only 1.6~\meVatom{} between 2000~K and the
crossing), a difference of 0.5~\meVatom{} between the two phases
shifts $T_c$ by 50--100~K, so $T_c$ is determined to within roughly $\pm150$~K by
the present sampling and fit; we quote the 768-atom value, which rests
on the denser temperature grid.
Because the last 768-atom \monoclinic{} point that remains in its
basin is at 2100~K, the 768-atom crossing involves a short
extrapolation of the fitted \monoclinic{} anharmonic energy by about
100~K beyond its last sampling temperature [dashed in
Fig.~\ref{fig:expt}(d)]; the transition window itself is constrained
independently by the transformations observed in the MD.
The 2592-atom estimate reuses the 768-atom $Pbcn$ points below
1000~K and is therefore a cell-size sensitivity check rather than a
fully independent determination.

The free-energy crossing agrees with the direct MD.
In the 768-atom cells (Fig.~\ref{S-fig:fe_grid_adf}~\cite{SM}) \monoclinic{} transforms to $Pbcn$ at 2200~K,
and the $Pbcn$ cell at 2100~K transforms back to \monoclinic{} after
720~ps (its volume drops from 12.79 to 12.39~\AA$^3$/atom, the value
of the \monoclinic{} run at that temperature, and a monoclinic tilt
appears), so the transition is bracketed from both sides within
2100--2200~K.
In the 2592-atom cells every seed stays \monoclinic{} at 2200~K and
becomes $Pbcn$ at 2300~K.
TI and both MD brackets thus place $T_c$ in a common window of
2100--2300~K, 130--330~K above the experimental $m\to t$
transition~\cite{Wang1992}, although the model's transition leads to
a different phase.
The MD outcomes at 2300 and 2400~K are therefore consistent with the
equilibrium state of the model: above $T_c$ the runs started in \monoclinic{} and in
\pnmc{} reach the same $Pbcn$ state with the same $P(\theta)$ within the seed spread,
whereas from 1500 to 2200~K the two starts end in different states.
The Hf--O pair distribution separates the two states less sharply
than $P(\theta)$ but in the same way: the first peak of $Pbcn$ lies
at 2.06~\AA{}, 0.03--0.05~\AA{} shorter than in \monoclinic{}, and
falls to its minimum by 2.8~\AA{} instead of 3.0~\AA{}, so that
$n(r_c)$ is 5.95--5.98 against 6.50--6.73 for \monoclinic{} at 1800 to
2200~K; at 2300 and 2400~K both starts give the same $g(r)$.

The two approximations miss the transition.
The harmonic $T_c$ is 620~K too low, and the MD-DOS route, which
includes the thermal softening of the phonons
(Fig.~\ref{S-fig:fe_details}~\cite{SM}), is lower still (1450~K): it
treats the anharmonic motion as softened harmonic modes and misses
the anharmonic energy that stabilizes \monoclinic{}.
At these temperatures neither is a substitute for TI.
For \pnmc{} only the harmonic free energy can be evaluated, since the
tetragonal structure has no finite-temperature basin in this model
(even in a cell constrained to $a=b$ it leaves the tetragonal
arrangement by 200~K); its harmonic $G$ lies 8--34~\meVatom{} above
that of $Pbcn$ at every temperature up to 2800~K.

In the end states of the 2592-atom runs the Hf coordination is uniform
across the 3-nm cell.
Here we count the Hf--O neighbors within $r_c$ in the structure
time-averaged over the final 50~ps, $\langle N_{\rm Hf}\rangle$,
which removes the thermal displacements that lower the instantaneous
$\langle{\rm CN_{Hf}}\rangle$ (to 6.51 at 2200~K).
Started in \monoclinic{}, the cell keeps seven-fold Hf at 1200 and
2200~K ($\langle N_{\rm Hf}\rangle=7.00$ and 6.99) and becomes
uniformly six-fold $Pbcn$ at 2300~K, just above the TI crossing.
Started in \pnmc{}, the cell instead reaches seven-fold \monoclinic{} at
1200~K but six-fold $Pbcn$ at 1500 and 2200~K, with no residual
tetragonal regions and no coexisting domains.
At 1500~K TI places $Pbcn$ about 5~\meVatom{} above \monoclinic{};
at 2200~K the two free energies agree within 1~\meVatom{}.
The six-fold $Pbcn$ state reached from \pnmc{} below $T_c$ is therefore
a homogeneous phase that persists over the 1-ns runs, not a two-phase
mixture.
At 1500~K it is metastable, and its formation reflects the kinetics of leaving
the unstable tetragonal structure: $Pbcn$ keeps the six-fold
coordination of the starting phase, whereas \monoclinic{} requires
seven-fold Hf.
This is consistent with the dependence of the MD outcome on the initial
phase and with the 1500--2200~K window in which the two starts end in
different states.

\emph{Summary of observations.}
These runs do not map the full phase diagram of \hfo{}, and 1-ns
trajectories establish persistence or transformation only over the
sampled time; the free energies supply the equilibrium ordering of
\monoclinic{} and $Pbcn$.
Within these limits the descriptors, free energies, and experimental
comparisons support five observations.
(i)~Monoclinic cells remain monoclinic over 1~ns up to 2200~K and
transform to $Pbcn$ at 2300 and 2400~K, consistently across seeds.
(ii)~No tetragonal cell retains the tetragonal structure at any
temperature from 1000 to 2400~K; the cells reach mostly \monoclinic{}
at 1000 to 1200~K and predominantly $Pbcn$ from 1500~K upward, and at
2300 and 2400~K every seed ends in the same $Pbcn$ state as the
monoclinic-initialized runs.
(iii)~The same \monoclinic{} and $Pbcn$ states are reached regardless of
the starting phase, and each matches the thermally broadened
$P(\theta)$ of its ideal 0~K structure.
(iv)~Thermodynamic integration places the \monoclinic{}--$Pbcn$
free-energy crossing at $T_c = 2200$~K (2070--2340~K), within the
2100--2300~K window bracketed by direct MD in both cell sizes.
(v)~Below the transition the model reproduces the measured
vibrational, elastic, and thermal properties of \monoclinic{} to within
a few percent [Fig.~\ref{fig:expt}(a--c), Table~\ref{tab:expt}], but the
transition itself differs from experiment in temperature, in the phase
formed, and in the sign of the volume change.
Interpreting this dependence on temperature and initial state requires
separating the fidelity of the learned potential from the limitations
of the underlying PBE landscape.

\section{Discussion}
\label{sec:discussion}

\emph{Fidelity across properties.}
Compared with earlier MLIPs for \hfo{}
(Table~\ref{S-tab:mlip_compare}~\cite{SM}), the benchmarks here extend
further beyond the training data, to polymorph energies (0.8~\meVatom{}
over a library that includes $Pbcn$ and $I4_1/amd$), enthalpy crossings
under pressure and tension (0.1~GPa), elastic tensors (2.3~GPa),
phonons, and transformation paths (0.3~\meVatom{}).
This margin matters because the quantities that decide phase selection
are small: $Pbcn$ lies 23~\meVatom{} above \monoclinic{}, the path from
\pnmc{} to \pcatwo{} rises by 3.4~\meVatom{}, and errors of a few
\meVatom{}, as for MACE-MP-0, change the ordering.

\emph{Transfer.}
The same benchmarks show how a model performs outside its training
domain (Table~\ref{tab:gap}).
The GAP of Ref.~\cite{Sivaraman2020}, trained on amorphous and liquid
\hfo{} only, deviates from PBE by 51~\meVatom{} in the polymorph
energies, reverses 27 of 78 orderings, relaxes seven phases into one
compact fluorite cell, and reverses the dynamical stability of \pnmc{}
and $Fm\bar{3}m$ (Figs.~\ref{S-fig:gap} and \ref{S-fig:gapph}~\cite{SM}).
The multi-phase GAP of Ref.~\cite{Sivaraman2021}, trained in addition on
monoclinic, tetragonal, and cubic configurations at their measured
temperatures, does much better: every structure keeps its space group
on relaxation, the dynamical stability of the four phases of
Fig.~\ref{fig:phonon} is correct, and the path energies deviate by
7~\meVatom{}.
It still misses the 0~K PBE landscape by an order of magnitude more
than \mace{}: its polymorph energies deviate by 28~\meVatom{} (14 of 78
orderings reversed, $I4_1/amd$ at 61 rather than 1~\meVatom{}), its
elastic constants by 86~GPa, the \monoclinic{} energy decreases
monotonically on compression with no minimum within $\pm6\%$ of the
DFT volume, and the path from \pnmc{} to $Pbcn$ is nearly barrierless
(0.3 against 9.0~\meVatom{}).

\emph{Limitation: the temperature-driven transformation.}
The property the model does not reproduce is the one that most depends
on the high-temperature phases.
In the model, \monoclinic{} transforms to six-fold $Pbcn$ at 2200~K with
a 3\% volume increase, whereas experiment shows a contraction into the
tetragonal phase near 2000~K (Sec.~\ref{sec:phase}).
This outcome follows the PBE landscape that the model reproduces:
$Pbcn$ lies below \pnmc{}, and the tension equivalent to the PBE volume
overestimate favors the open six-fold phases
(Sec.~\ref{subsec:pressure}).
The multi-phase GAP shows the complementary case.
Trained on configurations sampled at the measured temperatures of the
monoclinic, tetragonal, and cubic phases, it reproduces their measured
structures at those temperatures and the melting point to within
1\%~\cite{Sivaraman2021}, a temperature-driven behavior that \mace{}
does not capture, yet it fails the 0~K benchmarks that \mace{} passes.
A PBE-trained model can also recover the measured sequence: the
environment-adaptive (EAPOD) model of Sema \textit{et al.}, with
meV/atom energy errors, gives the monoclinic-to-tetragonal and
tetragonal-to-cubic transitions at 2043 and 2772~K in continuous-heating
MD~\cite{Sema2026}.
Its training set, however, contains no six-fold phase
(Table~\ref{S-tab:mlip_compare}~\cite{SM}), so the region in which PBE
places $Pbcn$ below \pnmc{} is not constrained by data, and a heated
cell follows the phases the model was trained on.
The same functional thus gives different outcomes with different
training sets: phase selection depends both on the reference and on
which part of its landscape the data cover, and a model that learns the
six-fold phases faithfully, as \mace{} does, also inherits their PBE
ordering.
Fidelity to the reference at 0~K and correct temperature-driven phase
selection are therefore separate requirements; the extended discussion
in Sec.~\ref{S-si:discussion}~\cite{SM} compares this outcome with
experiment~\cite{Hong2018} and other models~\cite{Fan2025,Harashima2023}
and lists the questions it leaves open.

\section{Conclusions}
\label{sec:conclusions}

We have tested how far an equivariant \mace{} potential trained on PBE
data reproduces the quantities that govern phase selection in \hfo{}.
For structures absent from its dataset it reproduces the polymorph
energetics (0.8~\meVatom{} over twelve low-lying phases, with the
ordering unchanged), the response to strain (equations of state to
0.67~\meVatom{}, enthalpy crossings under pressure and tension to
0.1~GPa, elastic constants to 2.3~GPa), the full phonon spectra of
four phases, and the barriers along six transformation paths, including
the nearly barrierless tetragonal-to-polar path that underlies
field-induced ferroelectricity, to 0.3~\meVatom{}.
Where measurements exist it agrees with experiment to a few percent:
Raman frequencies (2.4\%), bulk modulus (within the measured range),
shear and Young's moduli (7\%), and room-temperature entropy (2\%).
A foundation model and a GAP trained only on amorphous and liquid
configurations miss the same benchmarks by one to two orders of
magnitude.
A multi-phase GAP trained on the high-temperature phases, which
reproduces their measured structures at temperature~\cite{Sivaraman2021},
misses the 0~K polymorph energies by 28~\meVatom{} and the elastic
constants by 86~GPa.
The temperature-driven transformation is the limitation: in repeated MD
and thermodynamic integration, monoclinic \hfo{} transforms at
2200~K to the six-fold $Pbcn$ phase with a volume increase, not to the
tetragonal phase with the contraction observed experimentally,
consistent with the PBE landscape the model reproduces.
The results point to the PBE reference as the cause, although residual
fitting errors at finite temperature and the coverage of the training
set cannot yet be fully excluded; retraining on another functional with
the same dataset and protocol would separate the two.
Fidelity to a density-functional reference, established here across
energetics, strain, phonons, and barriers, is thus necessary but not
sufficient for predicting temperature-driven phase selection; a
better-balanced reference or training on the high-temperature phases is
also required, and both will matter for Hf$_{1-x}$Zr$_x$O$_2$, where
the competing phases are closer still in energy.

\begin{acknowledgments}
This work was supported by the DOE Office of Science, Basic Energy
Sciences, under the AI-Pathfinder project.
Work performed at the Center for Nanoscale Materials, a U.S.
Department of Energy Office of Science User Facility, was supported by
the U.S. DOE, Office of Basic Energy Sciences, under Contract
No.\ DE-AC02-06CH11357.
Part of this research was conducted as part of a user project at the
Center for Nanophase Materials Sciences (CNMS), which is a U.S.
Department of Energy, Office of Science User Facility at Oak Ridge
National Laboratory.
This work used resources of the National Energy Research Scientific
Computing Center (NERSC), a DOE Office of Science User Facility
supported by the Office of Science of the U.S. Department of Energy
under Contract No.\ DE-AC02-05CH11231.
We also acknowledge the LCRC computing facilities at Argonne National
Laboratory.
\end{acknowledgments}

\medskip\noindent\textbf{Data availability.}
The DFT dataset, the trained \mace{} model, the structures and
energies of the polymorph library, equations of state, and
transformation paths, the LAMMPS input files, and the scripts used to
analyze the trajectories and produce the figures are available from
the corresponding authors upon reasonable request and will be
deposited in a public repository upon publication.


\renewcommand{\bibsection}{\section*{References}}
\bibliography{references}

\clearpage
\onecolumngrid
\setcounter{figure}{0}
\setcounter{table}{0}
\setcounter{equation}{0}
\setcounter{section}{0}
\renewcommand{\thefigure}{S\arabic{figure}}
\renewcommand{\thetable}{S\arabic{table}}
\renewcommand{\theequation}{S\arabic{equation}}
\renewcommand{\thesection}{S\arabic{section}}
\renewcommand{\theHfigure}{S\arabic{figure}}
\renewcommand{\theHtable}{S\arabic{table}}
\renewcommand{\theHequation}{S\arabic{equation}}
\renewcommand{\theHsection}{S\arabic{section}}
\makeatletter
\renewcommand*\l@section{\@dottedtocline{1}{0em}{2.4em}}
\renewcommand*\l@subsection{\@dottedtocline{2}{2.4em}{2.2em}}
\makeatother
\SIcitations

\begin{center}
  {\large\bfseries Supplemental Material for:\\[2pt]
   Machine-Learned Polymorph Energetics and Phase Selection in Hafnia\par}
  \vspace{8pt}
  {\small Sukriti~Manna,$^{1,2,*}$ Shola~Folarin,$^{1,2}$
   Sraddha~Agrawal,$^{1}$ Abibat~Adekoya-Olowofela,$^{1,2}$
   Panchapakesan~Ganesh,$^{3,\dagger}$ Pierre~Darancet,$^{1,\ddagger}$
   and Subramanian~K.~R.~S.~Sankaranarayanan$^{1,2,\S}$\par}
  \vspace{4pt}
  {\footnotesize\itshape
   $^{1}$Center for Nanoscale Materials, Argonne National Laboratory,
   Lemont, Illinois 60439, USA\\
   $^{2}$Department of Mechanical and Industrial Engineering,
   University of Illinois Chicago, Chicago, Illinois 60607, USA\\
   $^{3}$Center for Nanophase Materials Sciences, Oak Ridge National
   Laboratory, Oak Ridge, Tennessee 37831, USA\par}
  \vspace{2pt}
  {\footnotesize $^{*}$smanna@anl.gov\quad $^{\dagger}$ganeshp@ornl.gov\quad
   $^{\ddagger}$darancet@anl.gov\quad $^{\S}$skrssank@uic.edu\par}
\end{center}
\vspace{4pt}
\noindent Equation, figure, table, and section numbers without an
``S'' refer to the main text.

\addtocontents{toc}{\protect\setcounter{tocdepth}{2}}
\tableofcontents

This Supplemental Material gives the data and analysis details behind
the main text, in the order in which they are used there.
Section~\ref{S-si:foundation} compares the present model with
general-purpose MACE foundation models on the training data
(Sec.~\ref{sec:validation}).
Sections~\ref{S-si:polymorphs}--\ref{S-si:elastic} give the full
polymorph, equation-of-state, enthalpy, and elastic-constant data behind
Secs.~\ref{sec:validation} and~\ref{sec:strain}.
Sections~\ref{S-si:adf}--\ref{S-si:seeds} document the analysis of the
molecular dynamics of Sec.~\ref{sec:phase}: the angular fingerprints and
cutoff, the screening of the trajectories, and the per-seed time series.
Section~\ref{S-si:fe} gives the details of the free-energy calculations,
and Sec.~\ref{S-si:thermal} the Raman modes (Sec.~\ref{sec:lattice}) and
the thermal expansion and heat capacity compared with experiment in
Sec.~\ref{sec:phase}.
Section~\ref{S-si:gap} applies the benchmarks of the main text to two
Gaussian approximation potentials trained on other data
(Table~\ref{tab:gap}), Sec.~\ref{S-si:discussion} extends the Discussion
of Sec.~\ref{sec:discussion}, and Sec.~\ref{S-si:notation} collects the
symbols and formulas used throughout.
The Supplemental Material has its own reference list.

\section{Accuracy of foundation models}
\label{S-si:foundation}

\begin{figure}[!htbp]
  \centering
  \includegraphics[width=0.92\textwidth]{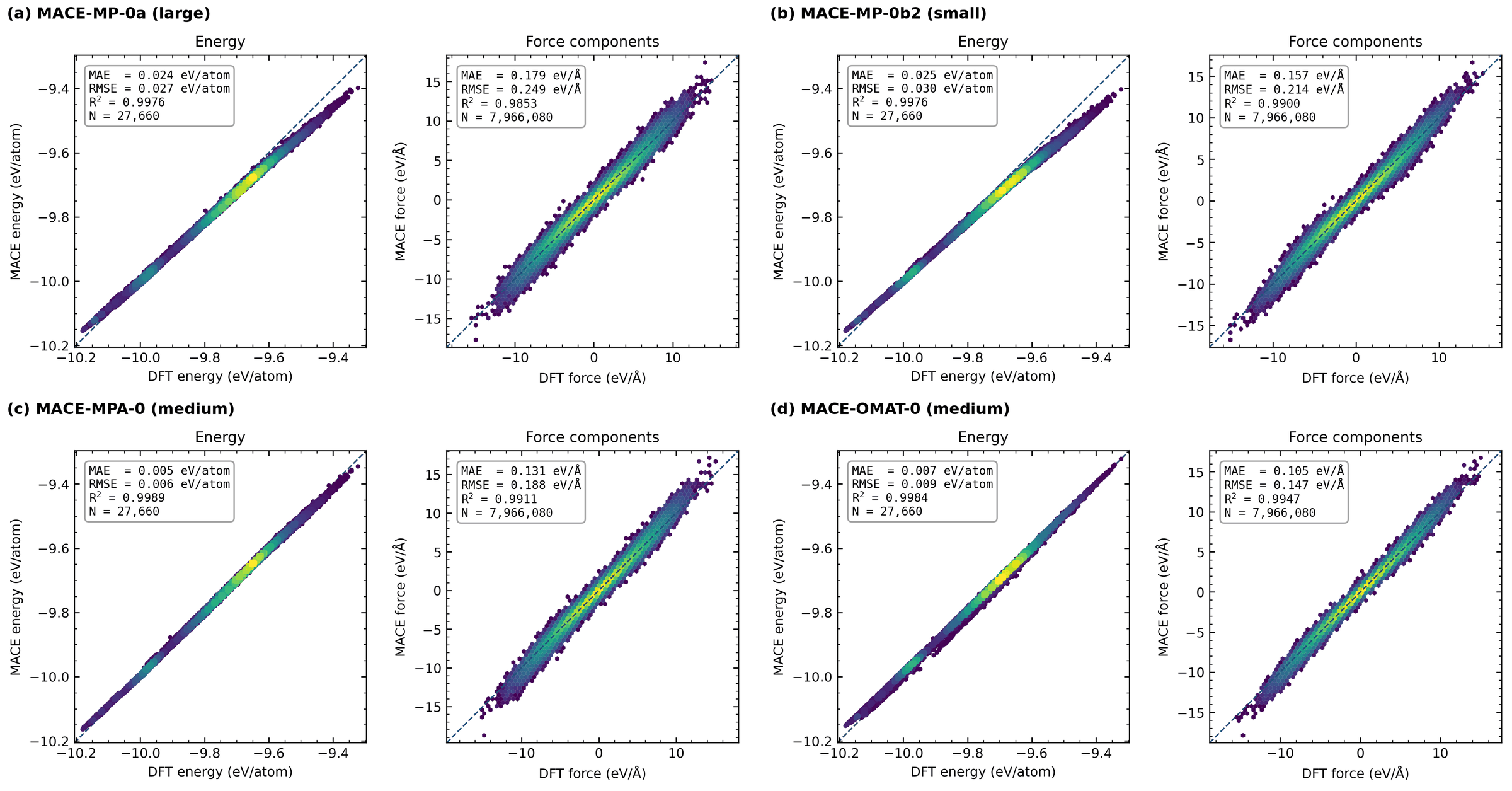}
  \caption{\figtitle{Foundation models against the PBE training data.}
    Parity of foundation-model and DFT energies per atom (left
  panel of each pair) and force components (right panel) for the
  27\,660 training structures, colored by point density:
  (a) MACE-MP-0a (large), (b) MACE-MP-0b2 (small), (c) MACE-MPA-0
  (medium), and (d) MACE-OMAT-0 (medium), all without fine-tuning.
  The dashed line marks parity.}
  \label{S-fig:foundation}
\end{figure}

Table~\ref{S-tab:foundation} and Fig.~\ref{S-fig:foundation} compare
the energy and force errors of four MACE foundation models with those
of the present model on the 27\,660 training structures of the dataset
($7.97\times10^{6}$ force components).
None of the foundation models was fitted to these structures; they
are evaluated as distributed, without fine-tuning.
MACE-MP-0a (large) and MACE-MP-0b2 (small) are trained on the
Materials Project trajectory dataset~\cite{Batatia2023},
MACE-MPA-0 (medium) additionally on the sAlex
dataset~\cite{Schmidt2024}, and MACE-OMAT-0 (medium) on
OMat24~\cite{BarrosoLuque2024}.
For the two MACE-MP-0 models the energies fall progressively below the
parity line as the DFT energy rises, so that high-energy configurations
are underestimated by several tens of meV/atom; MACE-MPA-0 and
MACE-OMAT-0 follow the parity line over the whole range.

\begin{table}[!htbp]
  \footnotesize
  \caption{Energy and force errors on the 27\,660 training structures:
  mean absolute error (MAE) and root-mean-square error (RMSE) of the
  energy per atom and of all force components. Foundation models are
  evaluated without fine-tuning. Force errors are per Cartesian
  component for every model (Table~\ref{tab:rmse} of the main text
  gives the norm of the force error per atom instead).}
  \label{S-tab:foundation}
  \begin{ruledtabular}
  \begin{tabular}{lcccc}
    & \multicolumn{2}{c}{Energy (meV/atom)} & \multicolumn{2}{c}{Force (meV\,\AA$^{-1}$)} \\
    Model & MAE & RMSE & MAE & RMSE \\
    \hline
    MACE-MP-0a (large)   & 24   & 27   & 179 & 249 \\
    MACE-MP-0b2 (small)  & 25   & 30   & 157 & 214 \\
    MACE-MPA-0 (medium)  & 5    & 6    & 131 & 188 \\
    MACE-OMAT-0 (medium) & 7    & 9    & 105 & 147 \\
    \mace{} (this work)  & 0.33 & 0.41 &  12 &  16 \\
  \end{tabular}
  \end{ruledtabular}
\end{table}

\begin{figure}[!htbp]
  \centering
  \includegraphics[width=\textwidth]{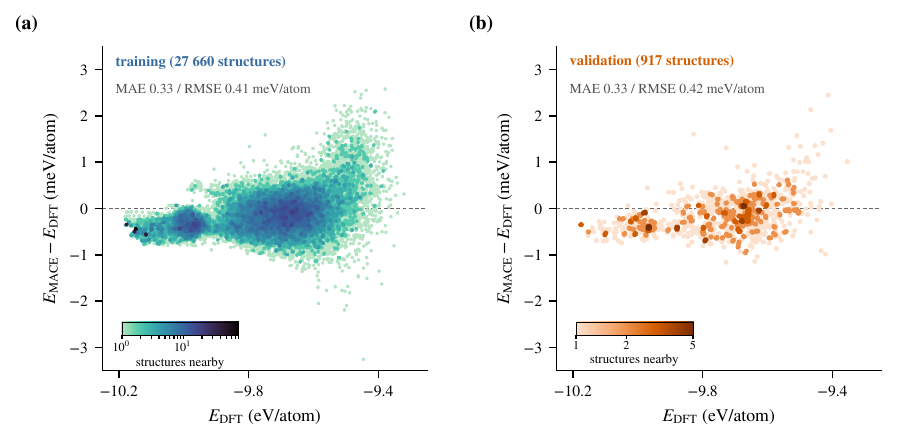}
  \caption{\figtitle{Energy residuals of \mace{}.}
    Energy error per atom, $E_{\rm MACE}-E_{\rm DFT}$, against
    the DFT (PBE) energy for (a)~the $27\,660$ training and (b)~the 917
    validation structures; each structure is a point colored by the
    number of structures nearby (logarithmic scale). MAE and RMSE are
    given in each panel; the dashed line marks zero error. The errors
    stay within about $\pm1$~meV/atom, with a slight positive tail at
    the high-energy end.}
  \label{S-fig:eresid}
\end{figure}

For comparison, Fig.~\ref{S-fig:eresid} shows the energy error of the
present model against the DFT energy for the training and validation
structures.

\section{Polymorph library: energies and lattice parameters}
\label{S-si:polymorphs}

Table~\ref{S-tab:polymorphs_full} lists the energies and volumes of all
17 polymorphs of the library, from DFT and from \mace{}, both at the
DFT geometry and after \mace{} relaxation.
For the eleven structures within 100~\meVatom{} of \monoclinic{} the
\mace{} energy at the DFT geometry is within 1.3~\meVatom{} of DFT, and
\mace{} reproduces the DFT energy ordering of all 17 structures.
The largest errors, 4.8--10.5~\meVatom{}, occur for the open
$P\bar{3}m1$, $Fd\bar{3}m$, and $P3_121$ frameworks, 230--300~\meVatom{}
above the ground state and far from any structure in the training set.
For structures already relaxed with DFT, subsequent \mace{} relaxation
preserves the DFT space-group assignments. The initially unrelaxed
$Pcca$ structure transforms to \pnmc{} under \mace{} relaxation.

Tables~\ref{S-tab:lattice} and~\ref{S-tab:lattice_full} give the
corresponding lattice parameters.
The first lists the five phases discussed in the main text, whose PBE
cells also serve as the starting structures of the MD
(Sec.~\ref{subsec:phase_protocol}) and the reference cells of
Sec.~\ref{S-si:adf}; the second covers the 13 polymorphs within
150~\meVatom{} of \monoclinic{}, for which the largest relative deviation
from DFT is 0.16\% ($Pnma$).

\begin{table}[!htbp]
  \footnotesize
  \caption{All 17 polymorphs of the library, ordered by DFT energy.
  $\Delta E$ in meV\,atom$^{-1}$ relative to $P2_1/c$; ``sp'' is \mace{}
  at the relaxed DFT geometry, ``rel'' after \mace{} relaxation of
  positions and cell (BFGS, $f_{\max} = 5$~meV\,\AA$^{-1}$); err = sp $-$ DFT.
  $V$ in \AA$^3$\,atom$^{-1}$. Space groups from spglib at 0.1~\AA{};
  for all DFT-relaxed input structures, the DFT and \mace{}-relaxed
  space-group assignments agree. The initially unrelaxed $Pcca$
  structure is an exception and transforms to \pnmc{} under \mace{}
  relaxation.
  $^a$The relaxed DFT structure already has the higher symmetry shown in the
  last column.
  $^b$Unrelaxed in DFT; relaxes to $P4_2/nmc$ under \mace{}.
  Apart from distorted configurations of $P2_1/c$, $Pca2_1$,
  $P4_2/nmc$, and $Fm\bar{3}m$, none of these structures was in the
  training set.}
  \label{S-tab:polymorphs_full}
  \begin{ruledtabular}
  \begin{tabular}{lcrrrrrrl}
    Phase (SG) & $N$ & $\Delta E_{\rm DFT}$ & $\Delta E_{\rm sp}$ & err
      & $\Delta E_{\rm rel}$ & $V_{\rm DFT}$ & $V_{\rm MACE}$ & SG after relaxation \\
    \hline
$P2_1/c$ (14) & 12 & 0.0 & 0.0 & 0.0 & 0.0 & 11.63 & 11.65 & $P2_1/c$ \\
$I4_1/amd$ (141) & 12 & 1.0 & 2.3 & 1.3 & 2.3 & 14.15 & 14.17 & $I4_1/amd$ \\
$Pbca$ (61) & 24 & 8.7 & 8.8 & 0.2 & 8.8 & 11.64 & 11.66 & $Pbca$ \\
$Pbcn$ (60) & 12 & 23.4 & 23.4 & 0.1 & 23.4 & 12.40 & 12.42 & $Pbcn$ \\
$Pca2_1$ (29) & 12 & 27.8 & 27.5 & $-0.3$ & 27.5 & 11.21 & 11.22 & $Pca2_1$ \\
$P4_2/mnm$ (136) & 6 & 31.1 & 30.6 & $-0.5$ & 30.6 & 12.68 & 12.70 & $P4_2/mnm$ \\
$Pmn2_1$ (31) & 6 & 47.9 & 47.4 & $-0.5$ & 47.4 & 11.21 & 11.24 & $Pmn2_1$ \\
$P4_2/nmc$ (137) & 6 & 57.5 & 57.1 & $-0.5$ & 57.1 & 11.11 & 11.14 & $P4_2/nmc$ \\
$Ccca$ (68)$^a$ & 12 & 58.2 & 57.7 & $-0.4$ & 57.1 & 11.11 & 11.14 & $P4_2/nmc$ \\
$Fm\bar{3}m$ (225) & 12 & 82.9 & 82.4 & $-0.5$ & 82.4 & 10.81 & 10.83 & $Fm\bar{3}m$ \\
$P2_12_12$ (18)$^a$ & 12 & 90.6 & 90.0 & $-0.7$ & 90.0 & 10.94 & 10.96 & $P\bar{4}2_1m$ \\
$I4/m$ (87) & 24 & 101.1 & 103.1 & 2.0 & 102.9 & 15.94 & 15.92 & $I4/m$ \\
$Pnma$ (62) & 12 & 131.9 & 129.0 & $-3.0$ & 128.8 & 9.96 & 9.96 & $Pnma$ \\
$Pcca$ (54)$^b$ & 12 & 193.4 & 193.7 & 0.2 & 57.1 & 11.11 & 11.14 & $P4_2/nmc$ \\
$P\bar{3}m1$ (164) & 3 & 228.8 & 233.6 & 4.8 & 231.8 & 15.97 & 15.53 & $P\bar{3}m1$ \\
$Fd\bar{3}m$ (227) & 24 & 286.0 & 296.5 & 10.5 & 296.4 & 30.55 & 30.44 & $Fd\bar{3}m$ \\
$P3_121$ (152)$^a$ & 9 & 303.1 & 308.5 & 5.4 & 308.2 & 25.04 & 24.89 & $P6_422$ \\
  \end{tabular}
  \end{ruledtabular}
\end{table}

\begin{table}[!htbp]
  \caption{%
    Equilibrium lattice parameters (\AA{}) and monoclinic angle
    $\beta$ from DFT (PBE) and \mace{}, both relaxed at zero
    pressure, in the standardized conventional setting.
    For \pnmc{} the fluorite-related pseudo-cubic edge is
    $\sqrt{2}\,a = 5.069$ (DFT) and 5.071~\AA{} (\mace{}).
  }
  \label{S-tab:lattice}
  \footnotesize
  \begin{ruledtabular}
  \begin{tabular}{lcccccc}
    Phase &
    \multicolumn{2}{c}{$a$} &
    \multicolumn{2}{c}{$b$} &
    \multicolumn{2}{c}{$c$} \\
    & DFT & \mace{} & DFT & \mace{} & DFT & \mace{} \\
    \hline
    $P2_1/c$$^a$   & 5.138 & 5.141 & 5.191 & 5.193 & 5.311 & 5.314 \\
    \pcatwo{}      & 5.256 & 5.258 & 5.045 & 5.047 & 5.072 & 5.075 \\
    \pnmc{}        & 3.584 & 3.586 & ---   & ---   & 5.191 & 5.197 \\
    $Fm\bar{3}m$   & 5.063 & 5.066 & ---   & ---   & ---   & ---   \\
    $Pbcn$         & 4.905 & 4.907 & 5.778 & 5.781 & 5.251 & 5.253 \\
  \end{tabular}
  \end{ruledtabular}
  \raggedright\footnotesize $^a$$\beta = 99.80^\circ$ (DFT), $99.79^\circ$ (\mace{}).
\end{table}
\begin{table}[!htbp]
  \footnotesize
  \caption{Standardized conventional lattice parameters (\AA) and angle $\beta$ (deg)
  of the 13 polymorphs within 150~meV\,atom$^{-1}$ of $P2_1/c$, from the relaxed DFT
  (PBE) structures and after \mace{} relaxation; ``dev'' is the largest relative
  deviation among $a$, $b$, $c$. All other cell angles are $90^\circ$.
  $^a$Relaxed DFT structure has the higher symmetry given in Table~\ref{S-tab:polymorphs_full}.}
  \label{S-tab:lattice_full}
  \begin{ruledtabular}
  \begin{tabular}{lcccccccc}
    Phase (SG) & \multicolumn{2}{c}{$a$} & \multicolumn{2}{c}{$b$} & \multicolumn{2}{c}{$c$}
      & $\beta$ & dev \\
    & DFT & \mace{} & DFT & \mace{} & DFT & \mace{} & DFT / \mace{} & (\%) \\
    \hline
    $P2_1/c$ (14) & 5.138 & 5.141 & 5.191 & 5.193 & 5.311 & 5.314 & 99.80 / 99.79 & 0.05 \\
    $I4_1/amd$ (141) & 4.010 & 4.012 & 4.010 & 4.012 & 10.556 & 10.559 & 90 & 0.06 \\
    $Pbca$ (61) & 5.171 & 5.174 & 5.309 & 5.312 & 10.176 & 10.181 & 90 & 0.06 \\
    $Pbcn$ (60) & 4.905 & 4.907 & 5.778 & 5.781 & 5.251 & 5.253 & 90 & 0.04 \\
    $Pca2_1$ (29) & 5.256 & 5.258 & 5.045 & 5.047 & 5.072 & 5.075 & 90 & 0.05 \\
    $P4_2/mnm$ (136) & 4.860 & 4.861 & 4.860 & 4.861 & 3.221 & 3.223 & 90 & 0.05 \\
    $Pmn2_1$ (31) & 3.420 & 3.422 & 5.160 & 5.162 & 3.813 & 3.817 & 90 & 0.09 \\
    $P4_2/nmc$ (137) & 3.584 & 3.586 & 3.584 & 3.586 & 5.191 & 5.197 & 90 & 0.10 \\
    $Ccca$ (68)$^a$ & 3.584 & 3.587 & 3.584 & 3.587 & 5.192 & 5.197 & 90 & 0.09 \\
    $Fm\bar{3}m$ (225) & 5.063 & 5.066 & 5.063 & 5.066 & 5.063 & 5.066 & 90 & 0.06 \\
    $P2_12_12$ (18)$^a$ & 5.165 & 5.169 & 5.165 & 5.169 & 4.918 & 4.921 & 90 & 0.07 \\
    $I4/m$ (87) & 10.881 & 10.877 & 10.881 & 10.877 & 3.232 & 3.229 & 90 & 0.09 \\
    $Pnma$ (62) & 5.543 & 5.552 & 3.318 & 3.314 & 6.499 & 6.497 & 90 & 0.16 \\
  \end{tabular}
  \end{ruledtabular}
\end{table}

\section{Clamped-ion energy--volume curves}
\label{S-si:clamped}

\begin{figure}[!htbp]
  \centering
  \includegraphics[width=0.56\textwidth]{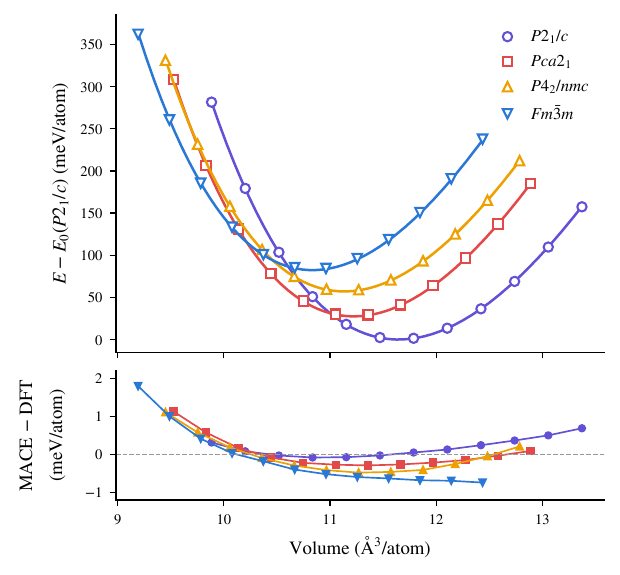}
  \caption{\figtitle{Clamped-ion equations of state.}
    Clamped-ion energy--volume curves (homogeneous scaling,
  no relaxation) of four \hfo{} polymorphs: DFT (symbols) and
  Birch--Murnaghan fits to \mace{} (lines), relative to the
  \monoclinic{} minimum; bottom, \mace{} $-$ DFT at each volume.}
  \label{S-fig:eos_clamped}
\end{figure}

As an additional test away from equilibrium, the PBE-relaxed unit
cells of \monoclinic{}, \pcatwo{}, \pnmc{}, and $Fm\bar{3}m$ were
scaled homogeneously to 12 volumes spanning $\pm15\%$ of the
equilibrium volume, with the cell shape and fractional coordinates
held fixed, and evaluated with DFT and with \mace{}
(Fig.~\ref{S-fig:eos_clamped}, Table~\ref{S-tab:eos_clamped}).
None of these 48 configurations was in the dataset; away from
equilibrium they carry residual DFT forces of up to 1.4~eV/\AA{}.
\mace{} reproduces the DFT energies with a mean absolute error of
0.38~\meVatom{} (at most 1.8~\meVatom{}, at the most compressed cubic
cell).
Because neither the ions nor the cell shape relax, $B_0$ from these
curves is a clamped-ion bulk modulus; it exceeds the relaxed values of
Table~\ref{tab:eos} for the non-cubic phases (e.g., 252 vs 194~GPa
for \monoclinic{}), whereas for $Fm\bar{3}m$, which has no internal
degrees of freedom, the two agree (268~GPa).

\begin{table}[!htbp]
  \footnotesize
  \caption{Birch--Murnaghan parameters of the clamped-ion curves of
  Fig.~\ref{S-fig:eos_clamped}: $V_0$ (\AA$^3$/atom), clamped-ion $B_0$
  (GPa), $B_0'$, and $\Delta E$ relative to \monoclinic{} (\meVatom{}).}
  \label{S-tab:eos_clamped}
  \begin{ruledtabular}
  \begin{tabular}{lcccccccc}
      & \multicolumn{2}{c}{$V_0$} & \multicolumn{2}{c}{$B_0$}
      & \multicolumn{2}{c}{$B_0'$} & \multicolumn{2}{c}{$\Delta E$} \\
    Phase & DFT & \mace{} & DFT & \mace{} & DFT & \mace{} & DFT & \mace{} \\
    \hline
    $P2_1/c$      & 11.65 & 11.65 & 252 & 253 & 4.35 & 4.36 &  0.0 &  0.0 \\
    $Pca2_1$      & 11.22 & 11.22 & 261 & 262 & 4.36 & 4.38 & 27.8 & 27.5 \\
    $P4_2/nmc$    & 11.13 & 11.13 & 258 & 259 & 4.31 & 4.30 & 57.5 & 57.1 \\
    $Fm\bar{3}m$  & 10.83 & 10.84 & 268 & 269 & 4.41 & 4.45 & 82.8 & 82.4 \\
  \end{tabular}
  \end{ruledtabular}
\end{table}

\section{Enthalpy under pressure and tension}
\label{S-si:enthalpy}

The enthalpies of Sec.~\ref{subsec:pressure} of the main text follow
from the relaxed equations of state (Table~\ref{tab:eos}): for each
phase the Birch--Murnaghan fit gives $E(V)$ and $P(V) = -dE/dV$, and
$H(P) = E + PV$ is evaluated only at pressures whose volumes lie within
the sampled range of that phase, so no fit is extrapolated
(Table~\ref{S-tab:enthalpy}).
Crossing pressures relative to \monoclinic{} within the sampled range
(DFT\,/\,\mace{}): $I4_1/amd$ $-0.1$\,/\,$-0.1$~GPa, $Pbcn$
$-4.7$\,/\,$-4.8$~GPa, and $P4_2/mnm$ $-4.7$\,/\,$-4.7$~GPa; no phase
crosses below \monoclinic{} under compression up to 12~GPa.

\begin{table}[!htbp]
  \footnotesize
  \caption{Enthalpy relative to \monoclinic{} at hydrostatic pressure
  $P$ (\meVatom{}; DFT\,/\,\mace{}), from the relaxed equations of state;
  negative $P$ is tension.}
  \label{S-tab:enthalpy}
  \begin{ruledtabular}
  \begin{tabular}{lcccc}
    Phase & $-5$~GPa & 0 & 5~GPa & 10~GPa \\
    \hline
    \pcatwo{} & 41.3 / 41.0 & 27.7 / 27.4 & 15.3 / 15.1 & 5.1 / 5.1 \\
    $Pbca$ & 8.7 / 8.8 & 8.7 / 8.9 & 9.5 / 9.8 & 11.0 / 11.3 \\
    $Pbcn$ & $-1.4$ / $-1.3$ & 23.4 / 23.4 & 47.0 / 47.0 & 69.4 / 69.2 \\
    $I4_1/amd$ & $-79.2$ / $-77.7$ & 0.8 / 2.1 & 78.5 / 79.7 & 155.1 / 156.1 \\
    $P4_2/mnm$ & $-1.9$ / $-2.2$ & 31.0 / 30.5 & 64.2 / 63.5 & 98.7 / 97.9 \\
    \pnmc{} & 72.9 / 72.4 & 57.4 / 56.9 & 41.6 / 41.3 & 27.1 / 27.0 \\
    $Pnma$ & 185.0 / 182.6 & 131.9 / 128.8 & 81.1 / 77.7 & 34.0 / 30.4 \\
  \end{tabular}
  \end{ruledtabular}
\end{table}

\section{Elastic constant tensors}
\label{S-si:elastic}

Table~\ref{S-tab:elastic} gives the relaxed-ion elastic constants and
Hill moduli of the five phases of the main text, with the difference
$\Delta$ between \mace{} and DFT for every component.
The largest absolute difference is 5.0~GPa ($C_{11}$ of \pcatwo{});
the largest relative difference is in the soft shear constant $C_{44}$
of \pnmc{} (14.8 versus 18.1~GPa).
Table~\ref{S-tab:Cij} extends the comparison to 15 polymorphs.
Over all 139 non-zero components the mean absolute difference is
2.3~GPa; the largest single deviation, 24.5~GPa, is in $C_{33}$ of the
high-energy $Pnma$ phase.

\begin{table}[!htbp]
  \footnotesize
  \centering
  \caption{%
    Relaxed-ion elastic constants $C_{ij}$ and Voigt--Reuss--Hill bulk ($B_H$)
    and shear ($G_H$) moduli (GPa) from DFT (PBE, VASP finite strain, $\pm1\%$)
    and \mace{} (same protocol); $\Delta = $ \mace{} $-$ DFT.
    Standardized conventional settings (Table~\ref{S-tab:lattice}).
    $^a$Monoclinic components $C_{15}$, $C_{25}$, $C_{35}$, $C_{46}$:
    45.7/45.3, $-8.5$/$-8.6$, 5.1/4.2, $-9.7$/$-9.3$ (DFT/\mace{}).
    $^b$6-atom setting; in the 45$^\circ$-rotated fluorite-like setting
    $C_{11}' = 492.8$/490.8, $C_{12}' = 128.6$/130.8,
    $C_{66}' = 71.2$/70.2~GPa.
    The full set for 15 polymorphs is in Table~\ref{S-tab:Cij}.
  }
  \label{S-tab:elastic}
  \footnotesize
  \begin{ruledtabular}
  \begin{tabular}{llrrrrrrrrrrr}
    Phase & & $C_{11}$ & $C_{22}$ & $C_{33}$ & $C_{44}$ & $C_{55}$ & $C_{66}$
      & $C_{12}$ & $C_{13}$ & $C_{23}$ & $B_H$ & $G_H$ \\
    \hline
    \multirow{3}{*}{$P2_1/c$$^a$} & DFT & 344.5 & 410.3 & 298.3 & 92.5 & 96.3 & 136.5 & 175.5 & 109.7 & 168.7 & 211.0 & 101.2 \\
      & \mace{} & 346.2 & 413.6 & 302.3 & 92.4 & 96.5 & 136.1 & 177.5 & 110.9 & 167.3 & 212.6 & 101.7 \\
      & $\Delta$ & 1.7 & 3.3 & 4.0 & $-$0.1 & 0.2 & $-$0.4 & 2.0 & 1.2 & $-$1.4 & 1.6 & 0.5 \\[3pt]
    \multirow{3}{*}{\pcatwo{}} & DFT & 386.1 & 412.0 & 408.0 & 92.7 & 88.2 & 131.1 & 152.3 & 117.4 & 137.8 & 224.3 & 113.5 \\
      & \mace{} & 381.1 & 412.2 & 405.1 & 92.3 & 88.1 & 131.4 & 152.0 & 116.3 & 137.7 & 223.0 & 113.1 \\
      & $\Delta$ & $-$5.0 & 0.2 & $-$2.9 & $-$0.4 & $-$0.1 & 0.3 & $-$0.3 & $-$1.1 & $-$0.1 & $-$1.3 & $-$0.4 \\[3pt]
    \multirow{3}{*}{\pnmc{}$^b$} & DFT & 381.9 & 381.9 & 300.8 & 18.1 & 18.1 & 182.1 & 239.5 & 60.8 & 60.8 & 190.9 & 63.6 \\
      & \mace{} & 380.9 & 380.9 & 301.7 & 14.8 & 14.8 & 180.0 & 240.6 & 62.0 & 62.0 & 191.6 & 59.8 \\
      & $\Delta$ & $-$1.0 & $-$1.0 & 0.9 & $-$3.3 & $-$3.3 & $-$2.1 & 1.1 & 1.2 & 1.2 & 0.7 & $-$3.8 \\[3pt]
    \multirow{3}{*}{$Fm\bar{3}m$} & DFT & 581.4 & 581.4 & 581.4 & 70.4 & 70.4 & 70.4 & 110.9 & 110.9 & 110.9 & 267.7 & 117.1 \\
      & \mace{} & 582.3 & 582.3 & 582.3 & 70.3 & 70.3 & 70.3 & 112.4 & 112.4 & 112.4 & 269.1 & 116.9 \\
      & $\Delta$ & 0.9 & 0.9 & 0.9 & $-$0.1 & $-$0.1 & $-$0.1 & 1.5 & 1.5 & 1.5 & 1.4 & $-$0.2 \\[3pt]
    \multirow{3}{*}{$Pbcn$} & DFT & 296.9 & 273.9 & 317.4 & 69.2 & 104.3 & 107.9 & 174.0 & 165.9 & 99.6 & 194.2 & 82.3 \\
      & \mace{} & 295.5 & 270.9 & 314.6 & 69.5 & 106.3 & 107.0 & 174.2 & 168.0 & 101.1 & 194.1 & 81.6 \\
      & $\Delta$ & $-$1.4 & $-$3.0 & $-$2.8 & 0.3 & 2.0 & $-$0.9 & 0.2 & 2.1 & 1.5 & $-$0.1 & $-$0.7 \\[3pt]
  \end{tabular}
  \end{ruledtabular}
\end{table}

\begin{table}[!htbp]
  \caption{Relaxed-ion elastic constants and Hill moduli (GPa) of 15 polymorphs from DFT
  (PBE; VASP \texttt{IBRION}=6, \texttt{ISIF}=3, \texttt{POTIM}=0.01, \texttt{NFREE}=2)
  and \mace{} (same $\pm1\%$ central-difference strains, ions relaxed to
  $5\times10^{-4}$~eV\,\AA$^{-1}$), in the standardized conventional settings.
  VASP's XX YY ZZ XY YZ ZX order is converted to Voigt order.
  Excluded: $Pcca$ (unrelaxed in DFT; not Born-stable) and $P\bar{3}m1$ (no
  elastic output). For $P2_1/c$ the non-zero $C_{15}$, $C_{25}$, $C_{35}$, $C_{46}$ are
  45.7/45.3, $-8.5$/$-8.6$, 5.1/4.2, $-9.7$/$-9.3$ (DFT/\mace{}).
  Over all 139 non-zero components: MAE 2.3~GPa, RMSE 3.5~GPa.}
  \label{S-tab:Cij}
  \scriptsize
  \begin{ruledtabular}
  \begin{tabular}{llrrrrrrrrrrr}
    Phase & & $C_{11}$ & $C_{22}$ & $C_{33}$ & $C_{44}$ & $C_{55}$ & $C_{66}$
      & $C_{12}$ & $C_{13}$ & $C_{23}$ & $B_H$ & $G_H$ \\
    \hline
    \multirow{2}{*}{$P2_1/c$} & DFT & 344.5 & 410.3 & 298.3 & 92.5 & 96.3 & 136.5 & 175.5 & 109.7 & 168.7 & 211.0 & 101.2 \\
      & \mace{} & 346.2 & 413.6 & 302.3 & 92.4 & 96.5 & 136.1 & 177.5 & 110.9 & 167.3 & 212.6 & 101.7 \\[2pt]
    \multirow{2}{*}{$I4_1/amd$} & DFT & 369.4 & 369.4 & 229.0 & 31.0 & 31.0 & 38.3 & 108.3 & 145.8 & 145.8 & 193.1 & 50.6 \\
      & \mace{} & 365.6 & 365.6 & 230.7 & 28.9 & 28.9 & 40.1 & 106.1 & 145.3 & 145.3 & 192.1 & 49.6 \\[2pt]
    \multirow{2}{*}{$Pbca$} & DFT & 399.7 & 340.4 & 390.2 & 77.6 & 135.8 & 105.6 & 189.2 & 167.3 & 113.9 & 228.0 & 105.1 \\
      & \mace{} & 398.0 & 339.3 & 391.4 & 78.7 & 136.8 & 104.5 & 185.2 & 168.1 & 114.0 & 227.2 & 105.5 \\[2pt]
    \multirow{2}{*}{$Pbcn$} & DFT & 296.9 & 273.9 & 317.4 & 69.2 & 104.3 & 107.9 & 174.0 & 165.9 & 99.6 & 194.2 & 82.3 \\
      & \mace{} & 295.5 & 270.9 & 314.6 & 69.5 & 106.3 & 107.0 & 174.2 & 168.0 & 101.1 & 194.1 & 81.6 \\[2pt]
    \multirow{2}{*}{$Pca2_1$} & DFT & 386.1 & 412.0 & 408.0 & 92.7 & 88.2 & 131.1 & 152.3 & 117.4 & 137.8 & 224.3 & 113.5 \\
      & \mace{} & 381.1 & 412.2 & 405.1 & 92.3 & 88.1 & 131.4 & 152.0 & 116.3 & 137.7 & 223.0 & 113.1 \\[2pt]
    \multirow{2}{*}{$P4_2/mnm$} & DFT & 274.7 & 274.7 & 482.1 & 102.8 & 102.8 & 212.3 & 191.0 & 158.3 & 158.3 & 223.2 & 104.0 \\
      & \mace{} & 279.4 & 279.4 & 481.4 & 104.5 & 104.5 & 209.9 & 195.1 & 156.4 & 156.4 & 224.8 & 104.9 \\[2pt]
    \multirow{2}{*}{$Pmn2_1$} & DFT & 392.1 & 384.6 & 356.0 & 117.6 & 165.2 & 91.2 & 118.1 & 260.7 & 191.8 & 250.4 & 102.6 \\
      & \mace{} & 394.2 & 383.4 & 352.2 & 119.6 & 164.6 & 89.8 & 118.2 & 259.8 & 193.9 & 250.5 & 102.1 \\[2pt]
    \multirow{2}{*}{$P4_2/nmc$} & DFT & 381.9 & 381.9 & 300.8 & 18.1 & 18.1 & 182.1 & 239.5 & 60.8 & 60.8 & 190.9 & 63.6 \\
      & \mace{} & 380.9 & 380.9 & 301.7 & 14.8 & 14.8 & 180.0 & 240.6 & 62.0 & 62.0 & 191.6 & 59.8 \\[2pt]
    \multirow{2}{*}{$Ccca$} & DFT & 492.5 & 489.1 & 303.6 & 16.4 & 16.6 & 69.9 & 127.7 & 66.9 & 55.9 & 191.1 & 61.7 \\
      & \mace{} & 491.0 & 491.0 & 301.8 & 15.0 & 15.1 & 70.1 & 130.8 & 62.1 & 62.1 & 191.7 & 60.0 \\[2pt]
    \multirow{2}{*}{$Fm\bar{3}m$} & DFT & 581.4 & 581.4 & 581.4 & 70.4 & 70.4 & 70.4 & 110.9 & 110.9 & 110.9 & 267.7 & 117.1 \\
      & \mace{} & 582.3 & 582.3 & 582.3 & 70.3 & 70.3 & 70.3 & 112.4 & 112.4 & 112.4 & 269.1 & 116.9 \\[2pt]
    \multirow{2}{*}{$P2_12_12$} & DFT & 260.9 & 260.9 & 350.9 & 122.1 & 122.1 & 132.9 & 215.6 & 183.7 & 183.7 & 225.7 & 78.0 \\
      & \mace{} & 269.4 & 269.4 & 354.9 & 122.7 & 122.7 & 132.2 & 211.2 & 185.6 & 185.6 & 227.8 & 83.0 \\[2pt]
    \multirow{2}{*}{$I4/m$} & DFT & 130.1 & 130.1 & 321.2 & 65.8 & 65.8 & 24.2 & 118.1 & 68.2 & 68.2 & 117.6 & 36.1 \\
      & \mace{} & 125.8 & 125.8 & 320.4 & 64.5 & 64.5 & 25.2 & 119.9 & 66.6 & 66.6 & 116.2 & 31.2 \\[2pt]
    \multirow{2}{*}{$Pnma$} & DFT & 480.0 & 344.3 & 391.8 & 52.6 & 86.5 & 140.0 & 165.7 & 194.8 & 132.3 & 240.1 & 97.8 \\
      & \mace{} & 482.9 & 342.9 & 416.3 & 50.6 & 95.2 & 137.2 & 165.8 & 200.9 & 139.1 & 245.8 & 99.0 \\[2pt]
    \multirow{2}{*}{$Fd\bar{3}m$} & DFT & 99.2 & 99.2 & 99.2 & 17.2 & 17.2 & 17.2 & 79.2 & 79.2 & 79.2 & 85.9 & 13.8 \\
      & \mace{} & 101.7 & 101.7 & 101.7 & 17.8 & 17.8 & 17.8 & 81.7 & 81.7 & 81.7 & 88.4 & 14.1 \\[2pt]
    \multirow{2}{*}{$P3_121$} & DFT & 87.8 & 87.8 & 93.7 & 10.2 & 10.2 & 15.7 & 56.4 & 64.2 & 64.2 & 70.7 & 12.6 \\
      & \mace{} & 94.0 & 94.0 & 100.1 & 12.6 & 12.6 & 16.3 & 61.3 & 69.4 & 69.4 & 76.2 & 14.1 \\[2pt]
  \end{tabular}
  \end{ruledtabular}
\end{table}

\section{Angular distribution analysis: definitions and reference fingerprints}
\label{S-si:adf}

\subsection{Definitions}

\begin{figure}[!htbp]
  \centering
  \includegraphics[width=0.8\textwidth]{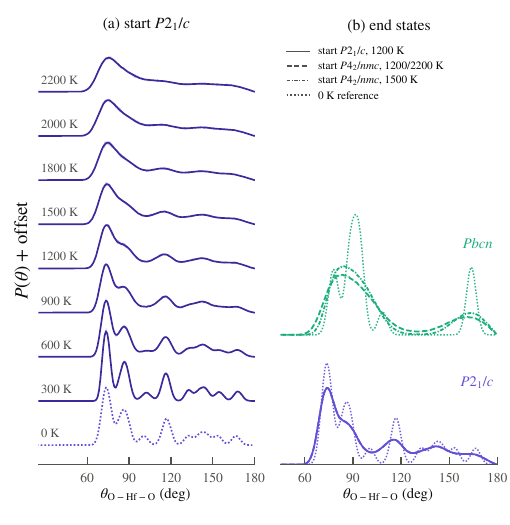}
  \caption{%
    \figtitle{Bond-angle signatures of the MD end states.}
    O--Hf--O bond-angle distribution $P(\theta)$, Eq.~(\ref{eq:adf}),
    of the 2592-atom MD runs over the final 100~ps.
    (a)~Runs started in \monoclinic{}, temperature increasing upward
    (curves offset), above the ideal 0~K \monoclinic{} distribution
    (dotted).
    Lines are seed means; bands span the range over the five seeds,
    magnified five-fold for visibility (true width at most
    0.001~deg$^{-1}$).
    (b)~End states compared with their 0~K references (dotted;
    Gaussian broadening $3^\circ$): the \monoclinic{} state reached at
    1200~K from both starting phases, and the $Pbcn$ state reached from
    \pnmc{} at 1500 and 2200~K, averaged over the seeds that ended in
    that state (bands, seed range to scale).
    No run was started in $Pbcn$; it appears only as an end state.
  }
  \label{S-fig:phase_acf}
\end{figure}

For each Hf atom $i$, all O atoms within $r_c$ are taken as bonded
neighbors, and every pair $(j,k)$ of those neighbors contributes the
angle $\theta_{jik}$.
The histogram (bin width $1^\circ$) is accumulated over all Hf atoms and
all retained frames of a trajectory and normalized to unit area in
deg$^{-1}$; no $\sin\theta$ Jacobian is removed.
The O-centered Hf--O--Hf distribution is defined analogously.
Periodic images are handled with the ASE neighbor list.
For each (initial polymorph, $T$) pair, $P(\theta)$ is accumulated
separately for every seed and every 100-ps block.
In Fig.~\ref{S-fig:phase_acf},
$P(\theta)$ of each seed is accumulated over the frames of its final
100~ps; the line is the mean over seeds and the band the full range
over seeds (the seed-to-seed spread), magnified five-fold where all
seeds reach the same state.

The Jensen--Shannon distance between two distributions $p$ and $q$
(normalized over bins) is

\begin{equation}
  D_{\rm JS}(p,q) = \sqrt{\tfrac{1}{2}\,{\rm KL}(p\,\|\,m)
                       + \tfrac{1}{2}\,{\rm KL}(q\,\|\,m)},
  \qquad m = \tfrac{1}{2}(p+q),
  \label{S-eq:js}
\end{equation}

\noindent with ${\rm KL}(p\,\|\,m) = \sum_b p_b \log_2 (p_b/m_b)$, so that
$0 \le D_{\rm JS} \le 1$.
$D_{\rm JS}$ is used to compare a run with reference distributions at
the same or the nearest temperature (runs that remain in their starting
phase, and the 0~K cells of Fig.~\ref{S-fig:refadf}). The seed-to-seed
$D_{\rm JS}$ within one (initial phase, $T$) set gives the noise floor
against which those distances are judged.

\subsection{Reference fingerprints}

\begin{figure}[!htbp]
  \centering
  \includegraphics[width=0.9\textwidth]{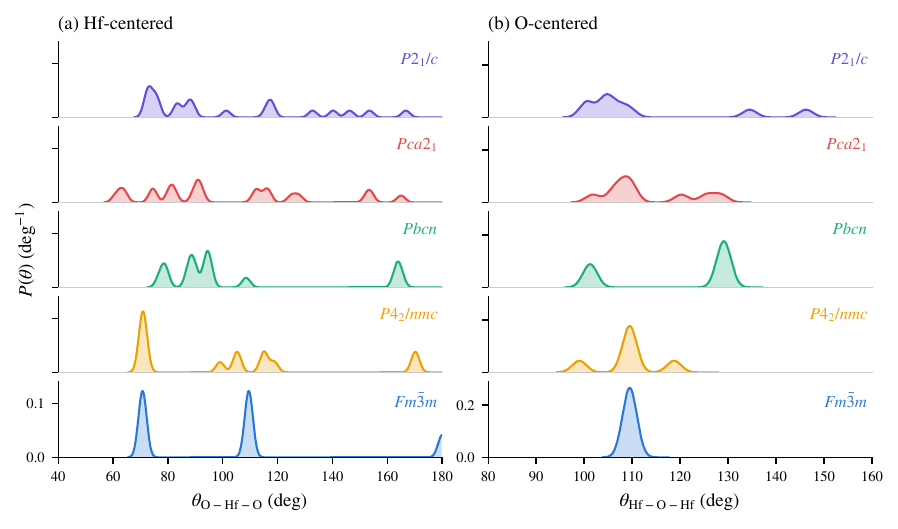}
  \caption{\figtitle{Angle fingerprints of the ideal polymorphs.}
    Reference bond-angle distributions of the ideal 0~K
  \hfo{} polymorphs: (a)~O--Hf--O (Hf-centered) and (b)~Hf--O--Hf
  (O-centered), $r_c = 2.65$~\AA{}, Gaussian broadening
  $\sigma = 1.5^\circ$; one row per phase, with a common density
  scale in each column.
  Cells: literature fractional coordinates on the PBE lattice
  parameters (Table~\ref{S-tab:lattice}).}
  \label{S-fig:refadf}
\end{figure}

Figure~\ref{S-fig:refadf} shows $P(\theta)$ for the ideal 0~K cells of
five polymorphs, built from literature fractional coordinates on the
PBE lattice parameters of Table~\ref{S-tab:lattice}.
The eight-fold phases are dominated by the $\approx 70^\circ$ angle
between O atoms on a common cube edge, with the second feature at
$109.5^\circ$ (cubic) split into $\approx 105^\circ$ and
$\approx 115^\circ$ in \pnmc{}, and the trans-O angle at $180^\circ$
(cubic) reduced to $\approx 170^\circ$ (tetragonal).
The seven-fold \monoclinic{} and \pcatwo{} phases instead give a
broad multi-peak pattern between $60^\circ$ and $170^\circ$, with no
dominant $70^\circ$ peak.
The six-fold $Pbcn$ phase, a distorted octahedron, gives peaks near
$78^\circ$, $88$--$94^\circ$, and $108^\circ$ and a trans-O peak at
$164^\circ$; at high temperature these merge into the two broad peaks
near $82^\circ$ and $160^\circ$ seen in the MD.
Table~\ref{S-tab:fingerprints} summarizes these signatures, which underlie
the phase assignment in Sec.~\ref{subsec:adf} of the main text.

\begin{table}[!htbp]
  \caption{O--Hf--O fingerprints of the ideal 0~K polymorphs
  (Fig.~\ref{S-fig:refadf}) and how each is recognized in the MD.}
  \label{S-tab:fingerprints}
  \small
  \begin{ruledtabular}
  \begin{tabular}{p{2.4cm} c
                  p{5.6cm}
                  p{5.6cm}}
    \raggedright\arraybackslash Phase & CN$_{\rm Hf}$ & \raggedright\arraybackslash Main features of $P(\theta)$ & \raggedright\arraybackslash Signature used in the MD \\ \hline
    \raggedright\arraybackslash $Fm\bar{3}m$ & 8 & \raggedright\arraybackslash sharp peaks at $70.5^\circ$ (cube edge), $109.5^\circ$, and $180^\circ$ (trans-O) & \raggedright\arraybackslash strong $70^\circ$ peak, single $109.5^\circ$ peak \\
    \raggedright\arraybackslash $P4_2/nmc$ & 8 & \raggedright\arraybackslash $\approx 70^\circ$ peak; $109.5^\circ$ split into $\approx105^\circ$ and $\approx115^\circ$; trans-O at $\approx170^\circ$ & \raggedright\arraybackslash strong $70^\circ$ peak with a split second feature \\
    \raggedright\arraybackslash $P2_1/c$ & 7 & \raggedright\arraybackslash broad multi-peak pattern between $60^\circ$ and $170^\circ$, no dominant $70^\circ$ peak & \raggedright\arraybackslash seven-fold coordination with $\beta \approx 99^\circ$ \\
    \raggedright\arraybackslash $Pca2_1$ & 7 & \raggedright\arraybackslash similar to $P2_1/c$, broad multi-peak pattern & \raggedright\arraybackslash seven-fold coordination with an orthorhombic cell \\
    \raggedright\arraybackslash $Pbcn$ & 6 & \raggedright\arraybackslash distorted octahedron: peaks near $78^\circ$, $88$--$94^\circ$, $108^\circ$, and $164^\circ$ (0~K); two broad peaks at $\approx82^\circ$ and $\approx160^\circ$ in the MD & \raggedright\arraybackslash six-fold coordination, orthogonal cell, volume $\approx5\%$ above $P2_1/c$ at the same temperature \\
  \end{tabular}
  \end{ruledtabular}
\end{table}

Each trajectory is assigned a state automatically from its
final-state descriptors with the rules of Table~\ref{S-tab:labelrules},
applied in the order listed.

\begin{table}[!htbp]
  \caption{Rules used to assign the state reached by each trajectory
  (applied in order). $D_{\rm Hf}$ and $D_{\rm O}$ are diffusion
  coefficients from the mean-square displacement over the second half
  of the run; $\beta_{\rm dev}$ is the largest deviation of a cell angle
  from $90^\circ$; the anisotropy is $(\max - \min)/{\rm mean}$ of the
  cell lengths.}
  \label{S-tab:labelrules}
  \small
  \begin{ruledtabular}
  \begin{tabular}{p{3.2cm}
                  p{12.6cm}}
    \raggedright\arraybackslash State & \raggedright\arraybackslash Condition \\ \hline
    \raggedright\arraybackslash liquid & \raggedright\arraybackslash $D_{\rm Hf} > 0.01$~\AA$^2$/ps \\
    \raggedright\arraybackslash superionic (suffix) & \raggedright\arraybackslash $D_{\rm O} > 0.01$~\AA$^2$/ps with $D_{\rm Hf} \le 0.01$~\AA$^2$/ps; added to the label below \\
    \raggedright\arraybackslash $Pbcn$ (six-fold) & \raggedright\arraybackslash $\langle{\rm CN_{Hf}}\rangle < 6.5$ and $\beta_{\rm dev} < 4^\circ$ \\
    \raggedright\arraybackslash $P2_1/c$ (seven-fold) & \raggedright\arraybackslash $6.5 \le \langle{\rm CN_{Hf}}\rangle < 7.5$ and $\beta_{\rm dev} > 4^\circ$ \\
    \raggedright\arraybackslash $P4_2/nmc$ or $Fm\bar{3}m$ & \raggedright\arraybackslash $\langle{\rm CN_{Hf}}\rangle \ge 7.5$; cubic if the anisotropy is below 0.01 \\
    \raggedright\arraybackslash mixed & \raggedright\arraybackslash none of the above \\
  \end{tabular}
  \end{ruledtabular}
\end{table}

In the analyzed range ($T \le 2200$~K) every run falls into the
$P2_1/c$ or $Pbcn$ class, except one \pnmc{}-initialized run at
1200~K, classed as mixed.

\subsection{Choice of cutoff}

\begin{figure}[!htbp]
  \centering
  \includegraphics[width=0.5\textwidth]{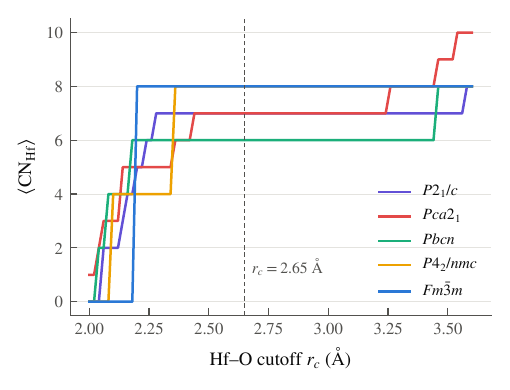}
  \caption{\figtitle{Choice of the Hf--O cutoff.}
    Mean Hf--O coordination number of the ideal polymorph
  cells versus cutoff radius. The dashed line marks the cutoff used
  throughout, $r_c = 2.65$~\AA{}.}
  \label{S-fig:rcut}
\end{figure}

Figure~\ref{S-fig:rcut} shows the Hf coordination number of each ideal
cell as a function of $r_c$.
All five phases reach their nominal first-shell coordination (6, 7,
or 8) by $r_c \approx 2.4$~\AA{} and remain on that plateau to
$r_c \approx 3.25$~\AA{}, where the second shell of \pcatwo{} enters
first.
The value $r_c = 2.65$~\AA{} lies in the lower half of this plateau.

\begin{figure}[!htbp]
  \centering
  \includegraphics[width=\textwidth]{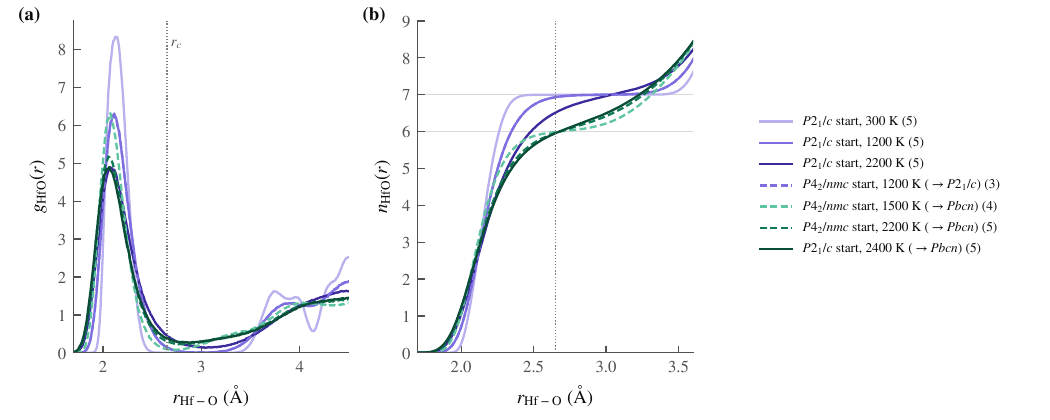}
  \caption{\figtitle{Hf--O pair structure of the MD end states.}
    (a)~Hf--O radial distribution function $g_{\rm HfO}(r)$ and
  (b)~running coordination number $n_{\rm HfO}(r)$ (number of O within
  $r$ of a Hf atom) of the 2592-atom runs over the final 100~ps,
  averaged over the seeds that reached the state indicated (number in
  parentheses). Solid: started in \monoclinic{}; dashed: started in
  \pnmc{}. Purple: \monoclinic{} end state; green: $Pbcn$ end state.
  The dotted line marks $r_c$; the gray lines in (b) mark six- and
  seven-fold coordination.}
  \label{S-fig:gr}
\end{figure}

In the MD, the cutoff must also separate the thermally broadened first
shell from the second.
Figure~\ref{S-fig:gr} shows the seed-averaged Hf--O radial distribution
and running coordination number of representative runs over their
final 100~ps.
The running coordination makes the distinction between the two end
states direct: in every \monoclinic{} state $n_{\rm HfO}(r)$ reaches
a shoulder near seven (7.00 at 300~K, 6.93 at 1200~K from either start,
6.50 at $r_c$ at 2200~K), whereas in every $Pbcn$ state, whether reached
from \pnmc{} at 1500 or 2200~K or from \monoclinic{} at 2400~K, it
flattens at six (5.95--5.99 at $r_c$) before rising into the second
shell.
The first peak of $Pbcn$ (2.06--2.08~\AA{}) lies slightly inside that of
\monoclinic{} (2.08--2.13~\AA{}).
At 300~K the first and second shells are separated by a gap with
$g_{\rm HfO} = 0$ from 2.59 to 3.29~\AA{}, so $\langle{\rm CN_{Hf}}\rangle
= 7.00$ for every $r_c$ between 2.5 and 2.9~\AA{}.
At higher temperatures the first minimum of $g_{\rm HfO}(r)$ lies
between 2.68 and 3.14~\AA{} in the other 65 trajectories, above $r_c$.
The tail of the first shell beyond $r_c$ grows with temperature,
which is why $\langle{\rm CN_{Hf}}\rangle$ of the monoclinic runs
falls from 7.00 to 6.51 at 2200~K (main text): for a tetragonal run
at 1200~K that returned to \monoclinic{}, $\langle{\rm CN_{Hf}}\rangle$
is 6.74 at $r_c = 2.5$~\AA{}, 6.93 at 2.65~\AA{}, and 7.00 at the first
minimum.
These shifts are uniform across runs at a given temperature and do
not affect the phase assignment, which separates the seven-fold
monoclinic state from the six-fold $Pbcn$ state by the cell angle as
well as by coordination (Table~\ref{S-tab:labelrules}); in $Pbcn$ runs
$\langle{\rm CN_{Hf}}\rangle = 5.96$--5.99 at $r_c$.

\section{MD trajectory screening and space groups}
\label{S-si:mdqc}

Every trajectory was screened from its LAMMPS log and input before
analysis, with the criteria of Table~\ref{S-tab:qccriteria}.
Volume changes inside the discarded first 100~ps were recorded but not
penalized; they mark transformations that start immediately.

\begin{table}[!htbp]
  \caption{Criteria a trajectory had to pass before analysis.}
  \label{S-tab:qccriteria}
  \small
  \begin{ruledtabular}
  \begin{tabular}{p{3.4cm}
                  p{12.4cm}}
    \raggedright\arraybackslash Check & \raggedright\arraybackslash Run excluded if \ldots \\ \hline
    \raggedright\arraybackslash Completion & \raggedright\arraybackslash fewer than $5\times10^5$ steps (1~ns) were completed \\
    \raggedright\arraybackslash Errors & \raggedright\arraybackslash LAMMPS reported an error, lost atoms, or produced non-finite thermodynamic quantities \\
    \raggedright\arraybackslash Settings & \raggedright\arraybackslash the target temperature, pressure, time step, model file, or velocity seed differed from the intended run, or between \texttt{in.npt} and the log \\
    \raggedright\arraybackslash Independence & \raggedright\arraybackslash a velocity seed was reused within one (initial phase, $T$) set \\
    \raggedright\arraybackslash Thermostat & \raggedright\arraybackslash the mean temperature after the first 100~ps deviated from the target by more than 2\% \\
    \raggedright\arraybackslash Output & \raggedright\arraybackslash fewer dump frames were written than expected from the thermo output \\
  \end{tabular}
  \end{ruledtabular}
\end{table}

\begin{table}[!htbp]
  \footnotesize
  \caption{Screening outcome of the analyzed sets:
  valid seeds / seeds run.}
  \label{S-tab:qc}
  \begin{ruledtabular}
  \begin{tabular}{ll}
    Start & valid seeds at $T$ (K) \\
    \hline
    $P2_1/c$ & 5/5 at each of 300, 600, 900, 1000, 1100, 1200, 1500, 1800, 2000, 2100, 2200, 2300, 2400 \\
    $P4_2/nmc$ & 5/5 at each of 1000, 1100, 1200, 1500, 1800, 2000, 2200, 2400; 4/5 at 2300$^a$ \\
  \end{tabular}
  \end{ruledtabular}
\end{table}

$^a$Seed 3 failed at launch on a scheduler error and was not repeated.

All 109 completed trajectories pass every check (Table~\ref{S-tab:qc}); one
(\monoclinic{}, 300~K, seed 1) carries a warning for a slightly
unsteady volume and is kept.
Table~\ref{S-tab:sg} lists the space groups of time-averaged
structures of representative runs, which support the state
assignments of the main text where thermal displacements average out.

\begin{table}[!htbp]
  \footnotesize
  \caption{Space groups of structures averaged over the final 100~ps
  (50 frames) of selected runs, from spglib at 0.2 and 0.3~\AA{}; at
  0.05--0.1~\AA{} all are $P1$ because of residual thermal displacement.
  Cell: conventional cell from standardization at 0.3~\AA{}.
  $^a$Monoclinic by coordination (6.85) and cell angle
  ($\beta = 99.1^\circ$); the triclinic assignment reflects a
  non-standard cell of the averaged supercell.
  At 2200~K the averaged monoclinic-started structure is triclinic at these
  tolerances; its monoclinic assignment rests on coordination (6.51) and
  cell angle ($\beta = 97.5^\circ$).}
  \label{S-tab:sg}
  \begin{ruledtabular}
  \begin{tabular}{lccl}
    Run & SG (0.2 / 0.3~\AA) & $V$ (\AA$^3$/atom) & Conventional cell (\AA, deg) \\
    \hline
    $P2_1/c$, 300~K & $P2_1/c$ / $P2_1/c$ & 11.74 & $5.15\times5.20\times5.33$, $\beta=99.7$ \\
    $P2_1/c$, 2200~K & $P1$ / $P\bar{1}$ & 12.45 & (supercell only) \\
    $P4_2/nmc$, 1200~K & $P2_1/c$ / $P2_1/c$ & 12.02 & $5.19\times5.22\times5.39$, $\beta=99.3$ \\
    $P4_2/nmc$, 1500~K (s1) & $Pbcn$ / $Pbcn$ & 12.70 & $4.98\times5.79\times5.29$ \\
    $P4_2/nmc$, 1500~K (s3)$^a$ & $P\bar{1}$ / $P\bar{1}$ & 12.16 & $5.26\times5.29\times5.37$, $77.8$--$88.4$ \\
    $P4_2/nmc$, 2000~K & $Pbcn$ / $Pbcn$ & 12.79 & $5.02\times5.77\times5.29$ \\
  \end{tabular}
  \end{ruledtabular}
\end{table}

\section{Per-seed MD statistics}
\label{S-si:seeds}

\begin{figure}[!htbp]
  \centering
  \includegraphics[width=0.8\textwidth]{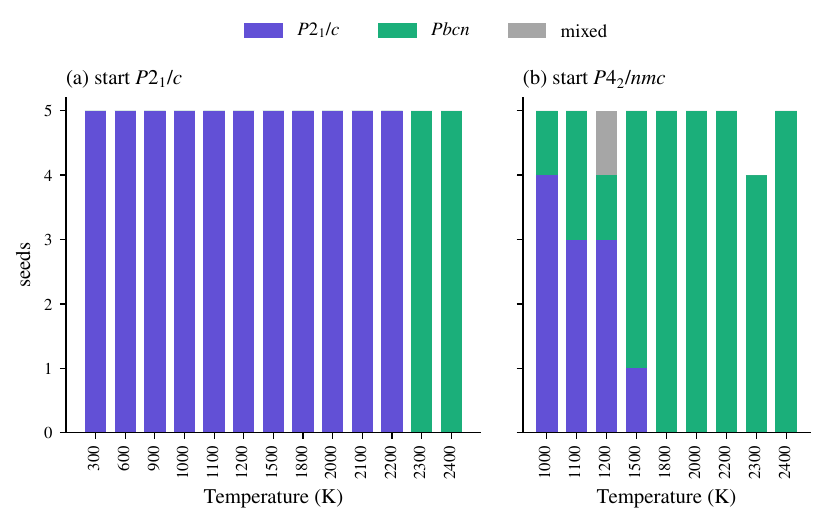}
  \caption{\figtitle{End state of every seed.}
    End state reached by each of the five seeds at each
  temperature, for runs started in (a)~\monoclinic{} and (b)~\pnmc{}
  (Table~\ref{tab:md} of the main text; at 2300~K four \pnmc{} seeds).
  Each bar represents five independent 1-ns trajectories; the bars
  report observed outcomes of this protocol, not equilibrium phase
  fractions.}
  \label{S-fig:outcomes}
\end{figure}

\begin{figure}[!htbp]
  \centering
  \includegraphics[width=\textwidth]{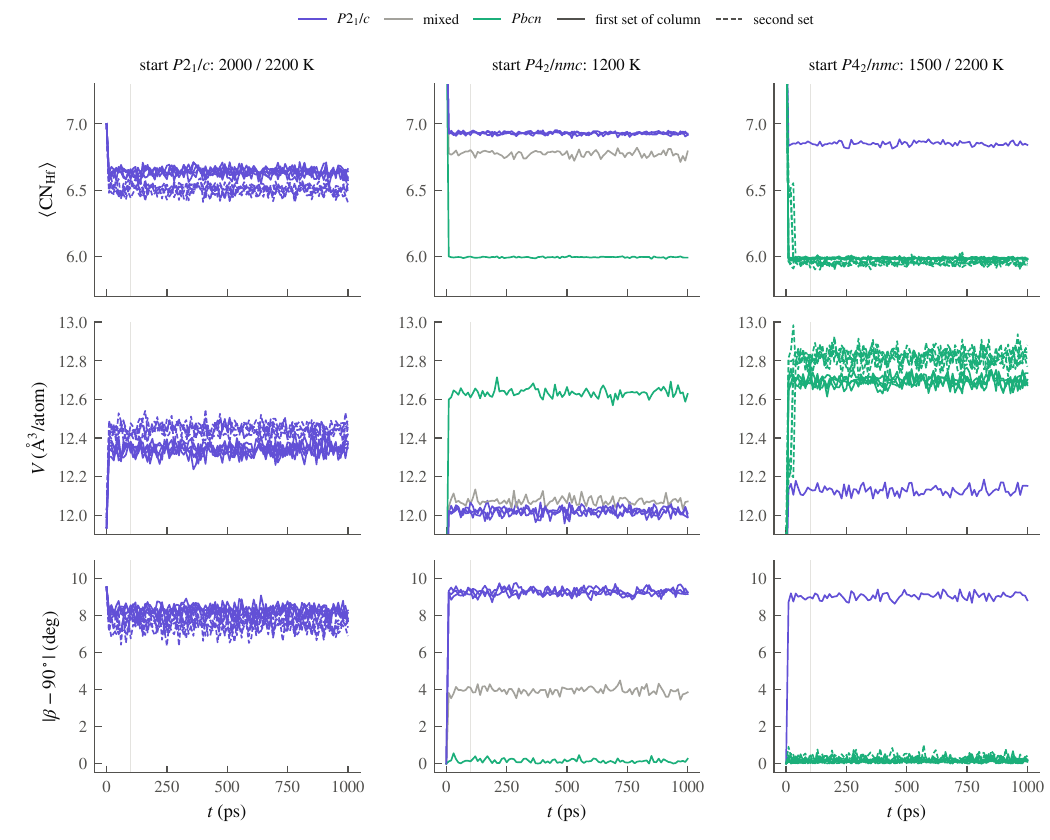}
  \caption{\figtitle{Per-seed trajectories.}
    Per-seed time series over the full 1~ns: Hf coordination
  (top), volume per atom (middle), and deviation of the cell angle
  $\beta$ from $90^\circ$ (bottom), one line per seed, colored by the
  state it reaches. Within a column the first set is drawn solid and
  the second dashed; the gray line at 100~ps marks the end of the
  discarded transient. Monoclinic runs (left) fluctuate about a steady
  state with no transition; \pnmc{}-initialized runs leave the
  tetragonal basin within the first 50~ps and then stay in the state
  they reach, \monoclinic{} ($|\beta-90^\circ| \approx 9^\circ$),
  $Pbcn$ (orthogonal cell), or, for one seed at 1200~K, a mixed state
  with an intermediate cell angle.}
  \label{S-fig:seeds}
\end{figure}

The averages and bands of Sec.~\ref{sec:phase} combine five independent
seeds per (initial phase, $T$) set.
Figure~\ref{S-fig:outcomes} gives the end state of every seed, and
Fig.~\ref{S-fig:seeds} resolves them into the individual trajectories,
showing the Hf coordination, the volume per atom, and the cell angle of
every seed over the full 1~ns.
Two features support the conclusions of the main text.
First, no \monoclinic{}-initialized run shown leaves its starting basin
(the runs at 2300 and 2400~K, which transform to $Pbcn$, are not
shown): the three descriptors fluctuate about steady values at every
temperature.
Second, the \pnmc{}-initialized runs shown transform within the first
50~ps, inside the discarded 100-ps transient, and then remain in the
state they reach (at 2400~K two seeds first spend 330 and 840~ps in a
nearly tetragonal intermediate), so the averages over the final 300~ps describe that final
state rather than the transformation itself.

\begin{figure}[!htbp]
  \centering
  \includegraphics[width=\textwidth]{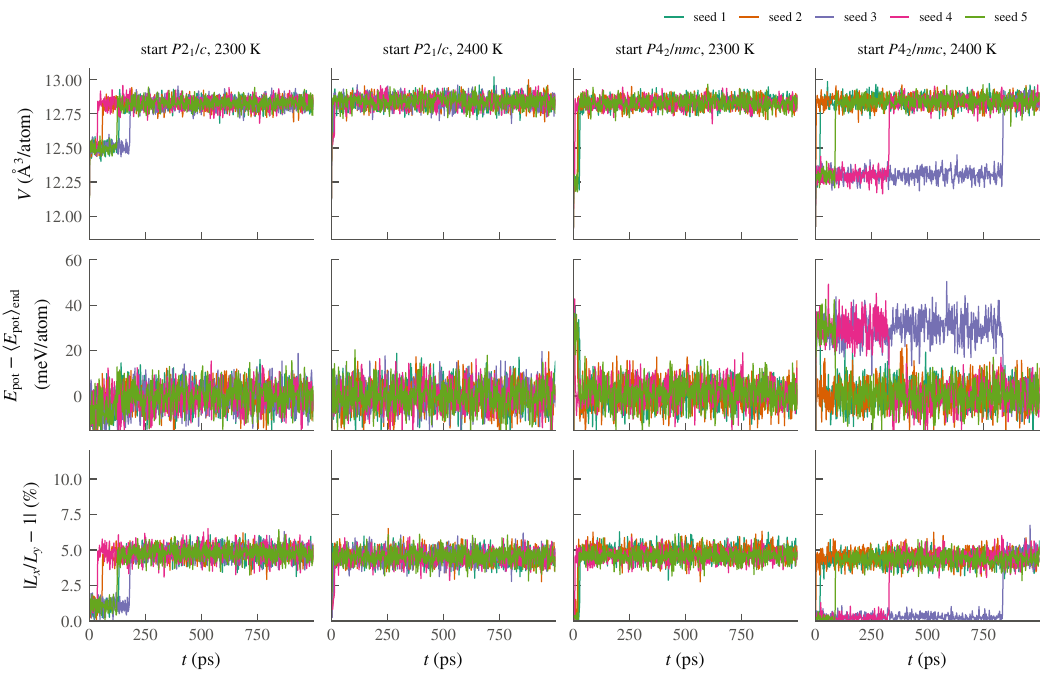}
  \caption{\figtitle{Runs at 2300 and 2400~K.}
    Volume per atom (top), potential energy relative to its mean
  over the last 100~ps (middle), and in-plane cell anisotropy
  $|L_x/L_y-1|$ (bottom) of the 2592-atom runs at 2300 and 2400~K,
  one line per seed, from 2-ps thermodynamic output.}
  \label{S-fig:highT}
\end{figure}

Figure~\ref{S-fig:highT} follows the volume, potential energy, and
cell anisotropy of every 2592-atom run at 2300 and 2400~K.
At 2300~K the \monoclinic{}-initialized cells keep the monoclinic volume
(12.50~\AA$^3$/atom) for 38--184~ps and then jump within a few ps to the
$Pbcn$ value (12.82--12.84~\AA$^3$/atom); at 2400~K the jump occurs
within the first 16~ps.
The \pnmc{}-initialized cells reach the same state within 30~ps at
2300~K.
At 2400~K two of them (seeds 3 and 4) first settle in an intermediate
with $L_x \approx L_y$, a volume of 12.30~\AA$^3$/atom, and a potential
energy about 29~\meVatom{} above the final state, which they leave
abruptly after 838 and 330~ps.

\section{Free-energy calculations: details}
\label{S-si:fe}

\begin{figure}[!htbp]
  \centering
  \includegraphics[width=0.9\textwidth]{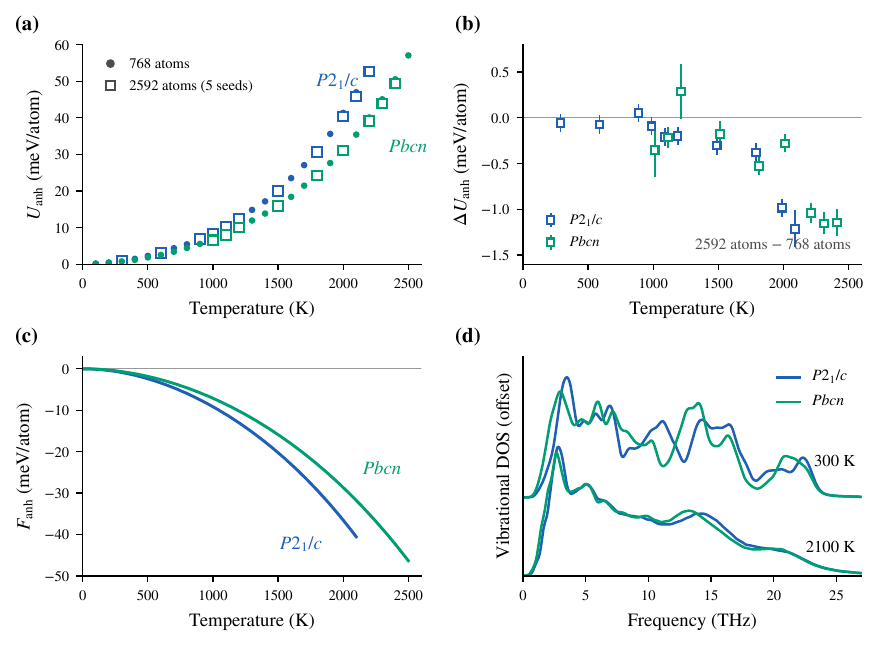}
  \caption{\figtitle{Ingredients of the free energies.}
    (a)~Anharmonic energy $U_{\rm anh}$ [Eq.~(\ref{eq:Uanh})] of
  \monoclinic{} (blue) and $Pbcn$ (green) from the 768-atom grid (filled,
  1~ns per point) and the 2592-atom production runs (open, seed means
  over the seeds that end in each phase).
  (b)~Difference between the two cell sizes, $U_{\rm anh}(2592)-U_{\rm anh}(768)$,
  with the seed standard error.
  (c)~Anharmonic free energy $F_{\rm anh}$ [Eq.~(\ref{eq:Fanh}), $K=4$],
  drawn over the range in which each phase stays in its basin.
  (d)~Vibrational density of states from the MD velocities of the
  768-atom runs at 300~K (upper curves, offset) and 2100~K (lower).}
  \label{S-fig:fe_details}
\end{figure}

The free energies of Sec.~\ref{sec:phase} [Fig.~\ref{fig:expt}(d)] combine
three ingredients, each shown in Fig.~\ref{S-fig:fe_details}.

\emph{Static and harmonic terms.}
$E_0$ and the phonons of Eq.~(\ref{eq:Fh}) were computed for the
\mace{}-relaxed 0~K cells of \monoclinic{} (triclinic relaxation),
$Pbcn$ (orthorhombic), and \pnmc{} (tetragonal), each replicated
$4\times4\times4$ (768 atoms).
$E_0$ is $-10.1916$, $-10.1682$, and $-10.1346$~eV/atom and the volume
11.65, 12.42, and 11.14~\AA$^3$/atom, respectively.
\monoclinic{} and $Pbcn$ have no imaginary modes; for \pnmc{} the
$4\times4\times4$ supercell is likewise free of them.
Force constants were obtained by finite displacements (0.01~\AA) in
the 768-atom supercells, and the classical harmonic free energy of
Eq.~(\ref{eq:Fh}) was evaluated on a $\Gamma$-centered
$20\times20\times20$ $\mathbf{q}$-point mesh of the primitive cell.
The three acoustic modes at $\Gamma$ (and any mode below 0.05~THz),
for which $\ln(h\nu/k_{\rm B}T)$ diverges, were omitted; their weight
is $3/(N_{\mathbf q}\,3n)$ of the sum and changes $F_{\rm h}$ by less
than $10^{-3}$~\meVatom{}.
Because the same mesh and the same exclusion are used for both phases,
residual errors cancel in $G_{Pbcn}-G_{P2_1/c}$.

\emph{Anharmonic energy.}
The 768-atom NPT grid used the same model and fully flexible barostat
as the production runs (\pnmc{} in a cell constrained to $a=b$ and
orthogonal axes; cubic in an isotropic cell).
After 100~ps of equilibration each point was sampled for 200~ps and
then restarted from its final state and sampled for a further 800~ps
after a 10-ps settle, giving 1~ns per point; the 200- and 800-ps
segments give the same $U_{\rm anh}$ to within 0.4~\meVatom{}, and
$T_c$ from the 200-ps data alone is 2160~K.
Half-run drifts of $\langle E_{\rm pot}\rangle$ are below
0.9~\meVatom{} at every point.
Points at which a phase leaves its basin were excluded: \monoclinic{}
above 2100~K and $Pbcn$ above 2500~K transform, and the $Pbcn$ run at
2100~K transforms to \monoclinic{} after 720~ps (used up to 715~ps).
The \pnmc{} cells leave the tetragonal arrangement by 200~K even
with the cell constrained, so no anharmonic free energy can be
assigned to that phase.
Figure~\ref{S-fig:fe_details}(a) compares $U_{\rm anh}$ from the 768-atom
grid with the seed means of the 2592-atom production runs, and
Fig.~\ref{S-fig:fe_details}(b) shows their difference; the two
agree within about 0.5~\meVatom{} up to 1800~K and differ by about
$-1$~\meVatom{} above 2000~K for both phases.
The resulting $F_{\rm anh}$ [Eq.~(\ref{eq:Fanh}),
Fig.~\ref{S-fig:fe_details}(c)] is more negative for \monoclinic{},
which is what raises $T_c$ from the harmonic 1576~K to about 2200~K.

\emph{Vibrational DOS.}
The densities of states of Fig.~\ref{S-fig:fe_details}(d) are mass-weighted
power spectra of the atomic velocities, recorded every 10~fs in eight
20-ps windows per temperature (Hann window, frequency resolution
0.05~THz), averaged over windows and normalized to three modes per
atom. The analysis was checked on a synthetic two-frequency system,
for which it reproduces the input frequencies and the analytic
harmonic free energy to 0.01~\meVatom{}.
On heating, the spectra of both phases soften and broaden, and the
mid-frequency band of $Pbcn$ lies below that of \monoclinic{}
(mean frequencies 10.2 and 10.7~THz at 1000~K).

\begin{table}[!htbp]
  \footnotesize
  \caption{Transition temperature $T_c$ for $P2_1/c\to Pbcn$ from
  each route (TI: median and 16th--84th percentiles over fit orders
  $K=3$--5 and coefficient uncertainty; central values for
  $K=3$, 4, 5 in parentheses).}
  \label{S-tab:tc}
  \begin{ruledtabular}
  \begin{tabular}{ll}
    Route & $T_c$ (K) \\
    \hline
    Harmonic, 0~K phonons & 1576 \\
    MD-DOS, Eq.~(\ref{eq:Gdos}) & 1450 \\
    TI, 768 atoms, 200~ps per point & 2160 (2050--2290) \\
    TI, 768 atoms, 1~ns per point & 2200 (2070--2340); (2149, 2344, 2214) \\
    TI, 2592 atoms (+768-atom $Pbcn$ below 1000~K) & 2070 (1910--2260) \\
    Direct MD, 768 atoms & 2100--2200 \\
    Direct MD, 2592 atoms (5 seeds) & 2200--2300 \\
    Experiment, $m\to t$~\cite{Wang1992} & 1973 \\
  \end{tabular}
  \end{ruledtabular}
\end{table}

\begin{figure}[!htbp]
  \centering
  \includegraphics[width=0.85\textwidth]{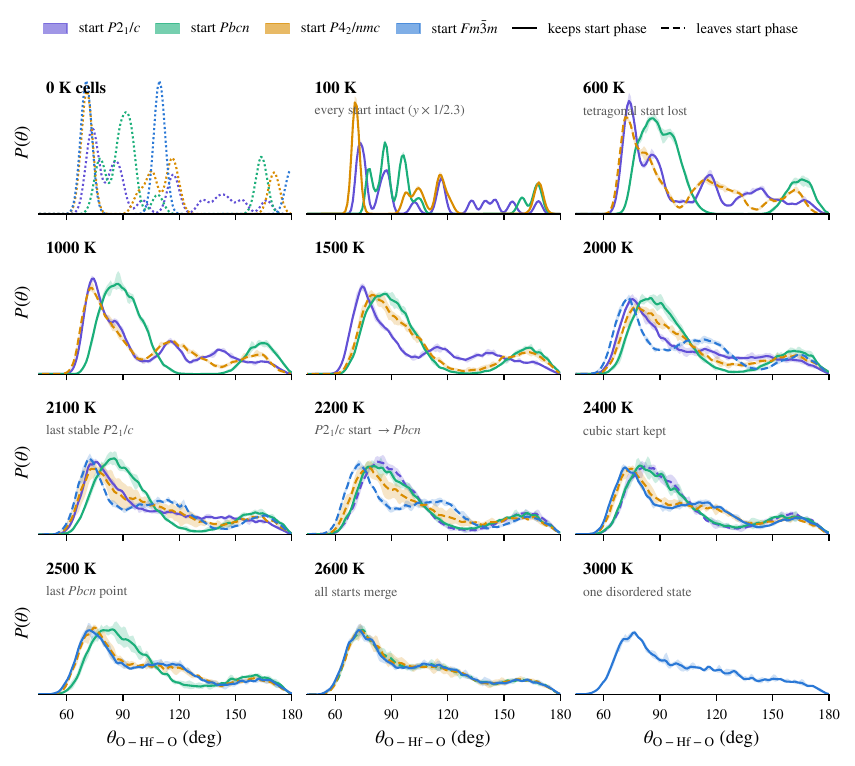}
  \caption{\figtitle{Phase retention across the free-energy grid.}
    O--Hf--O bond-angle distribution $P(\theta)$ of the 768-atom
  free-energy runs at selected temperatures, all four starting cells
  superimposed (line, mean over the stored production frames; band,
  frame-to-frame range). Solid: the run keeps its starting structure;
  dashed: it leaves it. First panel: ideal 0~K cells (Gaussian
  broadening $3^\circ$). At 100~K the curves are scaled by 1/2.3.}
  \label{S-fig:fe_grid_adf}
\end{figure}

\emph{Bond-angle distributions of the grid.}
Figure~\ref{S-fig:fe_grid_adf} shows $P(\theta)$ of the same runs at
selected temperatures, with all four starting cells superimposed.
At 100~K every start keeps its structure; by 600~K the
\pnmc{}-initialized cell has lost the tetragonal distribution; up to
2100~K the \monoclinic{} and $Pbcn$ runs keep their distinct
distributions, and at 2200~K the \monoclinic{} run transforms to
$Pbcn$.
From 2600~K all four starts give the same distribution, and at 3000~K
the only run is disordered.
These are the basin assignments used to select the points entering
Eqs.~(\ref{eq:Uanh}) and~(\ref{eq:Fanh}).

\begin{figure}[!htbp]
  \centering
  \includegraphics[width=0.55\textwidth]{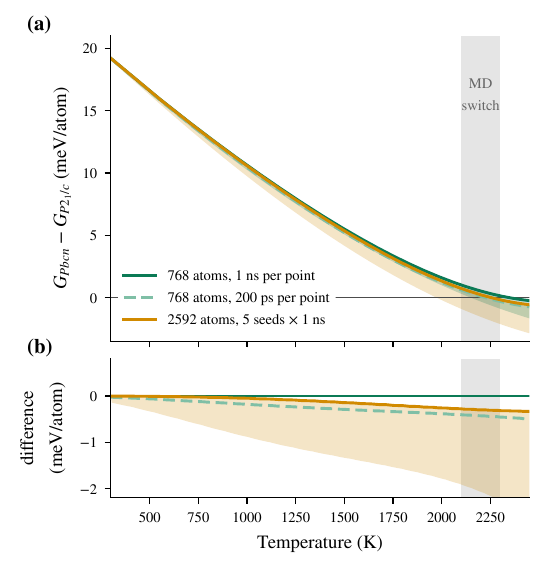}
  \caption{\figtitle{Size and run-length checks of $G_{Pbcn}-G_{P2_1/c}$.}
    $G_{Pbcn}-G_{P2_1/c}$ from thermodynamic integration with
  the 768-atom grid (1~ns and 200~ps per point) and the 2592-atom
  production runs ($Pbcn$ below 1000~K from the 768-atom grid); bands
  span the fit orders $K=3$--5. (a)~The three estimates; (b)~each
  minus the 768-atom, 1-ns curve. The gray band marks the temperatures
  between which the direct MD switches phase.}
  \label{S-fig:dG_sizes}
\end{figure}

\emph{Cell-size and sampling convergence.}
Figure~\ref{S-fig:dG_sizes} compares $G_{Pbcn}-G_{P2_1/c}$ from the
768-atom grid with 1~ns and 200~ps per point and from the 2592-atom
production runs (Table~\ref{S-tab:tc}).
The three curves agree to within 1~\meVatom{} over the whole range; the
median crossings over the fit orders and coefficient uncertainty
(Table~\ref{S-tab:tc}) are 2200, 2160, and 2070~K, respectively, all
within or just below the window in which the direct MD switches between
the two phases. The curves drawn are single fits and can cross zero
somewhat later than these medians.

\section{Raman modes, thermal expansion, and heat capacity}
\label{S-si:thermal}

\begin{figure}[!htbp]
  \centering
  \includegraphics[width=0.55\textwidth]{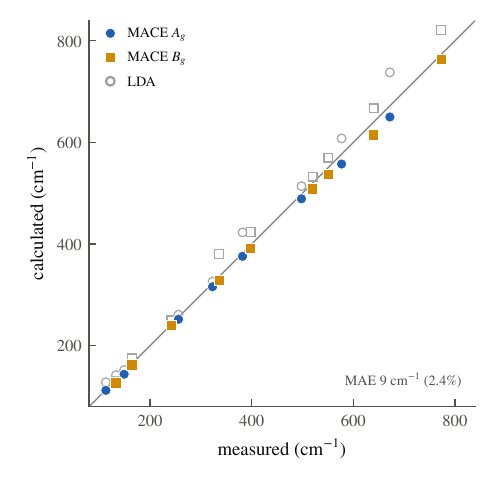}
  \caption{\figtitle{Raman frequencies of \monoclinic{}.}
    Raman-active $\Gamma$-point frequencies of \monoclinic{} from
    the 0~K \mace{} phonons ($A_g$ circles, $B_g$ squares) against the
    measured frequencies~\cite{Arashi1992,Jayaraman1993}; open gray
    symbols, LDA~\cite{Zhao2002}; the line is parity. The values are
    listed in Table~\ref{tab:raman} of the main text.}
  \label{S-fig:raman}
\end{figure}

\emph{Raman and infrared modes.}
The $\Gamma$-point modes of \monoclinic{} were obtained from the \mace{}
force constants of the 0~K cell (the same as for the harmonic free
energy) and classified by irreducible representation with
\textsc{phonopy}~\cite{Togo2015}.
The 33 optical modes split into $9A_g + 9B_g$ (Raman) and
$8A_u + 7B_u$ (infrared).
Table~\ref{tab:raman} of the main text compares the Raman frequencies with
experiment, matching modes of each symmetry in order of frequency.
The mean absolute deviation is 9.1~cm$^{-1}$ (2.4\%), every mode is
calculated low (mean $-9.1$~cm$^{-1}$), and the largest deviation is
25~cm$^{-1}$ ($B_g$, 640~cm$^{-1}$); LDA overestimates the same modes
by 21~cm$^{-1}$ on average~\cite{Zhao2002} (Fig.~\ref{S-fig:raman}).
The infrared-active transverse-optical frequencies are, for $A_u$,
128, 179, 254, 336, 402, 499, 588, 645~cm$^{-1}$, and for $B_u$, 227, 245, 315, 327, 376, 501, 724~cm$^{-1}$; the
longitudinal-optical modes require Born effective charges, which the
model does not provide.

\emph{Other phases.}
The same analysis gives the Raman-active modes of the other
phases, for which bulk measurements on pure \hfo{} are not available.
\pnmc{} ($A_{1g} + 2B_{1g} + 3E_g$): 97 ($E_g$), 221 ($B_{1g}$),
301 ($A_{1g}$), 440 ($E_g$), 591 ($B_{1g}$), and 663 ($E_g$)~cm$^{-1}$;
PBEsol gives 276~cm$^{-1}$ for the intense $A_{1g}$ mode and
677~cm$^{-1}$ for the highest $E_g$ mode~\cite{Fan2022}.
Cubic $Fm\bar{3}m$ has a single Raman mode ($T_{2g}$) at 581~cm$^{-1}$.
$Pbcn$ ($4A_g + 5B_{1g} + 4B_{2g} + 5B_{3g}$): $A_g$ 104, 261, 434,
571; $B_{1g}$ 123, 157, 300, 446, 593; $B_{2g}$ 213, 377, 498, 782;
$B_{3g}$ 104, 179, 281, 430, 615~cm$^{-1}$.
The Raman spectrum of the polar \pcatwo{} phase has been measured on
Y-doped single crystals~\cite{Fan2022}; its \mace{} force constants
were not part of this analysis.

\emph{Lattice parameters.}
The lattice parameters of \monoclinic{} were taken from the 2592-atom
production runs started in \monoclinic{} (five seeds per temperature,
300--2200~K), averaged over the last 500~ps of each run from the 2-ps
cell output; the supercell is $6\times6\times6$ conventional cells,
so $a=|\mathbf{A}|/6$, $b=|\mathbf{B}|/6$, $c=|\mathbf{C}|/6$, and
$\beta$ is the angle between $\mathbf{A}$ and $\mathbf{C}$.
They are compared in Fig.~\ref{fig:expt}(a,b) of the main text with the high-temperature
X-ray diffraction data of Stacy (25--1715~$^\circ$C)~\cite{Stacy1971}.
At 300~K the model gives $a$, $b$, $c$ = 5.153, 5.199, 5.333~\AA{} and
$\beta = 99.71^\circ$, against 5.113, 5.172, 5.287~\AA{} and
$99.22^\circ$ measured at room temperature; the volume is 2.0\% larger,
the usual PBE overestimate.
The model reproduces the strongly anisotropic expansion of the
monoclinic cell: $c$ expands most and $a$ next, $b$ hardly changes and
contracts slightly above 1800~K, and $\beta$ decreases with
temperature.
Relative to room temperature, the model gives $\Delta V/V = 2.5\%$ at
1210~K and 5.2\% at 1988~K, against 1.6\% and 4.4\% measured, and
$\Delta\beta = -0.44^\circ$ and $-1.48^\circ$ against $-0.30^\circ$ and
$-1.10^\circ$.
The mean volumetric expansion coefficient from room temperature to
1988~K is thus $3.0\times10^{-5}$~K$^{-1}$, against
$2.6\times10^{-5}$~K$^{-1}$ measured.
Part of the excess at low temperature is the classical treatment of the
nuclei, which overestimates the population of the lattice modes below
the Debye temperature; the rest reflects the softer PBE lattice.
The volume of $Pbcn$ grows more slowly, by $1.3\times10^{-5}$~K$^{-1}$
between 1500 and 2300~K.
The full expansion tensors of both monoclinic and tetragonal hafnia
have been measured by Haggerty \textit{et al.}~\cite{Haggerty2014}.

\emph{Heat capacity.}
The enthalpy per atom of the classical MD is
$E_0 + 3k_BT + U_{\rm anh}(T)$, so
$C_p^{\rm cl} = 3k_B + dU_{\rm anh}/dT$ with $U_{\rm anh}$ from
Eq.~(\ref{eq:Uanh}).
The quantum-corrected heat capacity replaces $3k_B$ by the harmonic
heat capacity of the 0~K \mace{} phonons,
$C_p \approx C_V^{\rm h,q}(T) + dU_{\rm anh}/dT$.
The derivative of the enthalpy of the 2592-atom runs agrees with
$C_p^{\rm cl}$ within 1~J~mol$^{-1}$~K$^{-1}$ above 500~K.
For \monoclinic{} the quantum-corrected $C_p$ is 58.5, 77.6, 82.8, and
90.2~J~mol$^{-1}$~K$^{-1}$ at 300, 1000, 1500, and 2000~K; the
anharmonic term raises it above the Dulong--Petit value $9R$ from
about 800~K, by 16~J~mol$^{-1}$~K$^{-1}$ at 2000~K.
$Pbcn$ has a smaller anharmonic contribution (85.6~J~mol$^{-1}$~K$^{-1}$
at 2000~K), consistent with its smaller $U_{\rm anh}$.
The harmonic \mace{} phonons give $S(298.15~{\rm K}) = 57.0$~J~mol$^{-1}$~K$^{-1}$
and $H(298.15~{\rm K})-H(0) = 9.40$~kJ~mol$^{-1}$ for \monoclinic{},
against $56.15\pm0.57$~J~mol$^{-1}$~K$^{-1}$ and $9.34\pm0.09$~kJ~mol$^{-1}$
from low-temperature calorimetry~\cite{Zhou2011}.

\section{Transferability test: GAPs trained on other data}
\label{S-si:gap}

Two GAPs for \hfo{} were evaluated (Sec.~\ref{subsec:baselines} and
Table~\ref{tab:gap} of the main text).
GAP$_{\rm a/l}$ is the active-learned model of Ref.~\cite{Sivaraman2020}
(label \texttt{GAP\_2019\_7\_30}, from the \texttt{argonne-lcf/active-learning-md}
repository), trained on amorphous and liquid configurations only.
GAP$_{\rm mp}$ is the multi-phase model of Ref.~\cite{Sivaraman2021}
(label \texttt{GAP\_2020\_2\_11}, from the Figshare dataset
``Multiphase GAP Model and Training Dataset for Hafnium dioxide'' and
the NIST Interatomic Potentials Repository), whose 2053 training
configurations comprise 626 amorphous or liquid and 1427 crystalline
(monoclinic, tetragonal, cubic) cells.
Both were run with \textsc{quippy} on exactly the structures and
protocols described below; the figures in this section show
GAP$_{\rm a/l}$, and the GAP$_{\rm mp}$ results are summarized in
Table~\ref{tab:gap} and the main text.

\emph{Quantities in Table~\ref{tab:gap} of the main text.}
$\Delta E$ is the energy relative to \monoclinic{} at the DFT geometry
(\meVatom{}).
Under ``Relaxed'' the table gives the space group reached by
GAP$_{\rm a/l}$ and the volume (\AA$^3$/atom) after unconstrained
relaxation from the DFT structure, $V$ for GAP$_{\rm a/l}$ and
$V_{\rm mp}$ for GAP$_{\rm mp}$; under GAP$_{\rm mp}$ every structure
keeps the space group of the relaxed DFT structure (DFT volumes in
Table~\ref{tab:polymorphs} of the main text).
$\lambda_{\min}$ is the smallest eigenvalue of the relaxed-ion elastic
tensor (GPa) at the DFT cell, negative where the tensor is not
positive definite.
The summary rows give
(i)~the mean absolute error (MAE) of $\Delta E$ over the twelve
non-reference structures, with the maximum in parentheses;
(ii)~the Spearman rank correlation with DFT and the number of reversed
pairs among the 78 pairwise energy orderings;
(iii)~the MAE of the independent elastic constants $C_{ij}$ (GPa) of the
15 polymorphs with DFT tensors; and
(iv)~the path MAE,
\begin{equation}
  \mathrm{MAE}_{\rm path} = \frac{1}{46}\sum_{i=1}^{46}
  \left|\Delta E_i^{\rm model}-\Delta E_i^{\rm DFT}\right|,
  \label{eq:pathmae}
\end{equation}
where $\Delta E_i$ is the energy of structure $i$ relative to the
\monoclinic{} end point, over the 46 structures (4 end points and 42
intermediate images) of the six transformation paths of
Sec.~\ref{sec:competing}, all evaluated at identical structures.

GAP$_{\rm a/l}$ was trained with PBE on active-learned melt--quench
configurations of amorphous and liquid \hfo{}.
On 60 frames of the authors' own amorphous AIMD trajectory at 300~K,
this GAP reproduces the PBE energies to 1.0~\meVatom{} and the forces
to 0.17~eV\,\AA$^{-1}$ (mean absolute errors), consistent with the
2.6~\meVatom{} and 0.28~eV\,\AA$^{-1}$ reported in
Ref.~\cite{Sivaraman2020}; these frames may overlap its training set,
so the check confirms the setup rather than the accuracy.
The constant energy offset between its PBE settings and ours does not
enter, since all energies are taken relative to \monoclinic{}.

\begin{figure*}[tbp]
  \centering
  \includegraphics[width=0.92\textwidth]{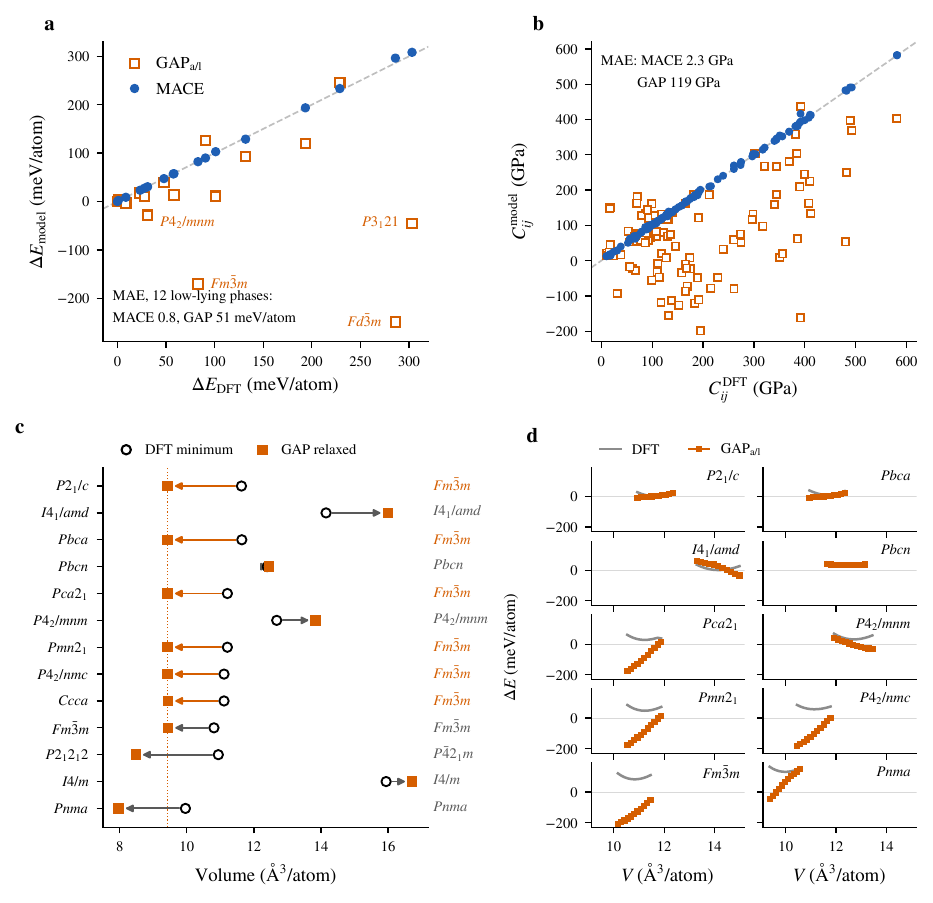}
  \caption{%
    \figtitle{GAP$_{\rm a/l}$ on the crystalline polymorph library.}
    GAP of Ref.~\cite{Sivaraman2020} (GAP$_{\rm a/l}$, orange squares),
    trained on amorphous and liquid \hfo{}, and \mace{} (blue circles)
    against DFT (PBE) for the crystalline polymorph library; dashed lines
    are parity.
    (a)~Energy relative to \monoclinic{} at the DFT geometry, all 17
    structures; the largest GAP outliers are labeled.
    (b)~Relaxed-ion elastic constants ($C_{11}$--$C_{66}$, $C_{12}$,
    $C_{13}$, $C_{23}$) of the 15 polymorphs with DFT tensors, at the
    DFT cells.
    (c)~Structures within 150~\meVatom{} of the ground state: volume of
    the DFT minimum (open circles) and of the structure reached by
    unconstrained GAP relaxation from it (filled squares), with the space
    group reached at the right. Seven of the thirteen (orange arrows)
    relax to the same compact fluorite cell (dotted line,
    9.43~\AA$^3$/atom).
    (d)~Equations of state of the ten phases of Fig.~\ref{fig:eos}, one
    panel per phase: GAP (squares, fixed-volume relaxations with the
    space group held) and DFT (gray), each relative to its own
    \monoclinic{} at the DFT equilibrium volume; only $Pbcn$ has a GAP
    minimum within the scanned range.
  }
  \label{S-fig:gap}
\end{figure*}

\begin{figure*}[tbp]
  \centering
  \includegraphics[width=\textwidth]{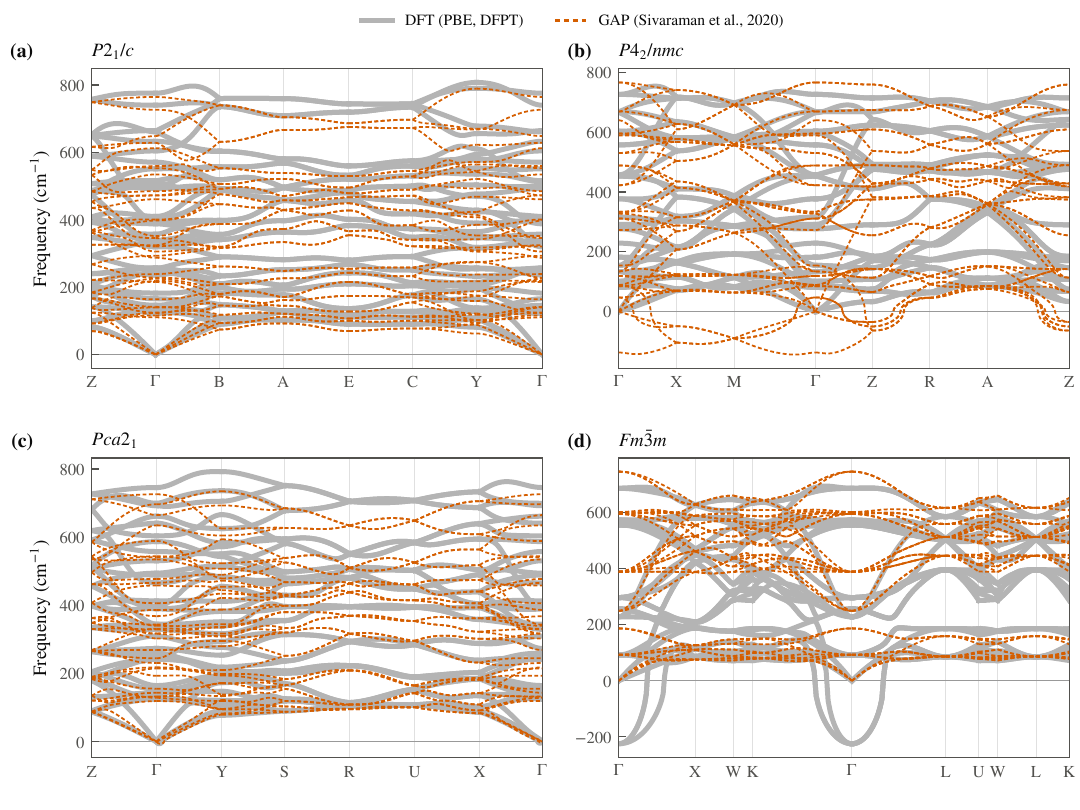}
  \caption{%
    \figtitle{GAP$_{\rm a/l}$ phonon dispersions.}
    Phonon dispersions of (a)~\monoclinic{}, (b)~\pnmc{}, (c)~\pcatwo{},
    and (d)~$Fm\bar{3}m$ from DFT (PBE, density-functional perturbation
    theory; thick gray) and the GAP of Ref.~\cite{Sivaraman2020},
    trained on amorphous and liquid \hfo{} (dashed orange), on the same
    $2\times2\times2$ supercells and $q$-paths as Fig.~\ref{fig:phonon}.
    GAP force constants are from 0.01-\AA{} finite displacements at the
    DFT geometry, and the frequencies are evaluated at the DFT
    $q$-points. GAP gives \pnmc{} imaginary branches (down to
    $-144$~cm$^{-1}$) and $Fm\bar{3}m$ none, the reverse of DFT.
  }
  \label{S-fig:gapph}
\end{figure*}

Energies were evaluated at the DFT-relaxed geometries of the polymorph
library (Table~\ref{tab:polymorphs}); each structure was then relaxed
with GAP (positions and cell, FIRE, $f_{\max}=0.01$~eV\,\AA$^{-1}$),
once with its starting space group held and once without constraint,
with the same result in every case.
Relaxed-ion elastic tensors were computed at the DFT cells by the
protocol of Sec.~\ref{sec:mechanical} ($\pm1\%$ Voigt strains, ions
relaxed at fixed cell).
At these geometries GAP is not at a stationary point (residual forces
0.3--1.4~eV\,\AA$^{-1}$, and a hydrostatic stress of 20~GPa in the
$Fm\bar{3}m$ cell), so its elastic constants describe a prestressed
state; we report them because the phases do not survive GAP
relaxation.
Equations of state were obtained by relaxing positions and cell shape
with GAP at each of the 110 fixed volumes of the DFT scans of
Fig.~\ref{fig:eos}, holding the starting space group as in the DFT and
\mace{} scans.
Phonons were computed on the same 96-atom supercells as the DFT
(DFPT) phonons, by 0.01-\AA{} finite displacements at the DFT geometry
with the residual forces of the undisplaced supercell subtracted.
Figures~\ref{S-fig:gap} and \ref{S-fig:gapph} and Table~\ref{tab:gap} summarize the results.

\section{Extended discussion}
\label{S-si:discussion}

This section expands Sec.~\ref{sec:discussion} of the main text.

\emph{Earlier models.}
Experimentally, \hfo{} transforms from monoclinic to tetragonal near
2000~K~\cite{Wang1992,Haggerty2014} with a volume contraction of a few
percent~\cite{Stacy1971} and a latent heat of
8.4~kJ~mol$^{-1}$~\cite{Luo2009}, becomes cubic near 2800~K, and melts
near 3070~K~\cite{Hong2018}.
MLIPs trained on PBE reproduce parts of this sequence but not
consistently (Table~\ref{S-tab:mlip_compare}): effective-harmonic free
energies recover the tetragonal transition only with a 4~GPa correction
of the PBE volume~\cite{Bichelmaier2023}; other PBE models report
$Pbcn$~\cite{HettiKankanamalage2026,Fan2025} or $I4_1/amd$~\cite{Tang2026}
instead; and a PBE model whose training set omits the six-fold phases
recovers the experimental sequence~\cite{Sema2026}, as does a model
retrained on r$^2$SCAN~\cite{Bichelmaier2024}.
Because these studies differ in settings, training data, and protocol,
they cannot separate the role of the functional from that of the fit;
the present work does so by first establishing fidelity to PBE across
the competing structures and then determining the selected phase.

\begin{table*}[tbp]
  \caption{%
    Machine-learning interatomic potentials for \hfo{} that address phase
    behavior: architecture, reference functional, training data, energy error, the properties
    compared with DFT, and the finite-temperature behavior reported.
    $E$ MAE: mean absolute error on held-out (or test) energies in
    \meVatom{}, as reported in each work.
    MEP: minimum-energy path; EHP: effective harmonic potential;
    ---: not reported in a form comparable to the other entries.
  }
  \label{S-tab:mlip_compare}
  \footnotesize
  \begin{ruledtabular}
  \begin{tabular}{p{2.3cm}
                  p{1.1cm}
                  p{3.1cm}
                  p{1.3cm}
                  p{4.3cm}
                  p{4.6cm}}
    \raggedright\arraybackslash Model & \raggedright\arraybackslash Ref. & \raggedright\arraybackslash Training data & \raggedright\arraybackslash $E$ MAE & \raggedright\arraybackslash Compared with DFT & \raggedright\arraybackslash Finite-temperature result \\
    \hline
    \raggedright\arraybackslash GAP~\cite{Sivaraman2020} & \raggedright\arraybackslash PBE & \raggedright\arraybackslash active-learned melt--quench AIMD & \raggedright\arraybackslash 2.6
      & \raggedright\arraybackslash liquid and amorphous structure, diffusion
      & \raggedright\arraybackslash structure factors of liquid and amorphous \hfo{} (6144 atoms) \\
    \raggedright\arraybackslash Deep potential~\cite{Wu2021} & \raggedright\arraybackslash PBE & \raggedright\arraybackslash 21\,768 96-atom configurations (DP-GEN, 100--3300~K)
      & \raggedright\arraybackslash 1.6 & \raggedright\arraybackslash lattice parameters, $C_{ij}$ of 8 phases, EOS of 5, phonons of 3, five MEPs (2.2~\meVatom{})
      & \raggedright\arraybackslash \pcatwo{}$\to$\pnmc{} near 2000~K (6144 atoms), $\approx$1200~K in 96-atom cells \\
    \raggedright\arraybackslash NNFF + EHP~\cite{Bichelmaier2023} & \raggedright\arraybackslash PBE & \raggedright\arraybackslash sampled \monoclinic{}, \pnmc{}, cubic cells & \raggedright\arraybackslash ---
      & \raggedright\arraybackslash energies and forces of four phases
      & \raggedright\arraybackslash thermal expansion; \monoclinic{}$\to$\pnmc{} $\approx$2500~K only with a 4~GPa volume correction; no stable stoichiometric cubic phase \\
    \raggedright\arraybackslash Allegro~\cite{Tang2026} & \raggedright\arraybackslash PBE & \raggedright\arraybackslash 8500 on-the-fly AIMD configurations (100--3300~K) & \raggedright\arraybackslash 1.43
      & \raggedright\arraybackslash phase energies and volumes, structure search
      & \raggedright\arraybackslash $I4_1/amd$ predicted below \monoclinic{}; traced to PBE \\
    \raggedright\arraybackslash MLIP~\cite{HettiKankanamalage2026} & \raggedright\arraybackslash PBE & \raggedright\arraybackslash --- & \raggedright\arraybackslash ---
      & \raggedright\arraybackslash lattice parameters, EOS, moduli, $C_{ij}$ of several phases and pressures
      & \raggedright\arraybackslash \pcatwo{}$\to Pbcn$ at zero stress, $\to$\pnmc{} under deviatoric stress (200--2500~K) \\
    \raggedright\arraybackslash NNFF~\cite{Bichelmaier2024} & \raggedright\arraybackslash r$^2$SCAN & \raggedright\arraybackslash EHP-sampled cells of three phases, recomputed & \raggedright\arraybackslash 5 & \raggedright\arraybackslash --- & \raggedright\arraybackslash \monoclinic{}$\to$\pnmc{} near 2000~K (768 atoms, 120~ps); tetragonal above, no cubic phase to 3250~K \\
    \raggedright\arraybackslash EAPOD~\cite{Sema2026} & \raggedright\arraybackslash PBE & \raggedright\arraybackslash 2120 cells: \monoclinic{}, \pnmc{}, $Fm\bar{3}m$, $Pbca$, $Pnma$, $P2_12_12_1$, amorphous; no $Pbcn$ & \raggedright\arraybackslash --- & \raggedright\arraybackslash phonons of \monoclinic{} & \raggedright\arraybackslash \monoclinic{}$\to$\pnmc{} 2043~K, $\to Fm\bar{3}m$ 2772~K, melting 3043~K (20\,000 atoms, continuous heating) \\
    \raggedright\arraybackslash \mace{} (this work) & \raggedright\arraybackslash PBE & \raggedright\arraybackslash 28\,577 96-atom configurations (four polymorphs, disordered, amorphous)
      & \raggedright\arraybackslash 0.33 & \raggedright\arraybackslash EOS of 10 phases; energies and volumes of a 17-polymorph library (0.8~\meVatom{}), elastic tensors of 15 of them (2.3~GPa); phonons of 4; six paths (0.3~\meVatom{})
      & \raggedright\arraybackslash \monoclinic{} persists over 1~ns to 2200~K, $\to Pbcn$ at 2300--2400~K; \pnmc{}$\to$\monoclinic{} (1000--1200~K) or $Pbcn$ ($\ge$1500~K); TI free-energy crossing \monoclinic{}--$Pbcn$ at 2200~K \\
  \end{tabular}
  \end{ruledtabular}
\end{table*}

\emph{Why the model selects $Pbcn$.}
PBE overstabilizes the low-density six-fold phases~\cite{Tang2026}.
A model that learns them faithfully, as \mace{} does, inherits a
landscape in which $Pbcn$ lies 34~\meVatom{} below \pnmc{} and is
reached from it over a 9~\meVatom{} path, and the MD follows.
A model whose training set lacks these phases is not constrained to
this ordering, which is why the result of Ref.~\cite{Sema2026} need not
conflict with ours.
The thermodynamics points the same way: the model's
\monoclinic{}$\to Pbcn$ transition has a latent heat of
2.4~kJ~mol$^{-1}$ and a 3.1\% volume increase, against
8.4~kJ~mol$^{-1}$ and a volume decrease for the measured $m\to t$
transition~\cite{Luo2009}.
By the Clausius--Clapeyron relation this corresponds to
$dT_c/dP \approx 600$~K~GPa$^{-1}$, so the $Pbcn$ outcome is very
sensitive to the volume balance of the reference, and the PBE volume
overestimate favors it (Sec.~\ref{subsec:pressure} of the main text).
$I4_1/amd$, though lower in PBE, is never reached because it requires a
reconstructive change of the Hf sublattice, whereas $Pbcn$ is one
zone-boundary distortion away from \pnmc{}; \pcatwo{}, despite its
3.4~\meVatom{} path from \pnmc{}, lies above both \monoclinic{} and
$Pbcn$ and is not retained at these temperatures.
The phase reached in MD is thus set jointly by the accessible paths and
the relative stability of the end states.
Mechanical boundary conditions matter as well: under deviatoric stress
\pcatwo{} reaches \pnmc{} rather than
$Pbcn$~\cite{HettiKankanamalage2026}, which is why our barostat controls
all six stress components (Sec.~\ref{subsec:phase_protocol}).

\emph{Open questions.}
(i)~\pnmc{} has no finite-temperature basin in the model, so its
anharmonic free energy, and its ordering relative to $Pbcn$ (which
quasi-harmonic PBE reverses above 1100~K~\cite{Fan2025}), remain
undetermined.
(ii)~The model was not compared with PBE on high-temperature
configurations, so agreement of the free energies with PBE is inferred
from the static benchmarks rather than shown.
(iii)~The attribution to PBE rests on the reproduced landscape and on
published calculations with other functionals~\cite{Tang2026,Fan2025,Bichelmaier2024};
we did not retrain on another functional.
(iv)~The MD and thermodynamic integration are classical; quantum
corrections enter only a posteriori.
(v)~Each run spans 1~ns in cells of 768 or 2592 atoms; nucleation,
heating-rate, and hysteresis effects were not studied.
(vi)~The simulations treat bulk, stoichiometric \hfo{} without
surfaces, interfaces, dopants, vacancies, or Zr, which stabilize
\pcatwo{} in films~\cite{Mueller2012,Schroeder2022,Park2015}, and
without long-range electrostatics, so polarization switching is not
accessible.

\emph{Outlook.}
Because every configuration in the dataset is a 96-atom cell computed
with one set of DFT settings, it can be relabeled with PBEsol, SCAN, or
r$^2$SCAN, and the same cross-property tests would then show directly
whether the $Pbcn$ end state disappears and a tetragonal basin appears.
The most important extension is to Hf$_{1-x}$Zr$_x$O$_2$, the
composition of most ferroelectric devices~\cite{Mueller2012,Materlik2015},
where the polymorph energy differences are smaller still and the choice
of reference functional will matter at least as much.

\section{Notation and definitions}
\label{S-si:notation}

For reference, Tables~\ref{S-tab:nt_struct} (structures), \ref{S-tab:nt_ff}
(force field), \ref{S-tab:nt_elastic} (elastic properties),
\ref{S-tab:nt_paths} (pathways), and \ref{S-tab:nt_md} (molecular
dynamics) define
every symbol used in the main text and in this Supplemental Material,
one table per topic, each with its unit;
Table~\ref{S-tab:nt_formulas} gives the formulas behind the derived
quantities and where they are used.
Energies are per atom unless stated otherwise, and ``DFT'' always
refers to PBE calculations with the settings of
Sec.~\ref{subsec:dft} of the main text.

\newcommand{\nthead}{Symbol & Meaning & Unit \\ \hline}

\begin{table}[!htbp]
  \caption{Symbols for structures and phases. Phase names follow the Hermann--Mauguin space-group symbols; these quantities describe the crystal cells compared in Secs.~\ref{sec:eos} and \ref{sec:mechanical} of the main text.}
  \label{S-tab:nt_struct}
  \small
  \begin{ruledtabular}
  \begin{tabular}{p{3.2cm}p{11.2cm}p{1.8cm}}
  \nthead
\raggedright\arraybackslash $P2_1/c$ ($m$) & \raggedright\arraybackslash monoclinic baddeleyite phase, space group No.~14 & \raggedright\arraybackslash -- \\
\raggedright\arraybackslash $Pca2_1$ & \raggedright\arraybackslash ferroelectric orthorhombic phase, No.~29 & \raggedright\arraybackslash -- \\
\raggedright\arraybackslash $P4_2/nmc$ ($t$) & \raggedright\arraybackslash tetragonal phase, No.~137 & \raggedright\arraybackslash -- \\
\raggedright\arraybackslash $Fm\bar{3}m$ ($c$) & \raggedright\arraybackslash cubic fluorite phase, No.~225 & \raggedright\arraybackslash -- \\
\raggedright\arraybackslash $Pbcn$ & \raggedright\arraybackslash $\alpha$-PbO$_2$-type orthorhombic phase with six-fold Hf, No.~60 & \raggedright\arraybackslash -- \\
\raggedright\arraybackslash (14), (29), \ldots & \raggedright\arraybackslash space-group number after a phase name in tables & \raggedright\arraybackslash -- \\
\raggedright\arraybackslash $m\to t$, $m\to Pbcn$ & \raggedright\arraybackslash transformation from the first to the second phase & \raggedright\arraybackslash -- \\
\raggedright\arraybackslash $N$ & \raggedright\arraybackslash atoms in the cell of a polymorph (polymorph tables); structures (dataset and error tables) & \raggedright\arraybackslash -- \\
\raggedright\arraybackslash $n$ & \raggedright\arraybackslash structures in one class of the training dataset & \raggedright\arraybackslash -- \\
\raggedright\arraybackslash $N_{\rm train}$, $N_{\rm valid}$ & \raggedright\arraybackslash structures in the training and validation sets & \raggedright\arraybackslash -- \\
\raggedright\arraybackslash Hf$_{32}$O$_{64}$ & \raggedright\arraybackslash 96-atom supercell used for training and as the MD building block & \raggedright\arraybackslash -- \\
\raggedright\arraybackslash $a$, $b$, $c$ & \raggedright\arraybackslash lattice parameters of the conventional cell & \raggedright\arraybackslash \AA \\
\raggedright\arraybackslash $\alpha$, $\beta$, $\gamma$ & \raggedright\arraybackslash cell angles; $\beta$ is the monoclinic angle between $a$ and $c$ ($\approx99.8^\circ$ for $P2_1/c$) & \raggedright\arraybackslash deg \\
\raggedright\arraybackslash $c/a$ & \raggedright\arraybackslash axial ratio; with $\beta$, a phase indicator in the MD & \raggedright\arraybackslash -- \\
\raggedright\arraybackslash $\sqrt{2}\,a$ & \raggedright\arraybackslash pseudo-cubic (fluorite) edge of the 6-atom $P4_2/nmc$ cell & \raggedright\arraybackslash \AA \\
\raggedright\arraybackslash $V$, $V_0$ & \raggedright\arraybackslash volume per atom; $V_0$ at zero pressure & \raggedright\arraybackslash \AA$^3$/atom \\
\raggedright\arraybackslash $\delta_{\max}$ & \raggedright\arraybackslash largest relative lattice-parameter deviation, Table~\ref{S-tab:nt_formulas} & \raggedright\arraybackslash \% \\
  \end{tabular}
  \end{ruledtabular}
\end{table}

\begin{table}[!htbp]
  \caption{Symbols for the force field and its training. Model hyperparameters and error measures of Secs.~\ref{sec:dataset} and \ref{sec:validation} of the main text.}
  \label{S-tab:nt_ff}
  \small
  \begin{ruledtabular}
  \begin{tabular}{p{3.2cm}p{11.2cm}p{1.8cm}}
  \nthead
\raggedright\arraybackslash $E$, $\mathbf{F}$ & \raggedright\arraybackslash total energy and atomic forces & \raggedright\arraybackslash eV, eV/\AA \\
\raggedright\arraybackslash MAE, RMSE & \raggedright\arraybackslash mean absolute and root-mean-square error of \mace{} vs DFT, per atom (energies); for forces, of the error norm $|\Delta\mathbf{F}|$ per atom (Table~\ref{tab:rmse}) or per Cartesian component (Table~\ref{S-tab:foundation}); force magnitudes $|\mathbf{F}|$ in Fig.~\ref{fig:parity} & \raggedright\arraybackslash meV/atom, meV/\AA \\
\raggedright\arraybackslash $\mathcal{L}$ & \raggedright\arraybackslash training loss, Eq.~(\ref{eq:loss}) of the main text & \raggedright\arraybackslash -- \\
\raggedright\arraybackslash $w_E$, $w_F$ & \raggedright\arraybackslash weights of the energy and force terms in $\mathcal{L}$ & \raggedright\arraybackslash -- \\
\raggedright\arraybackslash $w_F^{\rm SWA}$ & \raggedright\arraybackslash force weight during stochastic weight averaging & \raggedright\arraybackslash -- \\
\raggedright\arraybackslash $E_0({\rm Hf})$, $E_0({\rm O})$ & \raggedright\arraybackslash isolated-atom reference energies of the model & \raggedright\arraybackslash eV \\
\raggedright\arraybackslash $N_{\rm int}$ & \raggedright\arraybackslash number of message-passing (interaction) layers & \raggedright\arraybackslash -- \\
\raggedright\arraybackslash $L_{\max}$ & \raggedright\arraybackslash maximum angular momentum of the equivariant features & \raggedright\arraybackslash -- \\
\raggedright\arraybackslash $\nu$ & \raggedright\arraybackslash correlation (body) order of the \mace{} messages & \raggedright\arraybackslash -- \\
\raggedright\arraybackslash $r_{\rm cut}$ & \raggedright\arraybackslash radial cutoff of the force field (5.0~\AA); distinct from $r_c$ & \raggedright\arraybackslash \AA \\
\raggedright\arraybackslash $\sigma$ & \raggedright\arraybackslash Gaussian smearing in DFT; in Fig.~\ref{S-fig:refadf}, broadening of $P(\theta)$ & \raggedright\arraybackslash eV; deg \\
\raggedright\arraybackslash $k$-mesh & \raggedright\arraybackslash $\Gamma$-centered Monkhorst--Pack Brillouin-zone grid & \raggedright\arraybackslash -- \\
\raggedright\arraybackslash $f_{\max}$ & \raggedright\arraybackslash force threshold of the \mace{} relaxations & \raggedright\arraybackslash eV/\AA \\
  \end{tabular}
  \end{ruledtabular}
\end{table}

\begin{table}[!htbp]
  \caption{Symbols for energetics, equation of state, and elasticity. Used in Secs.~\ref{sec:eos} and \ref{subsec:elastic} of the main text and in Tables~\ref{S-tab:polymorphs_full}, \ref{S-tab:lattice_full}, \ref{S-tab:eos_clamped}, \ref{S-tab:elastic}, and~\ref{S-tab:Cij}; formulas in Table~\ref{S-tab:nt_formulas}.}
  \label{S-tab:nt_elastic}
  \small
  \begin{ruledtabular}
  \begin{tabular}{p{3.2cm}p{11.2cm}p{1.8cm}}
  \nthead
\raggedright\arraybackslash $\Delta E$ & \raggedright\arraybackslash energy relative to $P2_1/c$ (polymorph and EOS tables); reaction energy of a path (end minus start) & \raggedright\arraybackslash meV/atom \\
\raggedright\arraybackslash $\Delta E_{\rm DFT}$ & \raggedright\arraybackslash DFT energy relative to $P2_1/c$ (Table~\ref{S-tab:polymorphs_full}) & \raggedright\arraybackslash meV/atom \\
\raggedright\arraybackslash $\Delta E_{\rm sp}$, $\Delta E_{\rm relax}$ & \raggedright\arraybackslash \mace{} energy at the DFT geometry, and after \mace{} relaxation & \raggedright\arraybackslash meV/atom \\
\raggedright\arraybackslash err & \raggedright\arraybackslash $\Delta E_{\rm sp} - \Delta E_{\rm DFT}$ & \raggedright\arraybackslash meV/atom \\
\raggedright\arraybackslash $E_0$ & \raggedright\arraybackslash minimum energy of the Birch--Murnaghan fit, Table~\ref{S-tab:nt_formulas} & \raggedright\arraybackslash eV/atom \\
\raggedright\arraybackslash $B_0$, $B_0'$ & \raggedright\arraybackslash bulk modulus at $V_0$ and its pressure derivative, Table~\ref{S-tab:nt_formulas}; relaxed (Fig.~\ref{fig:eos}) or clamped-ion (Sec.~\ref{S-si:clamped}) (Fig.~\ref{fig:eos}, Table~\ref{tab:eos}) & \raggedright\arraybackslash GPa, -- \\
\raggedright\arraybackslash $C_{ij}$ & \raggedright\arraybackslash relaxed-ion elastic constants, Voigt notation ($1{=}xx$, $2{=}yy$, $3{=}zz$, $4{=}yz$, $5{=}xz$, $6{=}xy$), from $\pm1\%$ strains & \raggedright\arraybackslash GPa \\
\raggedright\arraybackslash $C_{ij}'$ & \raggedright\arraybackslash $C_{ij}$ of $P4_2/nmc$ in the $45^\circ$-rotated fluorite-like setting & \raggedright\arraybackslash GPa \\
\raggedright\arraybackslash $S_{ij}$ & \raggedright\arraybackslash elastic compliances, $S = C^{-1}$ & \raggedright\arraybackslash GPa$^{-1}$ \\
\raggedright\arraybackslash $B_V$, $B_R$, $G_V$, $G_R$ & \raggedright\arraybackslash Voigt and Reuss bulk and shear moduli, Table~\ref{S-tab:nt_formulas} & \raggedright\arraybackslash GPa \\
\raggedright\arraybackslash $B_H$, $G_H$ & \raggedright\arraybackslash Hill averages, $B_H = (B_V{+}B_R)/2$, $G_H = (G_V{+}G_R)/2$ & \raggedright\arraybackslash GPa \\
\raggedright\arraybackslash $\lambda_{\min}$ & \raggedright\arraybackslash smallest eigenvalue of $C_{ij}$; positive for a Born-stable structure & \raggedright\arraybackslash GPa \\
\raggedright\arraybackslash $\Delta$ & \raggedright\arraybackslash difference \mace{} $-$ DFT in the elastic tables & \raggedright\arraybackslash GPa \\
  \end{tabular}
  \end{ruledtabular}
\end{table}

\begin{table}[!htbp]
  \caption{Symbols for the transformation paths. Used in Sec.~\ref{subsec:paths}, Fig.~\ref{fig:paths}, and Table~\ref{tab:paths} of the main text.}
  \label{S-tab:nt_paths}
  \small
  \begin{ruledtabular}
  \begin{tabular}{p{3.2cm}p{11.2cm}p{1.8cm}}
  \nthead
\raggedright\arraybackslash T1--T6 & \raggedright\arraybackslash the six paths of Fig.~\ref{fig:paths}(a) of the main text & \raggedright\arraybackslash -- \\
\raggedright\arraybackslash $s$ & \raggedright\arraybackslash path fraction, 0 at the initial and 1 at the final phase & \raggedright\arraybackslash -- \\
\raggedright\arraybackslash $E^\ddagger$ & \raggedright\arraybackslash highest energy along a constructed path relative to its start (an upper bound to the minimum-energy barrier); reverse maximum $E^\ddagger-\Delta E$ & \raggedright\arraybackslash meV/atom \\
\raggedright\arraybackslash $\Gamma_1^+$, $\Gamma_5^\pm$, $M_1$, $M_3$ & \raggedright\arraybackslash modes (irreducible representations) of the $P4_2/nmc$ parent at the zone center $\Gamma$ and zone-boundary $M$ point & \raggedright\arraybackslash -- \\
\raggedright\arraybackslash $X^{(14)}$, $X^{(29)}$, $X^{(60)}$ & \raggedright\arraybackslash mode $X$ carrying the distortion of $P2_1/c$, $Pca2_1$, or $Pbcn$ & \raggedright\arraybackslash -- \\
\raggedright\arraybackslash $\mathbf{L}$; $\mathbf{L}_A$, $\mathbf{L}_B$ & \raggedright\arraybackslash lattice parameters $(a,b,c,\alpha,\beta,\gamma)$ of an image; of the two end cells, Eq.~(\ref{eq:pathcell}) & \raggedright\arraybackslash \AA, deg \\
\raggedright\arraybackslash $d_A$, $d_B$ & \raggedright\arraybackslash structural distance of an image to the two end points & \raggedright\arraybackslash -- \\
  \end{tabular}
  \end{ruledtabular}
\end{table}

\begin{table}[!htbp]
  \caption{Modes of the common $P4_2/nmc$ parent that change along each
    transformation path of Table~\ref{tab:paths} and
    Fig.~\ref{fig:paths} of the main text. Superscripts give the
    space-group number of the phase whose distortion a mode carries
    (14: $P2_1/c$, 29: $Pca2_1$, 60: $Pbcn$).}
  \label{S-tab:pathmodes}
  \begin{ruledtabular}
  \begin{tabular}{lll}
    Path & Transition & Modes ($P4_2/nmc$ basis) \\
    \hline
    T1 & $P4_2/nmc\to Pca2_1$ & $M_1^{(29)}\oplus M_3\oplus\Gamma_5^{-(29)}\oplus\Gamma_1^+$ \\
    T2 & $P4_2/nmc\to Pbcn$   & $M_1^{(60)}\oplus\Gamma_1^+$ \\
    T3 & $P4_2/nmc\to P2_1/c$ & $M_1^{(14)}\oplus M_3\oplus\Gamma_5^{+(14)}\oplus\Gamma_1^+$ \\
    T4 & $Pbcn\to Pca2_1$     & $M_1^{(60)}\oplus M_1^{(29)}\oplus M_3\oplus\Gamma_5^{-(29)}\oplus\Gamma_1^+$ \\
    T5 & $Pbcn\to P2_1/c$     & $M_1^{(60)}\oplus M_1^{(14)}\oplus M_3\oplus\Gamma_5^{+(14)}\oplus\Gamma_1^+$ \\
    T6 & $P2_1/c\to Pca2_1$   & $M_1^{(14)}\oplus M_1^{(29)}\oplus M_3\oplus\Gamma_5^{+(14)}\oplus\Gamma_5^{-(29)}\oplus\Gamma_1^+$ \\
  \end{tabular}
  \end{ruledtabular}
\end{table}

\begin{table}[!htbp]
  \caption{Symbols for the molecular dynamics and its analysis. Used in Sec.~\ref{sec:phase} of the main text and Secs.~\ref{S-si:adf}--\ref{S-si:seeds} here.}
  \label{S-tab:nt_md}
  \small
  \begin{ruledtabular}
  \begin{tabular}{p{3.2cm}p{11.2cm}p{1.8cm}}
  \nthead
\raggedright\arraybackslash $T$ & \raggedright\arraybackslash target temperature of the MD (Sec.~\ref{subsec:phase_protocol}) & \raggedright\arraybackslash K \\
\raggedright\arraybackslash $\alpha_i$ ($\alpha_a$, $\alpha_b$, $\alpha_c$) & \raggedright\arraybackslash axial thermal expansion coefficients used to pre-expand the starting cells by $(1+\alpha_i T)$ & \raggedright\arraybackslash K$^{-1}$ \\
\raggedright\arraybackslash s1--s5 & \raggedright\arraybackslash velocity seeds of the independent trajectories of one set & \raggedright\arraybackslash -- \\
\raggedright\arraybackslash $\theta_{jik}$ & \raggedright\arraybackslash angle at atom $i$ between neighbors $j$ and $k$ (Hf at $i$ for O--Hf--O; O at $i$ for Hf--O--Hf) & \raggedright\arraybackslash deg \\
\raggedright\arraybackslash $r_{ij}$ & \raggedright\arraybackslash minimum-image distance between atoms $i$ and $j$ & \raggedright\arraybackslash \AA \\
\raggedright\arraybackslash $r_c$ & \raggedright\arraybackslash neighbor cutoff of the angular and coordination analysis (2.65~\AA) & \raggedright\arraybackslash \AA \\
\raggedright\arraybackslash $P(\theta)$ & \raggedright\arraybackslash bond-angle distribution, Eq.~(\ref{eq:adf}) of the main text, unit area & \raggedright\arraybackslash deg$^{-1}$ \\
\raggedright\arraybackslash $P_s(\theta)$, $\mathcal{N}$ & \raggedright\arraybackslash $P(\theta)$ of seed $s$; normalization constant & \raggedright\arraybackslash deg$^{-1}$, -- \\
\raggedright\arraybackslash $\langle\cdots\rangle_t$ & \raggedright\arraybackslash average over the retained frames of a trajectory & \raggedright\arraybackslash -- \\
\raggedright\arraybackslash $\langle{\rm CN_{Hf}}\rangle$ & \raggedright\arraybackslash mean number of O atoms within $r_c$ of a Hf atom & \raggedright\arraybackslash -- \\
\raggedright\arraybackslash $g_{\rm HfO}(r)$ & \raggedright\arraybackslash Hf--O radial distribution function & \raggedright\arraybackslash -- \\
\raggedright\arraybackslash $D_{\rm JS}$ & \raggedright\arraybackslash Jensen--Shannon distance between two distributions, Eq.~(\ref{S-eq:js}) & \raggedright\arraybackslash -- \\
\raggedright\arraybackslash $p_b$, $q_b$, $m$ & \raggedright\arraybackslash normalized bin populations of the two distributions; $m=(p+q)/2$ & \raggedright\arraybackslash -- \\
\raggedright\arraybackslash KL & \raggedright\arraybackslash Kullback--Leibler divergence & \raggedright\arraybackslash -- \\
\raggedright\arraybackslash MSD & \raggedright\arraybackslash mean-square displacement of Hf or O, Table~\ref{S-tab:nt_formulas} & \raggedright\arraybackslash \AA$^2$ \\
  \end{tabular}
  \end{ruledtabular}
\end{table}

\begin{table}[!htbp]
  \caption{Formulas behind the derived quantities of
  Tables~\ref{S-tab:nt_struct}, \ref{S-tab:nt_ff},
  \ref{S-tab:nt_elastic}, \ref{S-tab:nt_paths}, and~\ref{S-tab:nt_md}.}
  \label{S-tab:nt_formulas}
  \small
  \renewcommand{\arraystretch}{1.6}
  \begin{ruledtabular}
  \begin{tabular}{p{3.6cm}
                  p{9.6cm}
                  p{3.0cm}}
    \raggedright\arraybackslash Quantity & \raggedright\arraybackslash Definition & \raggedright\arraybackslash Used in \\ \hline
    \raggedright\arraybackslash Lattice deviation $\delta_{\max}$ &
      \raggedright\arraybackslash \rule[-2.2ex]{0pt}{5.4ex}$\displaystyle \delta_{\max} = \max_{x\in\{a,b,c\}}
      \frac{|x_{\rm MACE}-x_{\rm DFT}|}{x_{\rm DFT}}$ &
      \raggedright\arraybackslash Table~\ref{tab:polymorphs}, Table~\ref{S-tab:lattice_full} \\
    \raggedright\arraybackslash Birch--Murnaghan EOS &
      \raggedright\arraybackslash $\displaystyle E(V) = E_0 + \tfrac{9V_0B_0}{16}\big\{x^3B_0'
      + x^2(6-4y)\big\}$, \;\; $y=(V_0/V)^{2/3}$, $x=y-1$ &
      \raggedright\arraybackslash Fig.~\ref{fig:eos}, Table~\ref{tab:eos} \\
    \raggedright\arraybackslash Voigt bounds &
      \raggedright\arraybackslash $9B_V = \sum_{i\le3}C_{ii} + 2\sum_{i<j\le3}C_{ij}$, \;\;
      $15G_V = \sum_{i\le3}C_{ii} - \sum_{i<j\le3}C_{ij} + 3\sum_{i\ge4}C_{ii}$ &
      \raggedright\arraybackslash \multirow{2}{3.0cm}{Table~\ref{S-tab:elastic}, Fig.~\ref{fig:elastic}, Table~\ref{S-tab:Cij}} \\
    \raggedright\arraybackslash Reuss bounds &
      \raggedright\arraybackslash $1/B_R = \sum_{i\le3}S_{ii} + 2\sum_{i<j\le3}S_{ij}$, \;\;
      $15/G_R = 4\sum_{i\le3}S_{ii} - 4\sum_{i<j\le3}S_{ij} + 3\sum_{i\ge4}S_{ii}$ & \raggedright\arraybackslash \\
    \raggedright\arraybackslash Jensen--Shannon distance &
      \raggedright\arraybackslash \rule[-2ex]{0pt}{5ex}$\displaystyle D_{\rm JS} = \sqrt{\tfrac12{\rm KL}(p\|m)+\tfrac12{\rm KL}(q\|m)}$,
      \;\; ${\rm KL}(p\|m)=\sum_b p_b\log_2\frac{p_b}{m_b}$ &
      \raggedright\arraybackslash Sec.~\ref{S-si:adf} \\
    \raggedright\arraybackslash Mean-square displacement &
      \raggedright\arraybackslash $\displaystyle {\rm MSD}(t) = \big\langle|\mathbf{r}_i(t)-\mathbf{r}_i(t_0)|^2\big\rangle_i$,
      center-of-mass drift removed &
      \raggedright\arraybackslash Sec.~\ref{subsec:phase_results} \\
  \end{tabular}
  \end{ruledtabular}
\end{table}

\FloatBarrier
\clearpage
\renewcommand{\bibsection}{\section*{References for the Supplemental Material}}

\end{document}